\documentclass{article} 
\usepackage{iclr2027_conference,times}

\usepackage{amsmath,amsfonts,bm}

\def\eqref#1{equation~\ref{#1}}

\def\1{\bm{1}}

\DeclareMathAlphabet{\mathsfit}{\encodingdefault}{\sfdefault}{m}{sl}
\SetMathAlphabet{\mathsfit}{bold}{\encodingdefault}{\sfdefault}{bx}{n}

\DeclareMathOperator*{\argmin}{arg\,min}

\usepackage[hidelinks]{hyperref}
\usepackage{url}
\usepackage{graphicx}
\usepackage{array}
\usepackage{booktabs}
\usepackage{longtable}
\usepackage{float}
\usepackage{subcaption}
\usepackage{amsmath}
\usepackage{amssymb}
\usepackage{amsthm}
\newtheorem{proposition}{Proposition}
\usepackage{xcolor}
\usepackage{xspace}
\usepackage{tikz}
\usetikzlibrary{arrows.meta,positioning,calc,fit,backgrounds}
\usepackage{pgfplots}
\pgfplotsset{compat=1.18}
\definecolor{cEnc}{HTML}{0072B2}
\definecolor{cDac}{HTML}{E69F00}
\definecolor{cMimi}{HTML}{009E73}
\definecolor{cSpT}{HTML}{D55E00}
\pgfplotsset{
  paperplot/.style={
    width=\linewidth, height=4.1cm,
    tick align=outside, tick pos=left,
    axis line style={gray!60},
    grid=major, grid style={gray!22, densely dotted},
    every axis plot/.append style={line width=0.9pt},
    label style={font=\small}, tick label style={font=\scriptsize},
    legend style={font=\scriptsize, draw=gray!50, fill=white, fill opacity=0.9,
                  text opacity=1, row sep=1pt, inner sep=2pt},
  }}

\newcommand{\SlopeEncodec}{1.0010\xspace}
\newcommand{\SlopeEncodecCI}{[0.9922,\,1.0099]\xspace}       
\newcommand{\SlopeEncodecRsq}{0.99988\xspace}
\newcommand{\AmpEncodec}{13.72\xspace}              
\newcommand{\GateExclDac}{65}              
\newcommand{\SlopeDacNoGate}{0.98\xspace}         
\newcommand{\SlopeDacNoGateCI}{[0.86,\,1.10]\xspace}     
\newcommand{\SlopeDac}{1.0199\xspace}             

\newcommand{\BiasEncodec}{8.88\xspace}              
\newcommand{\RatioEncodec}{3.27\xspace}             
\newcommand{\RatioEncodecStrict}{3.48\xspace}       
\newcommand{\BiasEncodecStrict}{9.26\xspace}
\newcommand{\BiasOffGrid}{12.55\xspace}           
\newcommand{\SaragaFrames}{199\xspace}
\newcommand{\RegHi}{4.62\xspace}
\newcommand{\RegHiCI}{[3.38,\,6.25]\xspace}
\newcommand{\RegLo}{1.95\xspace}
\newcommand{\RegLoCI}{[1.51,\,2.40]\xspace}
\newcommand{\RegDiff}{2.68\xspace}
\newcommand{\RegDiffCI}{[1.38,\,4.30]\xspace}
\newcommand{\RegOpus}{$-0.11$\xspace}
\newcommand{\RegOpusCI}{[$-0.24$,\,$-0.02$]\xspace}
\newcommand{\RegDac}{$-0.19$\xspace}
\newcommand{\RegDacCI}{[$-0.63$,\,0.43]\xspace}
\newcommand{\RegGtzanHi}{4.88\xspace}
\newcommand{\RegGtzanLo}{2.15\xspace}
\newcommand{\RegGtzanDiff}{2.74\xspace}
\newcommand{\RegGtzanDiffCI}{[0.95,\,5.33]\xspace}
\newcommand{\ProbeFloor}{0.045\xspace}
\newcommand{\ProbeFloorCents}{24.05\xspace}
\newcommand{\ProbePower}{7\xspace}   
\newcommand{\CorpusBias}{2.49\xspace}              
\newcommand{\CorpusBiasCI}{[2.05,\,2.98]\xspace}       

\newcommand{\CausalSpecific}{0.91\xspace}          
\newcommand{\CausalSpecificCI}{[0.79,\,1.03]\xspace}
\newcommand{\CausalSpecificBias}{0.87\xspace}   
\newcommand{\BlindLo}{0.59\xspace}    
\newcommand{\BlindHi}{0.86\xspace}
\newcommand{\SlopeRetune}{0.9962\xspace}           
\newcommand{\AttractorRetune}{39.6\xspace}         
\newcommand{\AttractorRetuneCI}{[37.1,\,42.0]\xspace}
\newcommand{\LadderRetune}{0.87\xspace}            
\newcommand{\LadderRetuneTET}{0.11\xspace}         
\newcommand{\AmpQuarter}{3.34\xspace}              
\newcommand{\SlopeQuarter}{1.0074\xspace}          

\newcommand{\SvaraErrClean}{4.1\xspace}       
\newcommand{\SvaraErrCoded}{7.3\xspace}
\newcommand{\MakamErrClean}{5.2\xspace}
\newcommand{\MakamErrCoded}{9.6\xspace}
\newcommand{\SvaraDiff}{3.2\xspace}
\newcommand{\SvaraDiffCI}{[2.6,\,3.8]\xspace}
\newcommand{\MakamDiff}{4.4\xspace}
\newcommand{\MakamDiffCI}{[3.5,\,5.4]\xspace}
\newcommand{\TuningFlipCI}{[10,\,30]\xspace}
\newcommand{\TuningFlipSaragaCI}{[7,\,16]\xspace}
\newcommand{\SvaraErrBand}{4.3\xspace}
\newcommand{\SvaraDiffBand}{0.2\xspace}   
\newcommand{\MakamErrBand}{5.4\xspace}
\newcommand{\AttractorCarnatic}{15.4\xspace}
\newcommand{\AttractorCarnaticCI}{[12.1,\,18.7]\xspace}
\newcommand{\SvaraErrCarnaticFT}{4.4\xspace}
\newcommand{\SvaraDiffCarnaticFT}{0.3\xspace}
\newcommand{\SvaraDiffCarnaticFTCI}{[$-0.2$,\,0.8]\xspace}
\newcommand{\SvaraDiffGtzanFT}{1.3\xspace}          
\newcommand{\SvaraDiffGtzanFTSpread}{1.1 to 1.5\xspace}
\newcommand{\GtzanFTFlips}{seven or eight\xspace}    
\newcommand{\StockRerun}{3.3\xspace}                
\newcommand{\VocSlope}{0.9971\xspace}
\newcommand{\VocSlopeCI}{[0.9862,\,1.0080]\xspace}
\newcommand{\VocPhase}{+167\xspace}
\newcommand{\VocLadder}{0.71\xspace}
\newcommand{\VocFundMove}{3.1\xspace}
\newcommand{\VocFundMoveCI}{[2.4,\,3.8]\xspace}
\newcommand{\WavSlope}{1.0043\xspace}
\newcommand{\WavSlopeCI}{[0.9971,\,1.0115]\xspace}
\newcommand{\WavPhase}{+158\xspace}
\newcommand{\WavEdge}{0.9\xspace}
\newcommand{\WavLadderFlat}{0.88\xspace}      
\newcommand{\VocLadderMean}{0.68\xspace}
\newcommand{\ExtLadder}{0.68\xspace}          
\newcommand{\WavLadderSharp}{0.79\xspace}
\newcommand{\AttractorRetuneWav}{37.9\xspace}
\newcommand{\AttractorRetuneWavCI}{[34.6,\,41.2]\xspace}
\newcommand{\SvaraSpecificOpus}{0.4\xspace}
\newcommand{\SvaraSpecificOpusCI}{[$-0.2$,\,1.0]\xspace}
\newcommand{\MakamSpecificOpus}{0.7\xspace}
\newcommand{\MakamSpecificOpusCI}{[$-0.3$,\,1.7]\xspace}
\newcommand{\AttractorRetuneMimi}{38.4\xspace}
\newcommand{\AttractorRetuneMimiCI}{[34.2,\,42.6]\xspace}
\newcommand{\MakamIdClean}{0.80\xspace}
\newcommand{\MakamIdCoded}{0.73\xspace}
\newcommand{\SvaraSpecific}{0.9\xspace}
\newcommand{\SvaraSpecificCI}{[0.2,\,1.6]\xspace}
\newcommand{\MakamSpecific}{1.5\xspace}
\newcommand{\MakamSpecificCI}{[0.5,\,2.5]\xspace}
\newcommand{\TuningFlip}{18\%\xspace}         
\newcommand{\TuningFlipSaraga}{11\%\xspace}
\newcommand{\LadderFrac}{nine tenths\xspace}   
\newcommand{\NSynthBias}{$+0.007$ [$-0.23$, $+0.26$]\xspace}  
\newcommand{\CarnaticBias}{2.63\xspace}            
\newcommand{\CarnaticBiasCI}{[2.17,\,3.14]\xspace}     

\newcommand{\BypassBias}{5.66\xspace}               
\newcommand{\ProbeBoundaries}{2341\xspace}
\newcommand{\ProbeMeanDist}{25.09\xspace}           
\newcommand{\ProbeRayleighP}{0.86\xspace}

\newcommand{\RateSlopeRaw}{$-0.324$\xspace}
\newcommand{\RateSlopeRawCI}{$[-0.756,\,0.108]$\xspace}   
\newcommand{\RateSlopeCorrected}{$-2.612$\xspace}
\newcommand{\RateSlopeCorrectedCI}{$[-3.802,\,-1.422]$\xspace}   

\newcommand{\MusicPeak}{1.788\xspace}
\newcommand{\SpeechPeak}{1.113\xspace}
\newcommand{\DetunedPeak}{1.073\xspace}
\newcommand{\QuarterPeakZero}{7.3\xspace}   
\newcommand{\QuarterPeakFifty}{3.4\xspace}  
\newcommand{\QuarterCount}{178{,}768\xspace} 
\newcommand{\GtzanNearShare}{71\%\xspace}   

\newcommand{\CausalGrid}{4.51\xspace}               
\newcommand{\CausalFlat}{3.75\xspace}               
\newcommand{\CausalGridRes}{4.62\xspace}            
\newcommand{\CausalGridMix}{4.69\xspace}            
\newcommand{\GenPeak}{4.28\xspace}               
\newcommand{\GenPeakOffset}{3.6\xspace}          
\newcommand{\ContPull}{7.5\xspace}               
\newcommand{\ContPullCI}{[4.3,\,11.4]\xspace}
\newcommand{\ContPullFraction}{0.23\xspace}      
\newcommand{\ContShuffleNull}{13.3\xspace}       
\newcommand{\ContShuffleRange}{[0.4,\,23.5]\xspace}
\newcommand{\ContTrackRange}{[$-4.1$,\,4.1]\xspace}   
\newcommand{\ContTrackDist}{9.7\xspace}          
\newcommand{\PeakNullSpeech}{1.07\xspace}        
\newcommand{\PeakNullMusic}{1.04\xspace}         

\newcommand{\SinusoidBias}{$<0.01$\xspace}          
\newcommand{\IdentityBias}{$<10^{-5}$\xspace}

\newcommand{\ToneRatio}{1.048\xspace}
\newcommand{\ToneRatioCI}{[0.86,\,1.25]\xspace}

\title{Which Partials Move: A 12-TET Pull Above the Band Edge of a Neural Codec Decoder}

\author{Shivam Chauhan \& Nikhil Ranjan \\
Mohamed bin Zayed University of Artificial Intelligence, Abu Dhabi, UAE \\
\texttt{\{shivam.chauhan,nikhil.ranjan\}@mbzuai.ac.ae}
}

\newcommand{\FrameBased}{5.90\xspace}      
\newcommand{\PopMedian}{4.37\xspace}
\newcommand{\PopCellLo}{0.42\xspace}   
\newcommand{\PopCellHi}{15.02\xspace}  
\newcommand{\PopMedianCI}{[1.73,\,9.13]\xspace}   
\newcommand{\LadderHi}{0.89\xspace}        
\newcommand{\EdgeStock}{1.3\xspace}        
\newcommand{\EdgeTuned}{2.0\xspace}        
\newcommand{\ExtEdge}{1.32\xspace}         
\newcommand{\RetuneShift}{32.7\xspace}     
\newcommand{\RetuneSeedSD}{2.8\xspace} 
\newcommand{\MissRegrid}{0.71\xspace}     
\newcommand{\TierLo}{0.60\xspace}         
\newcommand{\TierHi}{0.75\xspace}         
\newcommand{\CtrlSemitone}{0.88\xspace}   
\newcommand{\CtrlMixed}{0.86\xspace}      
\newcommand{\LadderFlat}{0.59\xspace}     
\newcommand{\VocFundCents}{3.1\xspace}    
\newcommand{\CodecFundMax}{0.2\xspace}    
\newcommand{\CodecFundRepMax}{0.8\xspace} 
\newcommand{\CodecFundSweepMax}{2.2\xspace} 
\newcommand{\CodecFundMedian}{0.05\xspace} 
\newcommand{\PyinCost}{0.7\xspace}         
\newcommand{\LibrosaToward}{134\xspace}      
\newcommand{\LibrosaTowardP}{1.7\times10^{-6}}  
\newcommand{\MakamIdN}{235\xspace}
\newcommand{\MakamIdCleanBig}{0.81\xspace}
\newcommand{\MakamIdCodedBig}{0.75\xspace}
\newcommand{\MakamIdDrop}{$-0.06$\xspace}
\newcommand{\MakamIdDropCI}{[$-0.11$,\,$-0.02$]\xspace}
\newcommand{\MakamIdP}{0.011\xspace}         
\newcommand{\MakamCrossCoded}{11.8\xspace}
\newcommand{\MakamCrossDiff}{6.6\xspace}
\newcommand{\MakamCrossDiffCI}{[5.5,\,7.7]\xspace}
\newcommand{\MakamCrossFlip}{32\%\xspace}      
\newcommand{\MakamCrossFlipCI}{[20,\,45]\xspace}
\newcommand{\MakamCrossToward}{19\xspace}    
\newcommand{\MakamCrossTowardP}{4\times10^{-6}}
\newcommand{\ConfN}{15\xspace}
\newcommand{\ConfHits}{11\xspace}
\newcommand{\ConfConst}{5\xspace}
\newcommand{\ConfP}{0.070\xspace}
\newcommand{\ConfRho}{0.79\xspace}       
\newcommand{\ConfRhoP}{4\times10^{-4}}    
\newcommand{\ConfMajLo}{0.375\xspace}   

\newcommand{\OursCost}{3.2\xspace}         
\newcommand{\OursPartials}{eight\xspace}   
\newcommand{\StdPartials}{20\xspace}       
\newcommand{\LibrosaLo}{150\xspace}        
\newcommand{\LibrosaHi}{4\,000\xspace}    
\newcommand{\LibrosaInvented}{45\%\xspace} 
\newcommand{\SwapVocos}{0.89\xspace}      
\newcommand{\SwapNative}{0.17\xspace}     
\newcommand{\ExtFlat}{0.14\xspace}        
\newcommand{\HeldNotLadder}{16\xspace}
\newcommand{\HeldTotal}{26\xspace}
\newcommand{\TierFrozen}{0.70\xspace}  

\iclrfinalcopy 
\begin{document}

\maketitle

\begin{abstract}
Neural synthesis pulls output tuning toward 12-TET, as recently reported for
mel-to-audio vocoders. We ask where inside a neural audio codec that happens.
At low bitrate a decoder transmits a tone's lower partials and invents the rest above a \emph{band edge} that rises with bitrate within a codec. The transmitted fundamental stays put through EnCodec, whereas the vocoder we measure moves it by \VocFundCents{} cents (a cent is a hundredth of a semitone).
The invented partials land most of the way onto the harmonic ladder of the
nearest 12-TET pitch, and a pitch estimator fitting across the edge averages the transmitted and invented partials, reporting a displacement no partial underwent: a median of
\PopMedian{} cents over twenty-four stimuli. Where the invented partials land
follows the decoder's fine-tuning corpus. When only EnCodec's decoder is
fine-tuned, so that every arm reads bit-identical tokens, retuning its corpus
by 33 cents moves the decoder's grid by \RetuneShift{} $\pm$ \RetuneSeedSD{} cents at seed-level spread, while grid-preserving resamplings of comparable or larger size leave it in
place. Classical codecs show no pull. At a 440~Hz reference six of eleven measurable neural conditions show the effect, four of them by more than five cents. Those four hold under every variance treatment and span two codec families; the other two fall below their own detection floors. The practical exposure falls on full-band harmonic fitting, ours more than salience-based tools. After one round trip, 22 of 200 Carnatic and 11 of 60 Turkish makam recordings switch to fitting 12-TET better than their own corpus's measured degrees, while a period tracker is largely spared.  The remedy is simple where it applies: fit no partial above the edge, leaving margin below it in tools that weight the upper spectrum more heavily than ours. The band-edge account replaced a pre-registered one that failed, and its registered pass on fifteen fresh checkpoints is a consistency check rather than a confirmation, giving $p = \ConfP$ against always predicting the middle tier and \ConfMajLo{} against always predicting the most common tier.
\end{abstract}

\section{Introduction}
\label{sec:intro}

Pitch here is in cents, a hundredth of a semitone (c in tables). 12-TET is the
twelve-tone equal-tempered grid of 100-cent steps anchored at A4 = 440~Hz.
Modern audio models operate on discrete tokens from a neural audio codec rather
than on waveforms \citep{zeghidour2021soundstream, defossez2022encodec,
kumar2023dac}. Music generation \citep{borsos2023audiolm,
agostinelli2023musiclm, copet2023musicgen}, speech synthesis
\citep{wang2023valle} and spoken dialogue \citep{defossez2024moshi,
yang2023uniaudio} all model residual-vector-quantiser codes and hear them
through the codec's decoder. The codec therefore fixes the vocabulary of
everything built on it, as a subword tokeniser does for text. Tokenisers too
were taken as neutral, until their quality was shown to vary by language
\citep{rust2021tokenizer, petrov2023tokenizers, ahia2023cost}. Codec quality is
reported as aggregate scores over generic corpora, several of which report an
$F_0$ error \citep{codecsuperb2024, wu2024codecsuperb, dasb2024,
shi2024espnetcodec}. Such a score sees the residual's distribution but not its
map. It cannot separate a grid-directed displacement from estimation error, nor
say which partials moved.

\begin{figure}[t]
\centering
\includegraphics[width=0.90\linewidth]{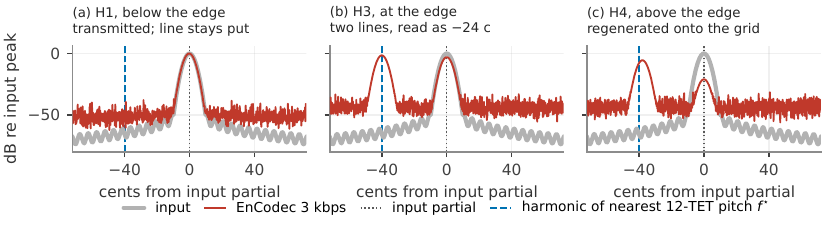}
\caption{\textbf{What moves, and what does not.} A 440~Hz complex detuned $+40$ cents, EnCodec at 3~kbps. H$k$ is partial $k$; dashed, $kf^{\star}$, with $f^{\star}$ the 12-TET pitch nearest $f_0$; zero marks the input partial. In (b) the coded trace is shifted up for display; $-24$ is the two lines' centroid (Table \ref{tab:partials}).}
\label{fig:spectral}
\end{figure}

At low bitrate a learned decoder must regenerate the spectrum the code does
not carry, and what it regenerates reflects what its corpus taught it to
expect. Figure \ref{fig:spectral} shows this on one tone. The fundamental stays within \CodecFundMax{} cents of the input's in the mean.
The partial on the edge carries two lines of comparable level. The partial
wholly above it has moved to the grid harmonic. The regridding is therefore in
the decoder, not in the tokens. Codec latents read directly show discretised
pitch features \citep{paek2025sae}, but we detect no grid in the code
assignments (Table \ref{tab:probe}). Removing the quantiser at a matched band
edge does not remove the effect either (Section \ref{sec:spectral-main}). Both
bound the code's role. The effect depends on decoder and register: six of
eleven conditions show it at a 440~Hz reference (Section \ref{sec:c4}).

We treat the codec as a measurement instrument: a pair of harmonic tones a
controlled interval apart is coded, a blind estimator reads the decoded
interval, and the residual is studied as the interval sweeps the octave and
as the reference pitch is detuned. The detuning is what makes the instrument discriminating, and it is the
paper's \emph{registration test}. A residual anchored to absolute pitch travels
with the reference, advancing its within-semitone phase at slope 1. One tied to
the interval, or to the analysis, stays at slope 0.

\subsection{Contributions}
\label{sec:contributions}

\begin{enumerate}
\item \textbf{Which partials move.} That a decoder invents rather than
transmits above a band edge is the premise of bandwidth extension
\citep{dietz2002sbr,nagel2009harmonic,choi2025nsbg}; new here is where the
invented content lands. In the decoders that show the effect, the fundamental
and the partials below the edge stay put, and those above it move most of the
way onto the harmonics of the nearest 12-TET pitch. Two measurements summarise
this: the \emph{edge}, the lowest partial the decoder regenerates, and the
\emph{ladder fraction}, how far the partials at or above it move toward the
grid. Section \ref{sec:spectral-main} reports both.
\item \textbf{The ladder follows the corpus.} Fine-tuning only the
decoder leaves the tokens bit-identical and moves the residual with the
corpus: retuning it by $+33$ cents moves the residual's zero crossing by $\RetuneShift \pm \RetuneSeedSD$ cents at seed-level spread, a prediction entered in the
released pre-registration's amendment log before the arm ran. An extender trained from scratch fills the band above EnCodec's
\ExtEdge{}~kHz edge. It places its invented partials \ExtLadder{} [0.55, 0.81]
of the way to the grid on a grid-peaked corpus, \ExtFlat{} [0.00, 0.28] on the
same audio flattened, and 0.09 on synthetic harmonics that never carried a
grid. EnCodec's own corpus is not public, so the causal claim is the general
one: changing a decoder's corpus changes its ladder. In a decoder already
trained, only \CausalSpecificBias{} cents of its \BiasOffGrid{} cents is isolable.
\item \textbf{A measurement hazard, and its fix.} A full-band harmonic fit
reads the invented band. On real music the frame-based estimator reads \CorpusBias{} cents, against the
\FrameBased{} the same estimator reads on the 440~Hz tone. A round trip
switches 22 of 200 Carnatic and 11 of 60 Turkish makam recordings to fitting
12-TET better than their own corpus's measured degrees. That is a confound in
\citet{qin2019tuning}'s sense. A period tracker is largely spared, the Carnatic flip rate falling to
3\% under pYIN \citep{mauch2014pyin}; how far salience-based tools inherit it
depends on how much weight they place above the edge (Table \ref{tab:weightshare}). Fitting only below the edge takes both corpora from \SvaraDiff{} and
\MakamDiff{} cents of added degree error to \SvaraDiffBand{} each, both
intervals covering zero. Most of the error it removes is generic codec damage
(Section \ref{sec:downstream}).
\end{enumerate}
\vspace{-5mm}

\subsection{Related work}
\label{sec:related}

Two things about this were already known, and neither locates the effect.
A decoder may synthesise the spectrum above a band edge rather than transmit
it: spectral band replication in HE-AAC \citep{dietz2002sbr}, the folding in
Opus's CELT layer \citep{valin2012opus}, and regeneration now designed on purpose \citep{choi2025nsbg}. Copy-up translates by a frequency offset, misplacing partials against the input's ladder (a mismatch harmonic transposition \citep{nagel2009harmonic} was built to remove), and carries no frequency prior, so that displacement is uncorrelated with 12-TET. And neural synthesis pulls output tuning toward 12-TET.
\citet{berendes2025tuning} shift recordings to non-standard tunings, pass them
through mel-to-audio vocoders, and find the output clustered near A4 = 440~Hz,
at up to 18.7 cents; their listening test finds that tuning affects perceived
quality. \citet{berendes2026finetuning} then fine-tune BigVGAN-V2 to preserve
it. \citet{digiorgi2022stablepitch} report mel
inversion destabilising pitch on sustained notes, and \citet{qin2019tuning}
that tuning frequency confounds music classifiers. Our downstream claim is
the same confound with the codec in the role of the tuning shift,
established by the intervention method of
\citet{rodriguezalgarra2019interventions}. The corpus explanation is \citeauthor{berendes2025tuning}'s, who also report the bias shrinking as mel bands and sampling rate rise, an information-loss reading our band edge locates in frequency. Our claim is narrower, and the distinction is one of unit and of evidence
rather than of degree (Table \ref{tab:berendes}); Appendix
\ref{sec:priorwork} sets the boundary out claim by claim.

\begin{table}[t]
\caption{\textbf{The boundary against prior work on tuning bias.} The
difference is what is measured and what licenses the corpus explanation, not
the size of the effect reported.}
\label{tab:berendes}
\begin{center}
\footnotesize
\begin{tabular}{@{}lll@{}}
\toprule
 & \textbf{\citet{berendes2025tuning,berendes2026finetuning}} & \textbf{This paper} \\
\midrule
Unit measured      & whole recording        & individual partial \\
Fundamental        & not separated          & measured, and it stays put \\
Location of effect & not localised          & above an edge that rises with bitrate \\
Corpus evidence    & correlational, plus    & intervention: retuning by $+33$ cents \\
                   & fine-tuning mitigation & moves the grid $\RetuneShift \pm \RetuneSeedSD$ cents, \\
                   &                        & every arm reading identical tokens \\
Consequence        & perceived quality      & tuning analysis of non-Western corpora \\
\bottomrule
\end{tabular}
\end{center}
\end{table}

A full-band estimator forming one pitch across partials, so that displaced upper ones move the reading while the fundamental stays put, is the algorithmic analogue of virtual pitch \citep{terhardt1982pitch}; new is the spectral condition a codec creates to trigger it. A decoder can also emit tones fixed by its upsampling operator rather than its corpus \citep{pons2021upsampling,odena2016checkerboard}, which registration cannot separate from a learned grid but the retuning of Section \ref{sec:causal} can.

The question falls between literatures that rarely meet. Codec design has turned toward the tokeniser role \citep{ye2024xcodec, liu2024semanticodec, bigcodec2024, yang2023hificodec, du2023funcodec} while evaluation, even varying one factor \citep{gichamba2026probing, wang2026generalize, altwlkany2025biases}, scores recorded audio, which averages the residual's structure away. Bandwidth extension \citep{kuleshov2017superres, liu2023audiosr} and vocoders regenerate spectrum a signal does not carry and inherit their corpus's statistics, and a low-bitrate decoder is both; spectral losses are poor at pitch
\citep{turian2020loss} and GAN generators carry systematic pitch error
\citep{morrison2022cargan}. Music information retrieval builds corpora on tuning systems 12-TET does not describe
\citep{serra2011multicultural, uyar2014makamcorpus, bozkurt2014makamreview,
srinivasamurthy2021saraga, mehta2025musicforall}.

\section{Measuring the codec transfer function}
\label{sec:method}

\subsection{Codecs and the transfer function}
\label{sec:transfer}

A neural audio codec comprises an encoder, a residual vector quantiser and
a decoder, at $R/D$ bits per latent dimension for a rate $R$ over $D$
dimensions, all three learned from a
training corpus (Appendix \ref{sec:quantiser}). The symbols the results use are below and in full in Appendix
\ref{sec:notation}; the quantiser account defines its own where they are
used.

\smallskip
\noindent\begin{tabular}{@{}ll@{\quad}ll@{}}
$\theta$ & interval put in, cents & $\sigma$ & registration slope: 1 absolute, 0 interval \\
$r_C(\theta)$ & interval read back minus $\theta$, cents & $f_{\mathrm{e}}$ & band edge, kHz: lowest regenerated partial \\
$\delta$, $\delta_0$ & grid distance of the interval; of the tone & $s_k$ & displacement of partial $k$, cents \\
$b$, $\tilde b$ & grid bias and its off-grid median, cents & $\ell_k$ & $s_k$ as a share of $kf_0 \!\to\! kf^\star$ \\
$d$ & detuning of the reference, cents & $\bar\ell$ & mean $\ell_k$ from $f_{\mathrm{e}}$ up; $\bar\ell_r$: regenerated \\
$H_k$ & partial $k$, in figures and tables & $f^\star$ & the 12-TET pitch nearest $f_0$ \\
\end{tabular}
\smallskip

\paragraph{Transfer function.}
Let $x(\theta)$ be a stimulus in which a single property takes the value
$\theta$, and let $\mathcal{E}$ be an estimator that recovers that property
from a waveform. The \emph{transfer function} of the codec along $\theta$ and
its residual are (medians over the random phases and gains of repeated
trials are reported)
\begin{equation}
T_C(\theta) \;=\; \operatorname*{med}_{\text{trials}} \mathcal{E}\big[C(x(\theta))\big],
\qquad
r_C(\theta) \;=\; T_C(\theta) - \theta .
\label{eq:transfer}
\end{equation}
A corpus-averaged loss scores any two residual maps with the same marginal distribution identically; the transfer function keeps the map.

\subsection{The grid, the signed metric and what we report}
\label{sec:metricdef}
For the pitch probe $\theta$ is a musical interval in cents. Let
$g(\theta) = 100\cdot\operatorname{round}(\theta/100)$ be the nearest 12-TET
interval and $\delta(\theta) = \theta - g(\theta) \in [-50, 50]$ the signed
distance, $\operatorname{round}$ taken half-to-even; at $|\delta| = 50$ the tone is
equidistant from two grid points, so \emph{toward the grid} is a convention
there (5\% of a sweep). \emph{Grid bias} is the residual's component
directed toward the grid,
\begin{equation}
b(\theta) \;=\; \operatorname{sign}\!\big(g(\theta) - \theta\big)\cdot r_C(\theta)
\;=\; -\operatorname{sign}\!\big(\delta(\theta)\big)\, r_C(\theta),
\label{eq:bias}
\end{equation}
so $b(\theta) > 0$ means the interval was read as moved toward the Western
semitone grid. The main text gives every verdict in one bias statistic, the \emph{off-grid bias} $\tilde b$: the median of $b$ over trials with $|\delta| \ge 30$, which
leaves out the near-grid region where the bias is small by construction. Two companions recur, and neither is interchangeable with it. The first is the
all-trial median, \BiasEncodec{} cents at 3~kbps. It reads smaller, and it
carries (P2), the quantiser bypass, the rate sweep and repeated coding. The
second is the amplitude $A$ of a sinusoid fitted in $\delta$, \AmpEncodec{}. It
reads larger, because a sinusoid overshoots a saturating profile, and it
carries the causal arms, whose contrasts are in amplitude. Table \ref{tab:statmap} repeats this map with its reasons. \emph{Pull} names the phenomenon, and of a condition it names the verdict of
Section \ref{sec:regtest}. It is never itself a statistic. One more recurs: the
\emph{attractor}, where the residual crosses zero.

Intervals on the pitch sweeps are trial bootstraps within one sweep. On the headline row, EnCodec at 3~kbps and 440~Hz, that interval is $\pm1.5$
cents at the Bonferroni $z = 2.84$, a standard error of 0.52. That is wider
than the between-run sd of 0.12 cents which five end-to-end repetitions give.
Folding the sd in leaves the registration verdict untouched, and gives a
stricter reading of the pull count of Section \ref{sec:c4} (Appendix
\ref{sec:betweenrun}).

\subsection{The registration test}
\label{sec:regtest}
A 100-cent-periodic residual is not by itself evidence of a learned grid. Any
quantiser produces a residual with the period of its own cells, and so may the
estimator. A learned grid has its zero crossings at 12-TET \emph{pitches},
a statement about absolute frequency, so detuning the reference by $d$ cents
separates two hypotheses: under absolute anchoring the profile translates by
$d$, under interval anchoring it does not. Regressing the fitted sinusoid's
phase on $d$,
\begin{equation}
\varphi(d) \;=\; \varphi_0 + \sigma\,(2\pi/100)\,d,
\qquad
\sigma = 1 \text{ if anchored to pitch}, \quad
\sigma = 0 \text{ if to the interval},
\label{eq:registration}
\end{equation}
makes the slope $\sigma$ the test that tells the two apart. It establishes anchoring to absolute pitch, not a temperament. A
condition
\emph{registers} when its 95\% interval lies \emph{inside} $1 \pm 0.15$, a margin fixed before Table \ref{tab:c4} was computed. This is an equivalence test, not a failure to
reject. The margin is wide against the precision we reach, so on this data
it discriminates on location and not on width (Table \ref{tab:c4}).

Registration is necessary and not sufficient: any structure fixed in absolute
frequency registers, and Appendix \ref{sec:classical} shows a classical codec
whose slope passes on a residual too small to carry a phase. We claim a learned grid
only where registration meets the \emph{pull} rule, a condition \emph{pulling}
when its on-grid phase lies within $45^\circ$ of $180^\circ$ and its adjusted
off-grid bias interval clears zero. Amplitude and octave-constant period are
supporting checks, not part of it (Appendices \ref{sec:regderiv} and \ref{sec:octave-full}). On our data every condition outside the phase window also fails the bias window, so the bias interval decides every verdict.

\subsection{What the estimator reads: band edge and ladder fraction}
\label{sec:edgedef}
A harmonic-fit estimator combines the first eight partials into one number,
so its residual does not say which partials moved; we therefore read the
decoded spectrum directly. Let $\hat f_k$ be the power-weighted centroid of the
lines near the $k$th input partial $kf_0$: those within 100 cents of it and
within 6~dB of the strongest among them. That is one line except at the
edge itself (Figure \ref{fig:spectral}b). Let $f^\star$ be the 12-TET pitch
nearest $f_0$, and $\delta_0 = 1200\log_2(f_0/f^\star)$ the tone's own
detuning; the \emph{chromatic pitch} of a partial is the 12-TET pitch
nearest $kf^\star$. The two coincide only for $k$ a power of two: at $k = 5$
and $7$ the chromatic pitch sits 13.7 and 31.2 cents from $kf^\star$, which
is why the two targets are not interchangeable below. The per-partial
displacement and its \emph{ladder fraction} are
\begin{equation}
s_k \;=\; 1200\log_2\!\frac{\hat f_k}{k f_0},
\qquad
\ell_k \;=\; -\frac{s_k}{\delta_0},
\qquad
f_{\mathrm{e}} \;=\; \min\big\{ k f_0 : \text{partial } k \text{ regenerated}\big\},
\label{eq:ladder}
\end{equation}
so $\ell_k = 0$ for a partial left on the input's harmonic ladder and
$\ell_k = 1$ for one moved onto the grid pitch's ladder (a decoder that
does this \emph{regrids}). They are anchors, not bounds: $\ell_k$ is a ratio, so a partial that
overshoots its target takes a value above 1 (Appendix \ref{sec:spectral}). The \emph{band edge}
$f_{\mathrm{e}}$ is the lowest regenerated partial, right-censored at
$0.95 f_{\mathrm{s}}/2$ when there is none. An edge reported per condition
is a mean over the registers where it resolves, so it need not be a multiple
of $f_0$. $\bar\ell$ is read at $|\delta_0| \ge 20$, on the tone's own detuning rather
than the interval's, where its denominator is off zero. Across 5 to 50 it is
flat, so it is a fraction and not a saturating displacement (Appendix
\ref{sec:spectral}).

Regeneration is scored on level \emph{and} placement. Partial $k$ counts as
transmitted when its decoded line is within 6~dB of the input's. It counts as
regenerated when it has fallen more than 10~dB below that \emph{and} the
strongest line within 100 cents sits elsewhere. The second clause conditions on placement, and so, through Equation
\ref{eq:ladder}, does the edge. Dropping that clause gives the
\emph{level-only} reading, which admits attenuated partials that did not move.
Where such a partial sits below the edge, it lowers both the edge and
$\bar\ell$ (Appendix \ref{sec:confirmatory-pass}). The edge is a minimum, not a boundary: Table \ref{tab:spectral} shows unmoved partials above it, and $\bar\ell$ averages over them rather than hiding them. Taken over the regenerated partials alone, the same mean is the
\emph{conditional} ladder fraction $\bar\ell_r$. The estimator weights partial $k$ by
$w_k \propto k^2|X_k|^2$, so its residual is a weighted mean of the $s_k$;
weighting the eight partials equally instead gives the \emph{uniform-weight
reading} of Appendix \ref{sec:pullshare-def}.

\subsection{Stimuli, estimation and controls}
\label{sec:method-pitch}
\label{sec:metrics}

\paragraph{Stimuli and estimation.}
Each stimulus is a pair of harmonic complex tones in sequence, the first
at a reference $f_0$ and the second at $f_0\,2^{\theta/1200}$, with $1/n$
partial amplitudes and phases redrawn per repetition. The pitch probe uses
eight partials over 500~ms, the spectral sweep twelve over one second. The
interval sweeps 0 to 1200 cents in 5-cent steps at twenty draws and the
reference at eleven values spanning a semitone in 10-cent steps:
$241\times11\times20 = 53{,}020$ trials, the 100-cent reference folding onto
0, repeating at 220 and 880~Hz. Further sweeps cover four octaves, three spectral envelopes, a population grid of six envelopes by four registers, a pure sinusoid control and, for speech codecs, a source-filter vowel (Appendix \ref{sec:generator}).

$F_0$ is estimated by YIN \citep{decheveigne2002yin} seeding a harmonic
least-squares refinement over the first eight partials, the coarse stage
blind to the synthesis parameters. A learned tracker \citep{kim2018crepe, gfeller2020spice} is excluded
because, trained on music, it would carry the prior we are measuring; on uncoded stimuli our error stays at or under $5\times10^{-4}$ cents. The
independent unit is a reference pitch at one register in one timbre. The off-grid bias and the interval deciding the pull are percentile
bootstraps over one condition's trials at the on-grid reference. The
resampling unit is the trial, so those intervals cover scatter between
trials and cover nothing over detunings, registers or timbres (Appendices
\ref{sec:population}, \ref{sec:resampling}).
The only exclusion applied to trials is a tracking gate at 200 cents from
nominal. Where we report a \emph{band-limited} reading, it is this same
estimator with the partial set truncated to those below that condition's
measured band edge, so it reads the transmitted band alone and fits nothing
the decoder invented (Appendix \ref{sec:resampling}).
Spectral-sweep tones are analysed over their steady 0.9~s with a Hann window zero-padded to $2^{20}$ points (0.09-cent bins at 440~Hz and 24~kHz), recording every line's displacement and level around each input partial, so moved, split and added lines are distinguishable.

\paragraph{Codecs.}
We evaluate EnCodec \citep{defossez2022encodec}, DAC \citep{kumar2023dac},
Mimi \citep{defossez2024moshi}, SpeechTokenizer
\citep{zhang2024speechtokenizer}, SNAC \citep{siuzdak2024snac} and
WavTokenizer \citep{wavtokenizer2025}; an operating point is a
bitrate or a count $Q$ of residual quantiser stages (Appendix
\ref{sec:checkpoints}). Twenty-six further checkpoints, their ladder fractions unread while the mechanism was formed, are held out for the pass Section \ref{sec:causal} reports: twenty from untouched families spanning eighteen systems, and six of the above, the refused SNAC 24k among them (Appendix \ref{sec:confirmatory-pass}). A further fifteen, untouched by either earlier set, carry the registered pass (Section \ref{sec:causal}). Figure
\ref{fig:conditions} also carries BigVGAN \citep{lee2023bigvgan}, a neural
vocoder, and Opus, MP3 and HE-AAC as classical controls; Vocos
\citep{siuzdak2024vocos}, a second decoder read on another codec's tokens,
enters through the held-out pass. 

\subsection{A quantiser account, as the foil}
\label{sec:theory}

The hypothesis we pre-specified places the residual in the quantiser: a
codebook learned from 12-TET music rounds an off-grid pitch toward an
on-grid one. It predicts a sawtooth residual in $\delta$ (P1), a positive
off-grid bias (P2), a bias falling as $2^{-mR/D}$ in bits per latent dimension, with $m$ set by the dominant error term (P3), and registration to absolute pitch (P4). Appendices
\ref{sec:quantiser} to \ref{sec:derivation} state and derive these, and record that EnCodec runs outside the assumed regime, so (P3) is a remark rather than a test.

\section{Results}
\label{sec:pitch}

\paragraph{What was fixed in advance.} The pre-registration fixed Section \ref{sec:theory}'s four predictions, the pull rule, the registration window, the tracking gate and two speech tests on FLEURS \citep{conneau2022fleurs}. Of these, registration and (P2) hold, (P1) fails and (P3) is out of regime (Appendix \ref{sec:foil-full}). Three sets of results are exploratory and unadjusted: the band edge and ladder fraction (Section \ref{sec:spectral-main}), the fine-tuning arms (Section \ref{sec:causal}) and the readings on real recordings (Section \ref{sec:downstream}). The fine-tuning arms carry one exception, since their $+33$-cent prediction was logged before that arm ran. Only the registered pass of Section \ref{sec:causal} tests the band-edge account under a plan fixed in advance (Appendices \ref{sec:confirmatory}, \ref{sec:confirmatory-pass}).

\subsection{The residual is anchored to absolute pitch}
\label{sec:c4}
\label{sec:generality}

For EnCodec at 3~kbps the registration slope of Equation
\ref{eq:registration} is \SlopeEncodec{} \SlopeEncodecCI{}, inside the pre-specified window. With no codec the bias is \IdentityBias{} cents. The anchoring holds at 220 and 880~Hz.

The median off-grid bias over the stimulus population is $\tilde b =
\PopMedian{}$ cents \PopMedianCI{}. That is the size of the effect for a
full-band harmonic fit. The population is twenty-four stimuli: six spectral
envelopes at four registers. Its interval is a bootstrap over envelopes and
registers, read as spread rather than coverage (Table \ref{tab:population},
Figure \ref{fig:population}). Conditions are compared on one tone throughout, a 440~Hz complex, which reads
\BiasOffGrid{} cents through EnCodec. That sits at the population's 92nd
percentile, and across four octaves the bias runs 2.75 to \BiasOffGrid{} (Table
\ref{tab:registeredge}).

\begin{figure}[t]
\centering
\includegraphics[width=0.93\linewidth]{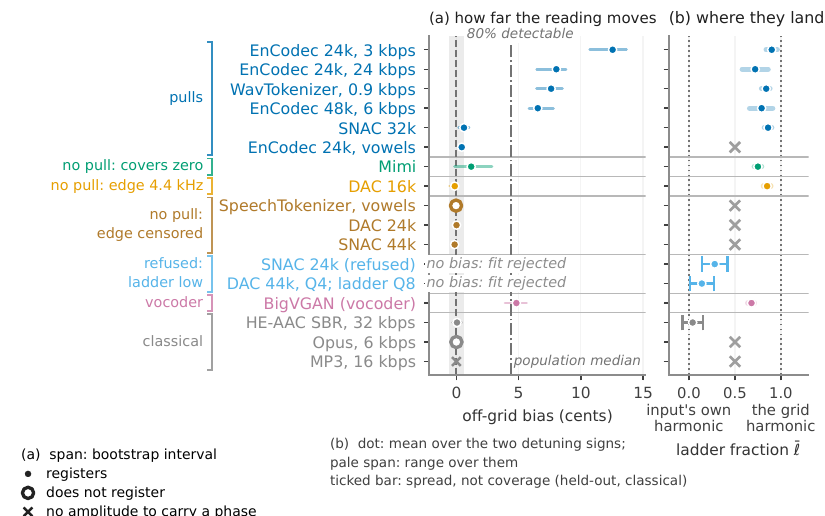}
\caption{\textbf{Which conditions pull, and where their partials land.} (a) Off-grid bias $\tilde b$ at 440~Hz, Bonferroni over eleven neural rows; grey band, $\pm$0.60, the largest of the four null bounds, not Mimi's 2.00; $\times$, no phase. (b) Ladder fraction $\bar\ell$, DAC 16k's at 880~Hz, DAC 44k's at Q8; $\times$, edge not resolved.}
\label{fig:conditions}
\end{figure}

\paragraph{Six of eleven conditions pull.} Eleven of the thirteen neural
conditions are measurable, the guards of Appendix \ref{sec:refused} refusing
DAC 44k and SNAC 24k. Ten register inside the $1 \pm 0.15$ margin
\citep{schuirmann1987tost}, and SpeechTokenizer registers only under the
estimator's cross-check. At the 440~Hz reference, six of the eleven pull under the pre-specified rule:
four EnCodec conditions, WavTokenizer and SNAC 32k. Three of those EnCodec
conditions and WavTokenizer pull by more than five cents, and hold under every
variance treatment. SNAC 32k and EnCodec on vowels pull by under a cent, and
both sit below their own detection floors. The count is therefore six on trial
intervals, five once run-to-run variance is folded in, and four under the
strictest fold (Appendix \ref{sec:betweenrun}). The nulls differ in kind. The step edge explains DAC 16k's: it pulls at 880 and
1760~Hz, where partials clear its edge, though the soft form predicts a 440~Hz
pull we do not measure. The three censored nulls have no resolvable edge, so
the account makes no prediction for them, as it makes none for the censored
vowel pull. Mimi's is a non-detection rather than a bounded null (Table
\ref{tab:c4}, Appendix \ref{sec:dacpower}).

\paragraph{Speech and classical codecs.} On speech, neither pre-registered
FLEURS test supports its prediction (Appendix \ref{sec:speech}). On a
source-filter vowel, EnCodec's bias is under half a cent and
SpeechTokenizer's covers zero. A learned grid predicts that the classical controls will not pull, and they do
not. Opus \citep{valin2012opus} and MP3 \citep{brandenburg1999mp3} stay put.
HE-AAC at 32~kbps, with its SBR crossover set to EnCodec's \ExtEdge{}~kHz edge,
leaves those partials at $\bar\ell = 0.04$ against EnCodec's 0.90 (Appendix
\ref{sec:sbr}).

\subsection{Where a decoder regrids, and where its edge sits}
\label{sec:spectral-main}
\label{sec:not-codebook}

\begin{table}[t]
\caption{\textbf{Which partials move.} Displacement of each decoded partial, cents, EnCodec 24k at 3~kbps, 440~Hz, $\delta_0 = \pm 40$; means over repetitions; H3, at the edge, splits across two lines and reads at their centroid. Other bitrates are in Table \ref{tab:spectral}.}
\label{tab:partials}
\begin{center}
\scriptsize
\setlength{\tabcolsep}{4.5pt}
\begin{tabular}{lrrrrrrrr|r}
\toprule
$\delta_0$ & \textbf{H1} & \textbf{H2} & \textbf{H3} & \textbf{H4} & \textbf{H5} & \textbf{H6} & \textbf{H7} & \textbf{H8} & \textbf{Estimator} \\
\midrule
$-40$ & $-0.0$ & $+0.0$ & $+26.9$ & $+40.2$ & $+51.9$ & $+42.1$ & $+35.1$ & $+44.6$ & $+20.7$ \\
$+40$ & $-0.2$ & $-0.0$ & $-24.0$ & $-37.9$ & $-27.5$ & $-35.1$ & $-42.8$ & $-37.5$ & $-16.9$ \\
\bottomrule
\end{tabular}
\end{center}
\end{table}

The fundamental stays put and the invented partials move (Table \ref{tab:partials}). For EnCodec the line at $f_0$ sits within \CodecFundMax{} cents of the input,
on the mean over repetitions and at each of three bitrates, with no companion at
the 12-TET frequency above $-25$~dB. At these registers every partial below the
edge stays within 2 cents. Above the edge, at 3~kbps, partials land 0.95 and
0.90 of the way to the grid harmonic at 220 and 440~Hz, where the edge resolves.
At 880~Hz they land 0.79 of the way, the edge there falling between attainable
partials (Table \ref{tab:registeredge}). A vocoder behaves differently. BigVGAN
places its partials \VocLadderMean{} of the way \emph{and} moves the fundamental
by \VocFundMove{} cents, so a recording-level estimate
\citep{berendes2025tuning} cannot separate the two.

The edge rises with bitrate. For EnCodec 24~kHz it moves from the second partial at 1.5~kbps to the fifth at
24~kbps, about 0.9 to 2.2~kHz at a 440~Hz reference (Figure
\ref{fig:bandedge}b). The bias falls as the edge rises, from \BiasOffGrid{}
cents at 3~kbps to 8.03 at 24~kbps on the 440~Hz tone. The target is close to
the ladder of $f^{\star}$, but not exactly it. The $k = 5$ line lands on its
chromatic pitch while $k = 7$ follows $7f^{\star}$, leaving a $+1.6$-cent mean
gap between the two targets. That gap is arithmetic and present without any
codec, and it accounts for part of the fine-tuned arm's 6.9-cent attractor
(Section \ref{sec:causal}; Appendix \ref{sec:spectral}).

\paragraph{Where an edge resolves, a ladder sits above it.} Seven of the eleven measurable conditions resolve an edge. All seven place
their invented partials most of the way onto a grid, with $\bar\ell$ running
0.72 to 0.90. Two of the seven rest on one partial, and DAC 16k is read at
880~Hz (Tables \ref{tab:bandedge}, \ref{tab:blindscore}). What $\bar\ell$ says
is where invented partials land, not whether a condition pulls: Mimi does not
pull at 440~Hz yet reads 0.75.

\paragraph{What $\bar\ell$ also measures.} Averaged over every partial at or above the edge, $\bar\ell$ mixes two things:
how many partials a decoder regenerates, and how far it moves each. Over the
twenty-six held-out checkpoints of Section \ref{sec:method-pitch} it correlates
with the regenerated count at $\rho = 0.924$. Eight of them share EnCodec's \ExtEdge{}~kHz edge and span 0.26 to 0.83 in $\bar\ell$ while regenerating two to six
partials. Over the regenerated partials alone, $\bar\ell_r$ spans 0.62 to 0.84
(Appendix \ref{sec:confirmatory-pass}). The same mixing is why EnCodec 24k's
$\bar\ell$ falls from 0.90 at 3~kbps to 0.72 at 24~kbps: above a higher edge, a
larger share of the partials stay unmoved (Table \ref{tab:bandedge}). The edge and the
ladder fraction are therefore descriptions, not a clean split between code and
decoder. The causal contrasts of Section \ref{sec:causal} avoid the confound,
since every fine-tuned EnCodec arm regenerates every partial above one shared \EdgeTuned{}~kHz edge.

\paragraph{Scoring rule.} Scoring regeneration on level alone does not
condition on where a partial lands. It reads EnCodec at 3~kbps at 0.78 rather
than 0.90, the primary ladder fractions at \BlindLo{} to \BlindHi{} rather than
0.72 to 0.90, and over the held-out rows moves four decoders below the 0.70 boundary of the \emph{ladder} tier defined in Section \ref{sec:causal} (Appendix
\ref{sec:confirmatory-pass}). We report the placement-conditioned rule, frozen before the held-out pass, with the level-only readings beside it.

\paragraph{The quantiser account does not explain the effect.} Its sawtooth prediction (P1) fails (Appendix \ref{sec:foil-full}), and removing the quantiser at a matched 2.2~kHz edge leaves the 24~kbps condition's all-trial bias within between-run spread, so the effect does not \emph{require} a coarse quantiser. The bypass bounds the account rather than excluding it (Appendix \ref{sec:quantiser}).

\subsection{The grid a decoder uses follows its corpus}
\label{sec:causal}

\begin{figure}[t]
\centering
\includegraphics[width=0.88\linewidth]{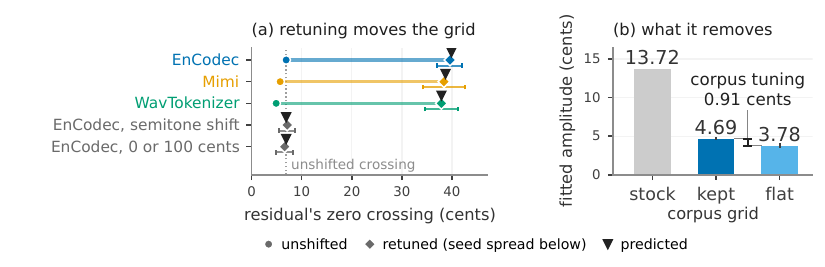}
\vspace{-2mm}
\caption{\textbf{Retuning the corpus moves the grid, on GTZAN.} (a) Families above, controls below; triangles, predicted crossings; dotted, the unshifted arm's. (b) Amplitude: un-fine-tuned, the magnitude-matched control and the flattened arm; the last two differ by 0.91, \CausalSpecificBias{} in $\tilde b$; $\pm$1 sd, tuned arms.}
\label{fig:attractor}
\end{figure}

Every EnCodec corpus arm fine-tunes the one EnCodec decoder for 4000 steps with
encoder and quantiser frozen. All arms therefore read bit-identical tokens and
share one \EdgeTuned{}~kHz edge. They differ only in the tuning of the GTZAN
\citep{tzanetakis2002gtzan} clips they are trained on: unmodified; resampled by
a semitone; resampled by 0 or 100 cents per clip; flattened by a uniform offset
of 0 to 100 cents; retuned by $+33$ cents; and quantised to 24-TET. The two
resampled arms keep the grid, and the second is matched in magnitude to the
flattening, so we call it \emph{magnitude-matched} below. Unmodified, GTZAN concentrates near 12-TET, at a within-semitone
peak-to-mean of \MusicPeak{} against a \PeakNullMusic{} floor (Table
\ref{tab:corpora}). Fine-tuning on any of them removes most of the effect, partly because the edge rises from \EdgeStock{} to \EdgeTuned{}~kHz (Appendix \ref{sec:causal-full}).

\paragraph{Retuning moves the grid by about the predicted amount.} The decoder
fine-tuned on unmodified clips has its attractor at 6.9 cents. Retuning the corpus by $+33$ cents moves it to \AttractorRetune{}
\AttractorRetuneCI{}, against $6.9 + 33$ predicted: a displacement of $\RetuneShift \pm \RetuneSeedSD$ cents at seed-level spread (Figure \ref{fig:attractor}a). Its partials
follow, landing \LadderRetune{} of the way to the retuned ladder and
\LadderRetuneTET{} to 12-TET. The 24-TET arm behaves as its corpus predicts.
That corpus peaks at \QuarterPeakZero{} times its mean at 12-TET pitches and
\QuarterPeakFifty{} at quarter-tones. A sinusoid of 50-cent period fits its
residual with amplitude \AmpQuarter{} cents at $R^2 = 0.71$, where one of
100-cent period collapses to 0.06, so the 50-cent component dominates (Table
\ref{tab:relocate}). Moving the audio without moving its grid does nothing: the
two grid-preserving controls keep ladder fractions of \CtrlSemitone{} and
\CtrlMixed{} against \LadderHi{} unmodified. The $+33$ arm reconstructs as well
as its control, so a worse decoder cannot explain the shift (Table
\ref{tab:fidelity}). The shift also transfers to Mimi and WavTokenizer, whose
crossings both move about 33 cents on seed-level spread (Appendix
\ref{sec:causal-full}).

\paragraph{Flattening removes a third of the ladder.} Flattening the corpus takes its peak-to-mean to 1.07 against a \PeakNullMusic{} floor. Over
five seeds that drops the ladder fraction to \LadderFlat{}, against \LadderHi{}
unmodified and \CtrlMixed{} on the magnitude-matched control, a comparator
chosen from three once they had run. Over ten independent draws of the offsets,
flattening lowers $\tilde b$ by \CausalSpecificBias{} cents [0.74, 1.00] more
than the magnitude-matched control does (Figure \ref{fig:attractor}b). A
flattened corpus is also harder to model. But the flattened arm's
reconstruction cost is 0.005 on the training objective, whose 95\% upper bound
sits at the size of an under-trained arm's deficit that left its ladder in
place (Table \ref{tab:fidelity}).

\paragraph{A non-Western corpus, and an extender trained from scratch.} A decoder fine-tuned on Saraga \citep{srinivasamurthy2021saraga} lands 0.81 of
the way to that corpus's own histogram of Carnatic scale degrees (svaras), and
0.22 of the way to 12-TET. That arm's reconstruction deficit is the largest
here, so it rests on direction alone (Appendix \ref{sec:downstream-full}). A bandwidth extender trained from
scratch at EnCodec's \ExtEdge{}~kHz edge, with no pre-trained corpus behind it,
places its partials
\ExtLadder{} [0.55, 0.81] of the way to the grid on music as recorded, \ExtFlat{} [0.00, 0.28] on the same audio flattened and 0.09 on uniformly tuned harmonics, so a generative
prior does not default to 12-TET (Appendix \ref{sec:bwe}).

\paragraph{Held-out and registered passes, as consistency checks.} We froze the edge, the ladder fraction and a three-tier rule: \emph{ladder} for
$\bar\ell \ge 0.70$, \emph{part} for 0.20 to 0.70, \emph{input's} below 0.20.
We then scored twenty-six held-out checkpoints, each tier predicted from
architecture and bitrate. On the twenty from untouched families the rule is
right on 12, against 10 for always predicting \emph{part} (exact McNemar $p =
0.815$). We next registered the rule, that comparator and the sample size, and
only then scored \ConfN{} fresh checkpoints. Each tier was predicted from how
many of the probe's eight partials clear that checkpoint's measured edge, 6 to
8 for \emph{ladder}, 2 to 5 for \emph{part} and fewer for \emph{input's},
before its ladder fraction was read. The rule is right on \ConfHits{} against
the comparator's \ConfConst{} (exact McNemar $p = \ConfP$). Always predicting
\emph{ladder} is not distinguishable from the rule ($p = \ConfMajLo$), and that
tier is the most common in this sample, so it is knowable only after scoring.
Read continuously rather than in tiers, the same rows correlate at $\rho =
\ConfRho$ ($p = \ConfRhoP$). That is a post hoc reading and it inherits the
same count relation. About thirty checkpoints give 85\% power at the win rate
this pass observed (Appendix \ref{sec:confirmatory-pass}).

\subsection{Real recordings: size, direction and a remedy}
\label{sec:ecological}
\label{sec:downstream}

\paragraph{Size.} Read frame by frame, EnCodec at 3~kbps gives \CorpusBias{} cents
\CorpusBiasCI{} on tuning-flattened GTZAN and \CarnaticBias{}
\CarnaticBiasCI{} on Saraga. Both are about two fifths of the \FrameBased{}
this pipeline reads on the 440~Hz tone. The account predicts a register split,
and there is one: the bias is \RegDiff{} cents \RegDiffCI{} larger where
partials clear the edge on Saraga, and \RegGtzanDiff{} \RegGtzanDiffCI{} on
GTZAN. Under Opus there is no such split (Appendix \ref{sec:tuninganalysis}). On isolated notes the pitch reading vanishes though the partials still regrid
(Appendix \ref{sec:realmusic}; Table \ref{tab:bandedge}). Nor does the reading
carry to every family that pulls on tones. WavTokenizer, which places its synthetic partials \WavLadderFlat{} and \WavLadderSharp{} of the way onto the grid, gives a frame-level
bias on Saraga of $+0.05$ cents $[-0.32, +0.39]$, an interval covering zero. It
also yields usable frames from fewer clips than EnCodec does, so an absent pull and degraded tracking are not separable here, and we report
it as a limit on scope (Appendix \ref{sec:wavtok-real}).

\paragraph{Direction.} After one round trip, 22 of 200 Saraga (Carnatic) and 11 of 60 Turkish makam
\citep{uyar2014makamcorpus} recordings switch to fitting 12-TET at A4 = 440~Hz
better than their own corpus's measured degrees, placed at each recording's
tonic. Against a distortion-matched Opus control, the Saraga discordant pairs
split 22 to 2 (exact McNemar, $p = 4\times10^{-5}$). An Opus control doing more
damage than EnCodec flips 3 of 200, against EnCodec's 22 (Appendix
\ref{sec:tuninganalysis}). On Saraga, \texttt{librosa.estimate\_tuning} \citep{mcfee2015librosa} moves
\LibrosaToward{} recordings toward 12-TET ($p = \LibrosaTowardP$). Against an Opus control at 4.6~kbps the paired excess in estimated tuning is 4.0 cents
[1.5, 15.0], but that control does less than half EnCodec's damage on this
metric and the excess does not survive a heavier one. Against Opus at 3.0~kbps,
which exceeds EnCodec at 13.0 cents against 11.0, the paired difference is 0.0
[$-$4.0, 4.0]. Magnitude here tracks total damage. Direction does not. At a
10-cent tolerance for reading a recording as equal-tempered, EnCodec
reclassifies 107 of 200 toward the grid against 1 away, while the heavier Opus
arm moves 20 toward and 41 \emph{away} (Appendix \ref{sec:librosa-matched}).

\paragraph{A downstream task.} On \MakamIdN{} recordings, enlarged from sixty, makam identification accuracy falls from \MakamIdCleanBig{} to \MakamIdCodedBig{}, a paired \MakamIdDrop{} \MakamIdDropCI{} (exact McNemar $p = \MakamIdP$, read descriptively: the set was enlarged); on the sixty, the controls lose 0.02 or less
(Table \ref{tab:downstream}).

\paragraph{The remedy.} Fitting only below the edge takes both corpora from \SvaraDiff{} and
\MakamDiff{} cents of added median scale-degree error to \SvaraDiffBand{}. Most
of what it removes is generic codec damage: the remainder against matched Opus
is 0.4 and 0.7 cents, neither excluding zero (Appendix
\ref{sec:tuninganalysis}). pYIN cuts the flip rate to 3\%, while still adding \PyinCost{} [0.2,\,1.2]
cents of degree error. Table \ref{tab:remedies} separates the remedies that make a reading reliable
from those that move the decoded partials, with each one's condition and cost.
Inside \texttt{estimate\_tuning} the remedy is one argument, \texttt{fmax}, and
it needs margin rather than the edge itself.
Cutting at the measured \EdgeStock{}~kHz edge halves the paired excess, to 2.0 cents
[1.0, 8.0], and only a cut below it, at 0.9~kHz, brings the interval to 1.0 [0.0, 3.0] and
over zero (Appendix \ref{sec:librosa-matched}).

\begin{table}[t]
\caption{\textbf{What each remedy fixes, what it needs, and what it costs.}
The two groups answer different problems: the first makes a pitch reading
reliable, the second moves the decoded partials themselves. No remedy does
both.}
\label{tab:remedies}
\begin{center}
\footnotesize
\setlength{\tabcolsep}{4pt}
\begin{tabular}{@{}p{2.9cm}p{3.4cm}p{2.7cm}p{3.3cm}@{}}
\toprule
\textbf{Remedy} & \textbf{Condition} & \textbf{Cost} & \textbf{Reach} \\
\midrule
\multicolumn{4}{@{}l}{\emph{Reducing the error in a pitch reading}} \\
Fit below the edge & measured edge, with margin below it, and transmitted
partials under it & none; one estimator argument & inert on 53\% of retained
frames; does not restore any partial \\
\midrule
\multicolumn{4}{@{}l}{\emph{Moving the decoded partials closer to the input}} \\
Raise the bitrate & rate headroom & eightfold rate, 3 to 24~kbps & moves the edge from \EdgeStock{} to 2.2~kHz; bias \BiasOffGrid{} to 8.03 cents, not removed \\
Fine-tune the decoder & a tuning-diverse corpus, and a decoder fine-tune &
none in fidelity: every arm improves on all four measures (Table
\ref{tab:fidelity}) & $\bar\ell$ \LadderHi{} to \LadderFlat{} when flattened;
relocates rather than removes, and does not transfer across traditions \\
\bottomrule
\end{tabular}
\end{center}
\end{table}

\paragraph{A decoder tuned on Saraga.} It nearly removes the Carnatic penalty, \SvaraDiffCarnaticFT{}
\SvaraDiffCarnaticFTCI{} against the \SvaraDiff{} cents stock coding adds. It
makes makam, which it never saw, \emph{worse}: \MakamCrossDiff{}
\MakamCrossDiffCI{} against \MakamDiff{}, flipping \MakamCrossFlip{} against
\TuningFlip{}. A pull toward 12-TET would cost both. Its \MakamCrossToward{}
makam flips all move toward Carnatic positions, a directional count with no
control arm (Appendix \ref{sec:downstream-dissoc}). The Carnatic half carries leakage, the makam half out-of-domain degradation, and two thirds of the Carnatic repair is generic fine-tuning (Appendix \ref{sec:downstream-full}).

\section{Conclusion}
\label{sec:discussion}
\label{sec:conclusion}

In every pulling condition that resolves a band edge, mostly EnCodec operating points, the decoder invents the partials above it near the harmonics of the nearest 12-TET pitch, and a full-band fit over them reports a displacement no partial underwent. Retuning the corpus by 33 cents moves the grid by \RetuneShift{} cents. On real recordings it shifts tuning analysis in one direction, reduced by fitting nothing above the edge. We make no audibility claim. Six limits bear on these numbers. The
band-edge account was formed after the pre-registered one, and its registered pass on fifteen fresh checkpoints reaches $p = \ConfP$, and \ConfMajLo{} against the most common tier. The comparison tone sits at its population's 92nd percentile, so the effect size we quote is the median, \PopMedian{} cents. Two of the six pull below their own detection floors. The isolable corpus component in a trained decoder is a lower bound. Downstream, the grid-attributable degree error does not exclude zero, and our fit weights the band above the edge more than a salience sum does (Table \ref{tab:weightshare}). Table \ref{tab:limits} lists the rest. Fine-tuning the decoder's corpus relocates the grid rather than removing it, so removing it is the open problem. Two extensions follow directly: running the Opus-matched and band-limited controls on the full makam set, which needs audio access we did not have, and extending the real-music analysis to further codec families.

\clearpage

\subsection*{Ethics statement}

This work characterises a decoder-side artefact of neural audio codecs
and uses only existing public corpora, with no human subjects and no new
data collection. Every corpus and checkpoint is used under its own licence and for research only; we redistribute no corpus audio, and the fine-tuned weights we release carry the licence of the checkpoint they derive from. GTZAN carries documented
faults \citep{sturm2013gtzan}, which Appendix \ref{sec:generator} argues
do not bear on the pooled within-semitone histogram we take from it. Two
further points bear stating. First, naming specific codecs
could be read as disparaging particular released systems; our claim
concerns a training-distribution effect whose size differs across codecs,
and the paper reports where each codec's band edge sits and what it
regenerates above it, not the
competence of any research group. Second, we analyse musical traditions
that are not our own, on published corpora and descriptions
\citep{uyar2014makamcorpus, bozkurt2014makamreview,
srinivasamurthy2014carnatic, srinivasamurthy2021saraga}. The degree
positions we score against are not taken from those traditions' theory
tables: they are estimated from each corpus's own recordings, because the
tables differ from measured practice by about the size of the effect
(Appendix \ref{sec:negative}). For makam a theory-table reading is also reported beside the measured one. The degree error is thus a displacement from measured practice rather than from a tradition's theoretical account. All statements concern measured deviations in cents, and the Western and Carnatic readings differ by 0.13 cents [$-0.5$, 0.8] (Appendix \ref{sec:equivalence}). Whether a displacement of this size inside one band of a complex tone is audible is a question the mistuned-partial and interval-discrimination literatures do not settle, as Appendix \ref{sec:causal-full} sets out.

\subsection*{Reproducibility statement}

The pitch experiments require no dataset: stimuli come from a short
deterministic script, so the central result reproduces from the released code
and publicly available checkpoints alone. The supplementary material contains the source code: the stimulus generator, the modules behind every summary statistic in the paper, and a reproduction guide mapping each table and figure to the module that produces it and each script this paper cites by name to the module that implements it. The same code is at \url{https://github.com/shivam-MBZUAI/which-partials-move}. Several of those modules recompute printed values from the paper's own columns, so a number can be checked without running a codec. All 146 raw result files (117 runs, of which nine are a cross-instance replication of the causal experiment, plus 29 files that carry no run sidecar), their sidecars, the scripts' output and the remaining figure scripts are released there, as are the weights of every fine-tuned decoder, EnCodec's, DAC's, Mimi's and WavTokenizer's, and of every bandwidth extender. The WavTokenizer and BigVGAN sweeps are counted separately from those files.
Five further results are counted separately: the \texttt{librosa} exposure count of Section \ref{sec:downstream}, the makam identification rerun at $n = \MakamIdN$, each of the two arms of the Saraga-tuned decoder in Table \ref{tab:downstream}, and the registered pass of Appendix \ref{sec:confirmatory-pass}. Their scripts are in the supplementary material with the rest.
Every registration and sweep number uses one exclusion rule, a tracking gate
at 200 cents. The isolated-note analysis adds a usability rule, a 60-cent
refinement window that removes 3.1\% of notes, and the real-music protocol
adds the estimator's cross-check, which retains 23 to 40\% of frames
(Appendix \ref{sec:ecological-full}). The gate removes 12 of 53,020 trials of the headline run and under 10\% of trials
on all but eight reported runs: DAC 16k at \GateExclDac\% and at about two thirds on its 880 and 1760~Hz register runs, Opus at 47\% and 18\%
on the registration sweeps and 40\% and 66\% on its octave sweep, and the
refused SNAC 24k at 93\%; Appendices \ref{sec:exclusion} and
\ref{sec:classical} list every run, and the DAC 16k registration slope is \SlopeDacNoGate{}
\SlopeDacNoGateCI{} with the gate removed. On the sweeps the estimator cross-check is reported only as a robustness variant. Two guards that refuse to fit a
registration slope are stated in Appendix \ref{sec:refused}, which shows the
reported set of conditions is unchanged over a window around their thresholds. The supplementary material, stripped of version-control metadata, includes the pre-registration document with its amendment log. The pitch sweeps are CPU-bound, at about four trials per
second per core for EnCodec; fine-tuning, recognition and corpus passes ran on a single-GPU cloud instance and team machines over roughly two weeks.

Each of 117 sweep, corpus, fine-tuning and generation result files carries
a sidecar recording the full argument set and the package versions of the
run that produced it; the supplementary material defines that record and checks it against the two configurations below. Every checkpoint used in the primary analysis is listed there with its repository and operating point, and the three used at a single point each, the EnCodec 24k rate ladder, EnCodec 32k and the BigVGAN comparison checkpoint, with the operating point at which each is used. The revisions to which the twenty-six held-out and fifteen registered checkpoints were pinned are released with the code. Of the 108 sidecars outside the replication
directory, 104 record one configuration (torch 2.8.0 with CUDA 12.8,
transformers 5.16.1) and four are the accumulation-test sweeps, which ran on
CPU under transformers 4.57.6 and whose first round trip reproduces that
configuration's all-trial bias on the 3~kbps headline sweep, 8.88 cents, to
0.01, though its off-grid bias and amplitude sit outside the five-run spread for a design reason Appendix \ref{sec:accum} gives. The nine replication
sidecars all record the standard configuration. The remaining 29 result
files are the recognition, phonology and histogram outputs, four retuning
summaries, the codebook probe and two spectral summary tables. Their commands are in the reproduction guide in the supplementary material. The spectral sweep, the DAC fine-tuning, the
MusicGen decoder swap and their analyses are released on the same terms,
with the scripts that produced them (\texttt{spectral\_sweep.py}, \texttt{finetune\_dac.py}, \texttt{musicgen\_swap.py}), which the reproduction guide maps into the supplementary material, and their sidecars; the band edge, the ladder fraction and every
number of Tables \ref{tab:bandedge} and \ref{tab:causal-dac}, and the
decoder-swap readings of Appendix \ref{sec:musicgen}, regenerate from
their result files.

\subsection*{AI use statement}

We used a generative AI assistant substantially in this work, and describe that
use precisely. It contributed to research ideation, including the framing of the
codec as a measurement instrument and the choice to pair synthetic stimuli with
corpus validation. It assisted in drafting the text of this paper throughout, in
writing analysis and plotting code, and in searching for and summarising
related work. It contributed to the stimulus generator of Appendix
\ref{sec:generator}, which produces the synthetic tones every registration
and sweep number is measured on; we checked its output against the intended
frequencies and detunings before any of it was used. The propositions and
derivations of Appendices \ref{sec:apx-account} and \ref{sec:octave-full}
are ours, and the assistant drafted the prose that presents them.

We have reviewed all AI-assisted work and take full responsibility for the final
content. Every experimental number is produced by code we ran and inspected,
from result files we generated; no reported value originates with the
assistant. Because this paper's own argument concerns researcher degrees of
freedom, we state the boundary explicitly: the eighteen analytic choices of
Table \ref{tab:posthoc} were made by us, as was the band-edge account that
replaced the failed pre-registered one; the assistant drafted prose
describing several of those choices, but every threshold, boundary and
inclusion rule was set and applied by us.
All 99 bibliography entries carry a provenance comment recording the arXiv identifier, DOI, ISBN or item-level record checked. For the five estimator references behind Table \ref{tab:estimators} two separate checks were made: the parameter defaults were read off the primary documentation and source, and the bibliographic records were checked against a publisher index. Two of those five, the ATMM proceedings paper and the tutorial webbook, are at venues that issue no DOI, and the comment on each says what was checked instead. The checked entries include every load-bearing one, among them Terhardt et al. (1982), Nagel \& Disch (2009), Pons et al. (2021), Berendes et al. (2026) for a whole column of the boundary table in Appendix \ref{sec:priorwork}, Lee et al. (2023) for the vocoder arm, and Engel et al. (2017) for the NSynth notes behind the isolated-note null, whose author order we take from the ICML proceedings and not from the preprint, which differs. One entry needs a word about its venue. Dietz et al. (2002), cited for spectral band replication, has its title and four authors from an item-level record, the AES-side record obtainable being a convention template with placeholder fields; that item-level record normalises the venue onto the AES journal, and we do not follow it, since the work is Convention Paper 5553 of the 112th Convention and has no journal version. Citations
proposed by the assistant that could not be verified were removed rather than
retained. The claims, the pre-specified analysis plan and its logged amendments, and
the limitations stated in the abstract and at each result are our own, and we
can defend each without recourse to the assistant. The novelty of the central claim was
checked by a literature survey that did not rely on the assistant's search;
the closest prior work, on tuning bias in neural vocoders
\citep{berendes2025tuning}, is discussed in Section \ref{sec:related}.

\bibliography{refs}
\bibliographystyle{iclr2027_conference}

\appendix
\makeatletter
\setlength{\@fptop}{0pt}              
\setlength{\@fpsep}{12pt plus 0fil}   
\setlength{\@fpbot}{0pt plus 1fil}    
\makeatother
\renewcommand{\topfraction}{0.92}
\renewcommand{\bottomfraction}{0.85}
\renewcommand{\textfraction}{0.06}
\renewcommand{\floatpagefraction}{0.70}
\setlength{\abovecaptionskip}{6pt}
\setlength{\belowcaptionskip}{0pt}
\setcounter{topnumber}{4}
\setcounter{bottomnumber}{3}
\setcounter{totalnumber}{6}
\setcounter{figure}{0}\renewcommand{\thefigure}{A\arabic{figure}}
\setcounter{table}{0}\renewcommand{\thetable}{A\arabic{table}}

\section*{Appendix contents}

\noindent\textbf{A. The pre-registered account, and why it fails.} (p.~\pageref{sec:apx-account}) A.1 quantiser notation; A.2 the quantiser account: assumptions and proposition; A.3 the full derivation; A.4 three threats to the density account; A.5 the quantiser account, prediction by prediction; A.6 the (P3) rate test in bits per dimension.

\noindent\textbf{B. Experimental details.} (p.~\pageref{sec:apx-details}) B.1 full notation, and the three statistics; B.2 codec checkpoints and operating points; B.3 the registration test in full; B.4 stimulus generator; B.5 estimator implementation and noise floor; B.6 resampling unit and interval construction; B.7 exclusion rules and refused conditions; B.8 the refused conditions in full.

\noindent\textbf{C. The measurement in full.} (p.~\pageref{sec:exp1-full}) C.1 registration for every condition, the codebook probe and the corpora; C.2 the octave test, the residual's shape and the corpora; C.3 registration at other octaves; C.4 the octave sweep and the edge as a transition; C.5 which partials move; C.6 the uniform-weight reference; C.7 the headline effect over a population of stimuli.

\noindent\textbf{D. Controls.} (p.~\pageref{sec:apx-controls}) D.1 the classical-codec control; D.2 a classical scheme that regenerates: HE-AAC with SBR; D.3 a learned bandwidth extender, trained three ways.

\noindent\textbf{E. The causal experiment.} (p.~\pageref{sec:apx-causal}) E.1 the causal experiment in full; E.2 what the DAC causal arm could have detected.

\noindent\textbf{F. Off synthetic tones: real music and downstream.} (p.~\pageref{sec:apx-ecological}) F.1 the effect off synthetic tones; F.2 the pull on real recordings, in full; F.3 the synthetic-to-real ratio, within one instrument; F.4 what a round trip costs a tuning analysis; F.5 tuning analysis through a codec; F.6 accumulation under repeated coding; F.7 downstream generation through a codec-token model.

\noindent\textbf{G. Statistical discipline.} (p.~\pageref{sec:apx-stats}) G.1 which comparisons were pre-registered; G.2 between-run variance, and which intervals it widens; G.3 what each interval covers; G.4 every decision made after seeing results; G.5 every limit, in one place; G.6 the held-out pass on twenty-six checkpoints, and the registered pass.

\noindent\textbf{H. The speech tests in full.} (p.~\pageref{sec:exp2-full}) H.1 language groups; H.2 phonological contrasts in full; H.3 downstream recognition in full.

\noindent\textbf{I. What is ours and what is not.} (p.~\pageref{sec:priorwork}) The boundary against the
closest prior work, claim by claim.

\noindent\textbf{J. Negative results and a replaced validation.} (p.~\pageref{sec:negative})

\noindent\textbf{Where to find each claim.} The band edge and ladder
fraction are Tables \ref{tab:registeredge} and \ref{tab:bandedge}; the
registration verdicts Table \ref{tab:c4}; the causal arms Tables
\ref{tab:causal}, \ref{tab:relocate} and \ref{tab:swap}; the exclusion
accounting Tables \ref{tab:gateprofile} and \ref{tab:exclusion}; the
downstream cost Table \ref{tab:downstream}; the pre-registration boundary
Appendix \ref{sec:confirmatory}.

\section{The pre-registered account, and why it fails}
\label{sec:apx-account}
\raggedbottom

\subsection{Quantiser notation}
\label{sec:quantiser}
A neural audio codec is a triple $(\mathcal{F}, \mathcal{Q}, \psi)$ with encoder
$\mathcal{F}: \mathbb{R}^{L} \to \mathbb{R}^{N \times D}$ mapping a waveform to $N$ latent
frames of dimension $D$. The quantiser is residual and multi-stage: given
codebooks $\mathcal{C}_q = \{e_q^1, \dots, e_q^K\} \subset \mathbb{R}^D$ for
$q = 1,\dots,S$, it sets $u_0 = z$ and
\begin{equation}
k_q = \argmin_{k} \lVert u_{q-1} - e_q^{k} \rVert_2, \qquad
u_q = u_{q-1} - e_q^{k_q}, \qquad
\hat{z} = \sum_{q=1}^{S} e_q^{k_q}.
\label{eq:rvq}
\end{equation}
The decoder returns $C(x) = \psi(\hat{z})$ at a bit rate of $R = S\log_2 K$ bits
per frame (Equation \ref{eq:rvq}). Encoder, codebooks and decoder are all learned from a training corpus;
the hypothesis of Section \ref{sec:theory} located the corpus's tuning
statistics in the codebooks, and Sections \ref{sec:not-codebook} and
\ref{sec:causal} locate them elsewhere.

The bypass comparison of Section \ref{sec:spectral-main}, \BypassBias{} against 5.73, is a gap
comparable to the 0.12-cent between-run spread Table \ref{tab:betweenrun}
measures on the 3~kbps off-grid bias, but it
is stated on the all-trial bias rather than on $\tilde b$, our declared
effect size, and at that edge the ladder fractions of the two conditions
disagree (0.84/0.71 against 0.86/0.58). We report it as a bound for both
reasons. 

High-rate quantisation theory bounds the \emph{centroid} part of such a
residual near a cent for a grid-peaked density, though not the cell-offset
part, which Appendix \ref{sec:derivation} shows is an order larger. The
four predictions in full:
\begin{description}
\itemsep0em \parsep0em
\item[(P1)] the residual is a sawtooth in $\delta$, or its fundamental sinusoid;
\item[(P2)] its off-grid bias is positive, toward the grid;
\item[(P3)] that bias falls with exponent $-1$ or $-2$ in bits per latent dimension;
\item[(P4)] it registers to absolute pitch, which is what would make the grid \emph{learned}.
\end{description}
EnCodec runs at 0.16 to 2.5 bits per dimension, outside the regime the
theory assumes, so (P1), (P2) and (P4) are tests and (P3) is a remark
(Appendix \ref{sec:threats}).

\subsection{The quantiser account: assumptions and proposition}
\label{sec:prop}

We assume \textbf{(A1)} a coordinate $\theta$ along which the quantiser
acts approximately as a scalar quantiser of constant cell width $\Delta$,
an idealisation since trained quantisers have density-dependent cell
widths, with reconstruction levels $\hat{\theta}(\theta)$; \textbf{(A2)} a
training density $p(\theta)$ that is positive and four times
differentiable, with $\Delta$ small relative to its scale of variation
(four derivatives, not three, because the remainder in Equation \ref{eq:bennett} is $O(\Delta^4)$); \textbf{(A3)} reconstruction
within a cell equal to the conditional mean, that is centroid
reconstruction \emph{on a uniform partition}. (A3) is not the Lloyd
optimum: a Lloyd-optimal quantiser for non-uniform $p$ has Panter-Dite cell
widths $\Delta(\theta) \propto p(\theta)^{-1/3}$ and so contradicts (A1).
We take uniform cells because that is what a residual vector quantiser with
a fixed codebook approximates. Panter-Dite spacing would give the
cell-offset term its own density-registered structure, a variant of this
account that our evidence does not separately address.

\begin{proposition}[Decomposition of the residual]
\label{prop:residual}
Under \textnormal{(A1)--(A3)}, writing $c(\theta)$ for the centre of the cell
containing $\theta$ and $r_Q$ for the residual of the idealised quantiser (here $\theta$ is the
quantiser's own scalar coordinate, not the musical interval of Section
\ref{sec:method}; the measured $r_C$ is a difference of two absolute-pitch
residuals, so the reference term is absorbed by the per-condition
intercept),
\begin{equation}
r_Q(\theta) \;=\; \underbrace{c(\theta) - \theta}_{\text{cell offset, } O(\Delta)}
\;+\; \underbrace{\frac{\Delta^2}{12}\,(\log p)'\big(c(\theta)\big)}_{\text{centroid shift, } O(\Delta^2)}
\;+\; O(\Delta^3).
\end{equation}
\end{proposition}

Under (A3) the within-cell mean of the cell-offset term is zero, so a
surviving contraction requires levels displaced toward the grid within
their cells, which (A1)--(A3) do not supply; we use the contraction only as
a descriptive parametrisation that defines $\lambda$,
\begin{equation}
r_C(\theta) \;\approx\; -\lambda\,\delta(\theta) \;=\; \lambda\,\big(g(\theta) - \theta\big),
\qquad \lambda \in [0, 1],
\label{eq:sawtooth}
\end{equation}
a sawtooth of amplitude $50\lambda$ cents, with $\lambda \in [0,1]$ an assumption of this parametrisation rather than
a property. With $R/D$ bits per dimension
the cell width scales as $2^{-R/D}$, so $\log_2 b = -m\,R/D + \mathrm{const}$
with $m = 1$ if a cell-offset term survives and $m = 2$ under the centroid
term.

\subsection{Full derivation of Proposition \ref{prop:residual}}
\label{sec:derivation}

Under (A1)--(A3), fix the cell $S_c = [c-\Delta/2,\,c+\Delta/2]$ containing $\theta$. By (A3) the
reconstruction level is
\begin{equation}
\hat{\theta}(\theta) \;=\; \hat{\theta}(c) \;=\;
\frac{\int_{S_c}\!u\,p(u)\,du}{\int_{S_c}\!p(u)\,du}.
\end{equation}
Substituting $u = c+v$ and expanding $p$ about $c$ to second order by (A2),
the terms odd in $v$ vanish over the symmetric cell, and the second-order
terms of numerator and denominator cancel when the quotient is expanded,
leaving
\begin{equation}
\hat{\theta}(c) - c \;=\; \frac{\Delta^2}{12}\,\frac{p'(c)}{p(c)} + O(\Delta^4)
\;=\; \frac{\Delta^2}{12}\,(\log p)'(c) + O(\Delta^4),
\label{eq:bennett}
\end{equation}
so the remainder in Proposition \ref{prop:residual}, stated as
$O(\Delta^3)$, is the weaker statement. This is the classical high-rate
centroid shift \citep{gersho1979asymptotically, zador1982asymptotic,
gray1998quantization}; \citet{bennett1948spectra} gives the noise-power
integral from which the high-rate theory descends, not this expression.

\subsubsection{Why the residual is not Equation \ref{eq:bennett}.}
Equation \ref{eq:bennett} gives the offset of the reconstruction level from its
own cell \emph{centre}. The quantity we measure is the offset from the
\emph{input}. Writing $Q(\theta) = \hat{\theta}(c(\theta))$ for the
idealised quantiser's reconstruction of $\theta$, and $r_Q(\theta) = Q(\theta)
- \theta$ for its residual (the idealised counterpart of the measured
$r_C$), these differ:
\begin{equation}
r_Q(\theta) \;=\; \big[\hat{\theta}(c) - c\big] + \big[c - \theta\big].
\end{equation}
The second term is the ordinary quantisation sawtooth, of amplitude up to
$\Delta/2$ and therefore $O(\Delta)$, an order larger than Equation
\ref{eq:bennett}. Retaining only the centroid shift would discard the dominant term, which is
why Proposition \ref{prop:residual} carries both, and why the bound of
Equation \ref{eq:bound} cannot by itself account for an effect of the size
we measure.

\subsubsection{The periodic case.}
With $p \propto \exp(\kappa\cos(2\pi(\theta-g)/100))$ we have
$(\log p)'(\theta) = -\kappa(2\pi/100)\sin(2\pi(\theta-g)/100)$, so the centroid
term is a sinusoid of period exactly 100 cents, negative immediately above each
grid point and positive immediately below the next. Under the dither-averaged picture of the next paragraph the cell-offset
term is a sawtooth with the same period, the same zero crossings and the
same sign pattern whenever levels register with the grid. Both therefore satisfy (P1)'s period and
(P2)'s sign, and only the \emph{waveform} and the \emph{rate exponent}
distinguish them, which is why (P1) fits both shapes and (P3) reports a slope
rather than merely a decay.

\subsubsection{Why the cell-offset term is contracted rather than exact.}
A scalar nearest-level map has a residual that returns to zero at every level, so
its period is the level spacing. A period of exactly one semitone would then
require exactly one level per semitone, and would force $r_C = g(\theta)-\theta$
with amplitude 50 cents in every codec, which neither varies with rate nor
distinguishes one codec from another. Three things separate the measurement from that idealisation: levels
register with the grid in density only, so a level near a grid point is not
at it; pitch is not an isolable latent coordinate, what we recover being an
$F_0$ estimate from a waveform that depends on every quantised coordinate at
once; and onset phase and amplitude jitter enter each cell from a different
waveform on every repetition, so a cell's median is an average over
assignments rather than a single one. Averaging a grid-registered level density under that
dither smooths the staircase into the contraction of Equation
\ref{eq:sawtooth}, $r_C \approx \lambda(g(\theta)-\theta)$, retaining the period,
the zero crossings and the sign while replacing the fixed 50-cent amplitude with
$50\lambda$. Heuristically, the mean pull across a dithered cell is proportional to its
width to leading order, so $\lambda \propto \Delta$ and (P3)'s slope of $-1$
is unchanged; this is a heuristic rather than a derivation from a stated dither model, and (P3) is inconclusive in any case.
Equation \ref{eq:sawtooth} gives $b(\theta) = \lambda\,|g(\theta)-\theta|$, so the
median bias over off-grid cells recovers $\lambda = \tilde{b}/40$,
dimensionless and therefore comparable across codecs and rates in a way a
bias in cents is not. For EnCodec at 3~kbps that is $12.55/40 = 0.31$. The
recovery presupposes the unsaturated sawtooth, and the measured profile is
not one: reading the same $\lambda$ off the clipped fit of Appendix
\ref{sec:foil-full}, whose knee sits at $|\delta| = 22$, gives $12.55/22 =
0.57$. The two disagree by a factor of 1.8, which is a further reading of
the same failure (P1) records --- the account's single free parameter is
not identified, because the measured profile does not have the shape it assumes. We therefore
neither fit nor report $\lambda$ outside this subsection.

\subsubsection{Magnitude bound.}
The peaks of the grid-peaked density $p$ have Gaussian width $w_p = 100/(2\pi\sqrt{\kappa})$,
written $w_p$ rather than $\sigma$ because $\sigma$ is the registration
slope everywhere else in this paper. Writing $\Delta = \alpha w_p$, the
centroid amplitude is
\begin{equation}
A_{\text{centroid}} \;=\; \frac{\Delta^{2}}{12}\cdot\frac{2\pi\kappa}{100}
\;=\; \frac{\alpha^{2}}{12}\cdot\frac{100}{2\pi} \;\approx\; 1.33\,\alpha^{2}\ \text{cents},
\label{eq:bound}
\end{equation}
independent of the concentration $\kappa$, which cancels. Table \ref{tab:bound}
tabulates this. The consequence is that any grid bias materially above a few
cents is attributable to the cell-offset term, not to the density gradient.

\begin{table}[htbp]
\caption{Centroid-shift amplitude against cell width, from Equation
\ref{eq:bound}. $\alpha = \Delta/w_p$ is cell width in units of the density
peak width; (A2) requires $\alpha \lesssim 1$. The bound is independent of the
concentration $\kappa$.}
\label{tab:bound}
\begin{center}
\footnotesize
\begin{tabular}{lccccc}
\toprule
$\alpha = \Delta/w_p$ & 0.5 & 1.0 & 2.0 & 3.0 & 4.0 \\
\midrule
$A_{\text{centroid}}$ (c) & 0.33 & 1.33 & 5.31 & 11.94 & 21.22 \\
(A2) valid? & yes & marginal & no & no & no \\
\bottomrule
\end{tabular}
\end{center}
\end{table}

\subsection{Three threats to the density account}
\label{sec:threats}

The first is the regime. Proposition \ref{prop:residual} is high-rate
theory: it assumes cells narrow relative to the variation of $p$, scalar
along $\theta$, with reconstruction at the conditional mean. EnCodec's
operating points span 0.16 to 2.5 bits per dimension in a 128-dimensional
residual quantiser, and Table \ref{tab:bound} shows the expansion already
invalid at $\alpha \ge 2$. So the account is being tested outside the regime it was derived in, and neither its failure on (P1) nor its inconclusive (P3) is by itself decisive. What carries the argument against it is
empirical and regime-free: removing the quantiser leaves the bias unchanged
at a matched band edge (Appendix \ref{sec:foil-full} sizes it), the
codebook shows no
grid structure (Table \ref{tab:probe}), and a quantiser that rounded pitch
would move the fundamental, which does not move. 

The second is aggregation. The mechanism needs $p$ grid-peaked in absolute
$F_0$ across the training corpus, and aggregation works against that: concert pitch ranges from about 415 to
443~Hz \citep{haynes2002pitch}, recordings drift, and much training audio is unpitched or continuously
pitched. Pooling smears the peaks and drives $\kappa$ down. This is a reason not
to rest the argument on the centroid term, whose amplitude is independent of $\kappa$ at fixed $\alpha = \Delta/w_p$
but grows with $\kappa$ at fixed physical $\Delta$, so its size turns on a parametrisation the measurements do not fix, whereas the coarse-cell term depends only on where levels sit. Under the regeneration account of Section \ref{sec:spectral-main} the density enters through the decoder's prior over the spectrum it invents rather than through $\kappa$, so the second threat weakens: a decoder can lay regenerated partials on the grid ladder however smeared the pooled $F_0$ density is, as long as the harmonics of its training music sit on that ladder, and the attractor offset of about 7 cents is where that ladder sits.

The third is registration: the effect is evidence of a Western prior only if the residual registers with absolute pitch rather than our interval axis, which is what (P4) tests and why it, not (P1), carries the central claim.

\subsection{The quantiser account, prediction by prediction}
\label{sec:foil-full}

\begin{figure}[tb]
\centering
\includegraphics[width=\linewidth]{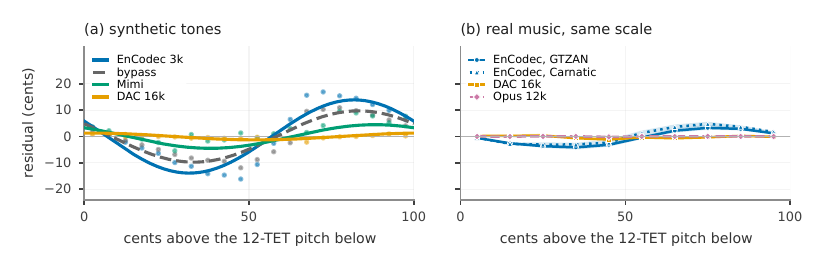}
\caption{\textbf{The residual on synthetic tones and on real music, on one
scale.} (a) Binned median residual over a semitone at 440~Hz with its
fit. (b) The same on whole clips, bands the clustered interval per bin.
Different pipelines: the shared axis compares shape, not size.}
\label{fig:mechanism}
\end{figure}

(P2) holds, with a median bias of \BiasEncodec{} cents over the sweep.
(P1) fails: a clipped model with a free knee at $|\delta| = 22$ [19, 26]
cents beats both candidate shapes ($R^2 = 0.83$ against 0.654 and 0.586).
It has three free parameters (plateau, knee, offset), as the sinusoid does
(amplitude, phase, offset) and one more than the sawtooth (slope, offset),
so we compare on information criteria as well: on the twenty 5-cent bins $\mathrm{AIC}$ favours it by 14.2 over the sinusoid and 15.8 over the
sawtooth, and a held-out split over detunings reproduces the ordering. The
profile therefore saturates rather than growing with $\delta$ (Figure
\ref{fig:mechanism}a). What bounds the account is not the waveform but the bypass.
Compared at a matched 2.2~kHz band edge, removing the quantiser leaves the
all-trial bias unchanged within its interval, \BypassBias{} [5.28,
6.06] against the 24~kbps condition's 5.73 [5.36, 6.11] at the same
2.2~kHz edge, a difference far inside the interval on either term; the across-edge comparison with the 3~kbps condition's
\BiasEncodec{} is not the right one, since the edge is what the rate sweep
moves. The bypass runs the encoder straight into the
decoder, which is off the manifold the decoder was trained on, so it is
evidence that the effect does not require the quantiser rather than a
measurement of the codec at some operating point. (P3) is inconclusive and out of regime at 0.16
to 2.5 bits per dimension, the fitted exponent depending more on which
floor is subtracted than on the data (Appendix \ref{sec:c3}). What the
rate sweep was really measuring is the band edge: the bias falls because
the edge rises, and plateaus because the partials above 2.2~kHz are
regenerated at every rate. A pure sinusoid shows no all-trial bias
(\SinusoidBias{} cents), as a tone with nothing above the edge must
(Table \ref{tab:controls}).

Vibrato is the one stimulus manipulation that appears to strengthen the
reading rather than weaken it. In Table \ref{tab:vibrato} the coded column is a signed, grid-referred
bias and the uncoded column is an unsigned error, so the uncoded column
leaves open whether the estimator's own vibrato response carries a grid-directed component
that grows with depth. Referred to the grid and read off-grid at $|\delta| \ge 30$, the uncoded arm's signed bias per depth comes to $-0.00$ [$-0.00$, 0.00], $-0.00$
[$-0.02$, 0.01], 0.01 [$-0.03$, 0.04], 0.06 [0.01, 0.09] and 0.07 [$-0.10$,
0.15] cents at depths 0, 5, 10, 20 and 40 --- flat, and hundredths of a cent
against a coded column that rises by seven over the same depths. The result
does not depend on the scoring: the uncoded figure stays within a tenth of a
cent of zero under every cut, statistic and reference we tried, while the
unsigned column of Table \ref{tab:vibrato} rises from 0.00 to 3.31. So the
estimator answers vibrato with a symmetric spread and not with a
grid-directed component, and the rise across depth is the codec's. The coded column of Table \ref{tab:vibrato} is scored differently from this one and is not
directly comparable in level. Read as it stands, the mechanism is
the obvious one: a tone whose
fundamental sweeps through the grid point spends more of its duration in
the band where the invented partials are displaced, so the estimator
integrates a larger share of the effect (Table \ref{tab:vibrato}).

\subsection{The (P3) rate test in bits per dimension}

Table \ref{tab:c3percodec} carries the test for EnCodec 24~kHz. Its raw-bias
exponent, $[-0.756, 0.108]$, excludes both candidate regimes, and the
floor-subtracted exponent is unidentified across the floor's own interval.
That, rather than a per-codec comparison, is why (P3) is inconclusive.

\begin{figure}[htbp]
\centering
\includegraphics[width=0.62\linewidth]{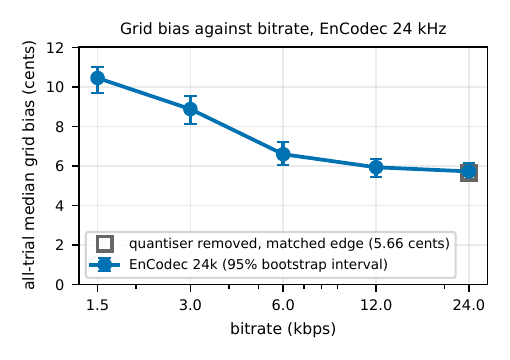}
\caption{\textbf{The bias falls with bitrate, then stops.} All-trial median
grid bias for EnCodec 24~kHz, 95\% bootstrap intervals. The square is the
quantiser removed, plotted only at 24~kbps because that is the point whose
2.2~kHz edge it matches. The plateau is what (P3) does not describe.}
\label{fig:rate}
\end{figure}

Bitrate is the observable (Figure \ref{fig:rate}), but $R/D$ is the
coordinate Proposition \ref{prop:residual} speaks in. Only EnCodec 24~kHz exposes a span of $R/D$ wide enough to constrain a
slope: its five rates cover $R/D$ from 0.16 to 2.5, a span of 2.34. Mimi was run at one rate, and the rate ladders of DAC and
SpeechTokenizer cover too little of the coordinate to contribute.

\label{sec:c3}

\begin{table}[htbp]
\caption{Test of (P3), and why it is inconclusive. Fit of $\log_2 b$
against bits per latent dimension, EnCodec 24~kHz. The 24~kbps bias sits
0.07 cents above the bypass floor [5.28, 6.06], so the exponent depends on
the subtracted value more than on the data.}
\label{tab:c3percodec}
\begin{center}
\footnotesize
\begin{tabular}{lccc}
\toprule
\textbf{Fit} & \textbf{Slope} & \textbf{95\% CI} & \textbf{$R^2$} \\
\midrule
Raw bias                             & \RateSlopeRaw       & \RateSlopeRawCI       & 0.655 \\
Floor 5.66 subtracted (point estimate) & \RateSlopeCorrected & \RateSlopeCorrectedCI & 0.942 \\
\bottomrule
\end{tabular}
\end{center}
\end{table}

Sweeping the subtracted floor across its own interval moves the fitted
exponent through most of the range the two candidate terms occupy: the
slope runs $-1.43$ at a floor of 5.28, $-1.62$ at 5.40, $-2.18$ at 5.60,
$-2.61$ at the 5.66 point estimate, $-3.75$ at 5.72, $-4.69$ at 5.80 and
$-6.63$ at 6.06, the last two fitted on four and three points because the
subtraction leaves the higher rates non-positive.

\section{Experimental details}
\label{sec:apx-details}

\subsection{Full notation, and the three statistics}
\label{sec:notation}

\begin{table}[H]
\caption{\textbf{The three statistics we report for one effect, and the
verdict built on them.} They are not interchangeable; the effect size is
the first row.}
\label{tab:statmap}
\begin{center}
\scriptsize
\begin{tabular}{@{}llp{0.46\linewidth}@{}}
\toprule
\textbf{Statistic} & \textbf{At 3 kbps} & \textbf{Where it is used} \\
\midrule
Off-grid median bias $\tilde b$ & \BiasOffGrid{} & \textbf{The effect size.} Every \emph{Bias} column and Table \ref{tab:registeredge}; the abstract
carries the population median instead. Read at $|\delta| \ge 30$, past the near-grid region \\
All-trial median bias & \BiasEncodec{} & (P2), the quantiser bypass, the rate sweep and repeated coding; the last two are read at one or two references rather than the full detuning design \\
Fitted amplitude $A$ & \AmpEncodec{} & Comparison with the periodic account it displaces; the causal arms, whose contrasts are in amplitude \\
\emph{Pull} & --- & Not a statistic but a binary verdict on a condition, defined in Section \ref{sec:regtest} \\
\bottomrule
\end{tabular}
\end{center}
\end{table}

Table \ref{tab:terms} gives the full notation.

\begin{table}[H]
\caption{\textbf{Notation.} Left, properties of the measurement; right, of
the decoded spectrum. The effect size is $\tilde b$ read off-grid; $A$ is
reported alongside it for comparison with the account it displaces and is
not a second measurement of the same thing.}
\label{tab:terms}
\begin{center}
\scriptsize
\setlength{\tabcolsep}{4pt}
\begin{tabular}{@{}llll@{}}
\toprule
\textbf{Symbol} & \textbf{Meaning} & \textbf{Symbol} & \textbf{Meaning} \\
\midrule
$\theta$ & interval put in, cents & $f_0$, $f^\star$ & fundamental; nearest 12-TET pitch \\
$r_C(\theta)$ & interval read back minus $\theta$ & $\delta_0$ & the tone's own offset, $1200\log_2(f_0/f^\star)$ \\
$d$ & how far the reference sits off the grid & $s_k$ & how far partial $k$ moved, cents \\
$\delta(\theta)$ & signed distance of $\theta$ to the grid & $\ell_k$, $\bar\ell$ & that move as a share of the way to $k f^\star$ \\
$b$, $\tilde b$ & residual toward the grid; $\tilde b$ its off-grid median & $f_{\mathrm{e}}$ & band edge: lowest regenerated partial \\
$A$ & fitted sinusoid amplitude & $w_k$ & estimator weight, $\propto k^2|X_k|^2$ \\
$\sigma$ & registration slope: 1 absolute, 0 interval & $b^{\mathrm{unif}}$ & mean per-partial displacement (Eq.\ \ref{eq:pullshare}) \\
 & & $\bar\ell_{\mathrm{r}}$ & $\bar\ell$ over regenerated partials alone \\
 & & & ($\bar\ell$ itself runs over all at or above $f_{\mathrm{e}}$) \\
\bottomrule
\end{tabular}
\end{center}
\end{table}

\subsection{Codec checkpoints and operating points}
\label{sec:checkpoints}

Table \ref{tab:checkpoints} lists the checkpoints of the registration
sweeps with their operating points; the EnCodec 32k checkpoint of Appendix
\ref{sec:musicgen}, the vocoder, and the rate ladder of Appendix
\ref{sec:spectral} are reported where they are used.
Each checkpoint is identified by the Hugging Face repository listed in the table, and the recorded revisions predate the runs.

\begin{table}[htbp]
\caption{Every checkpoint in the registration sweeps, with its operating
point. Frame
rate is that of the discrete token stream; $Q$ is the residual stages
selected against the maximum the checkpoint exposes.}
\label{tab:checkpoints}
\begin{center}
\scriptsize
\setlength{\tabcolsep}{4pt}
\begin{tabular}{llcccc}
\toprule
\textbf{Codec} & \textbf{Checkpoint} & \textbf{kHz} & \textbf{Frame (Hz)} & \textbf{$Q$ used / max} & \textbf{kbps} \\
\midrule
EnCodec 24k     & \texttt{facebook/encodec\_24khz}     & 24   & 75            & 4 / 32, 32 / 32 & 3, 24 \\
EnCodec 48k     & \texttt{facebook/encodec\_48khz}     & 48   & 150           & 4 / 16  & 6 \\
DAC 16k         & \texttt{descript/dac\_16khz}         & 16   & 50            & 6 / 12  & 3.0 \\
DAC 24k         & \texttt{descript/dac\_24khz}         & 24   & 75            & 8 / 32  & 6.0 \\
DAC 44k         & \texttt{descript/dac\_44khz}         & 44.1 & 86            & 4 / 9   & 3.4 \\
Mimi            & \texttt{kyutai/mimi}                 & 24   & 12.5          & 8 / 32  & 1.1 \\
SpeechTokenizer & \texttt{fnlp/SpeechTokenizer}        & 16   & 50            & 8 / 8   & 4.0 \\
WavTokenizer$^\S$ & \texttt{novateur/WavTokenizer-large-speech-75token} & 24 & 75 & 1 / 1 & 0.90 \\
SNAC 24k        & \texttt{hubertsiuzdak/snac\_24khz}   & 24   & 12, 23, 47    & 3 / 3   & 0.98 \\
SNAC 32k        & \texttt{hubertsiuzdak/snac\_32khz}   & 32   & 10, 21, 42, 83 & 4 / 4  & 1.9 \\
SNAC 44k        & \texttt{hubertsiuzdak/snac\_44khz}   & 44.1 & 14, 29, 57, 115 & 4 / 4 & 2.6 \\
\bottomrule
\end{tabular}
\end{center}
$^\S$The speech-trained release. The held-out pass of Appendix
\ref{sec:confirmatory-pass} scores a WavTokenizer at 40 tokens per second,
which is the \emph{unify} release, a distinct model we do not pool with this one. The measured condition is speech-trained; its ladder is read against 12-TET all the same, and LibriSpeech's own within-semitone
peak-to-mean sits above its flat null (Table \ref{tab:corpora}), so a
speech corpus is not grid-free either.
\end{table}

\subsection{The registration test in full}
\label{sec:regderiv}

Writing
$d = 1200\log_2(f_0/440) \bmod 100$ for the reference's own detuning, and
taking the interval residual as the second tone's displacement minus the
first's, the two hypotheses are
\begin{equation}
\mathrm{H}_{\text{abs}}:\; r_C(\theta; f_0) = \rho\big((\theta + d) \bmod 100\big) - \rho(d),
\qquad
\mathrm{H}_{\text{int}}:\; r_C(\theta; f_0) = \rho\big(\theta \bmod 100\big) + \gamma,
\label{eq:reghyp}
\end{equation}
for some 100-periodic profile $\rho$ and constant $\gamma$. Under
$\mathrm{H}_{\text{abs}}$ detuning the reference by $d$ cents translates
the profile by $d$; under $\mathrm{H}_{\text{int}}$ it does not move. The
reference tone's own displacement, $-\rho(d)$, is constant across $\theta$
within a condition and is absorbed by the intercept of the fit. Fitting the fundamental of the profile with a free offset,
$r_C(\theta; f_0) \approx A(d)\sin\!\big(2\pi\theta/100 + \varphi(d)\big) + \mathrm{const}$,
the two hypotheses of Equation \ref{eq:reghyp} give
$\varphi(d) = \varphi_0 + \sigma\,(2\pi/100)\,d$ with
$\sigma = 1$ under $\mathrm{H}_{\text{abs}}$ and $\sigma = 0$ under
$\mathrm{H}_{\text{int}}$ (Equation \ref{eq:registration}), with $A(d)$ constant
in both cases, to the extent that the amplitude does
not change over the semitone of absolute pitch a sweep covers. We sweep $d$ across a semitone in 10-cent steps (Appendix
\ref{sec:generator}), unwrap the fitted phases, and regress $\varphi(d)$ on
$d$ by least squares; the relative slope $\sigma$, with a 95\% $t$ interval on $n-2 = 8$ degrees
of freedom ($n = 10$ detunings, the 100-cent point folded onto 0), is the
paper's central statistic. An amplitude that varies with $d$ means neither model holds; the
equivalence criterion and the necessity argument are Section
\ref{sec:regtest}.

\subsection{Stimulus generator}

Each stimulus is
\begin{equation}
x(\theta) \;=\; y_{f_0} \,\oplus\, \mathbf{0}_{0.1\,\text{s}} \,\oplus\, y_{f_0 2^{\theta/1200}},
\qquad
y_f(t) \;=\; a\,w(t)\sum_{n=1}^{N} \frac{1}{n}\,\sin\!\big(2\pi n f t + \phi_n\big),
\label{eq:stimulus}
\end{equation}
with $\oplus$ concatenation in time and $N = 8$ partials for the pitch
probe, 12 for the spectral sweep, whose one-second tones are what the
0.9~s analysis window requires.

\label{sec:generator}

The generator is deterministic given a seed and requires no dataset. Each trial
is specified by an interval $\theta$ in cents, a reference frequency $f_0$, a
partial count, and a seed controlling onset phase and amplitude jitter. The eleven detunings below give ten distinct references: the 100-cent value is a semitone and folds onto 0, which is why the sweep is described as eleven values in Section \ref{sec:method-pitch} and as ten references wherever a per-reference count is meant. The detuning run is:

\begin{verbatim}
refs = [440 * 2**(d/1200) for d in range(0, 101, 10)]  # 0..100 c
for theta in range(0, 1205, 5):          # interval, cents
  for f1 in refs:                        # reference, Hz
    for rep in range(20):                # repetitions per cell
      f2 = f1 * 2 ** (theta / 1200)
      x  = tone(f1, dur=0.5, partials=8, seed=rep)
      x += silence(0.1)
      x += tone(f2, dur=0.5, partials=8, seed=rep)
      yield theta, f1, rep, x
\end{verbatim}

Partial amplitudes fall as $1/n$ and each tone carries 20~ms raised-cosine
ramps. A partial whose frequency would exceed 95\% of the codec's Nyquist
frequency is dropped from the sum rather than allowed to alias, which
matters only at the top of the octave sweep. The onset phase of every partial is drawn uniformly on $[0, 2\pi)$ and
the peak gain of each tone uniformly on $[0.55, 0.85]$, both redrawn on every
repetition, so no result depends on a fixed phase relationship and the codec
never sees an identical waveform across repetitions. Two detuning
configurations were run. The headline EnCodec sweep, its 220 and 880~Hz
repeats and the classical-codec sweeps of Appendices \ref{sec:classical} and
\ref{sec:sbr} use the eleven references above
at exact 10-cent steps with twenty repetitions, $241 \times 11 \times 20 =
53{,}020$ trials, the 100-cent point folding onto $d = 0$. Every condition run
after the change below uses the reduced design instead, which in Figure
\ref{fig:conditions} is thirteen of the seventeen rows: the twelve codec
conditions other than the headline EnCodec, plus the BigVGAN arm. Those thirteen use ten references rounded to
0.1~Hz (detunings of 0, 9.8, 20.0, 30.0, 40.1, 50.0, 59.9, 70.2, 80.0 and 90.1 cents, no 100-cent point) with sixteen repetitions, $241 \times 10 \times
16 = 38{,}560$ trials, a compute-saving change made before those sweeps were
run; the analysis derives each condition's detuning from the recorded
reference frequency, so the rounding enters the regression exactly. The rate sweep and the other controls use two references, 440~Hz and 440~Hz detuned by 50
cents, at five repetitions, $2{,}410$ trials per condition; the octave test
uses 110, 220, 440 and 880~Hz.

GTZAN carries documented duplicates, mislabelling and distortion
\citep{sturm2013gtzan}. None of that bears on the quantity we take from it,
which is the within-semitone distribution of $F_0$ over the whole set, and
the causal experiment compares that corpus with resampled and flattened
copies of itself, so any defect is shared by every arm. It would matter for
a genre claim, and we make none. That distribution is taken against a fixed
A4 = 440~Hz, and the recordings are not all mastered there: pooling
references that differ blurs the peak, so \MusicPeak{} is a floor on the corpus's concentration and not an estimate of it. Per-clip tuning estimates put the median clip within 2 cents of 440~Hz, so a shared mastering offset does not account for the attractor near 7 cents.

\subsection{Estimator implementation and noise floor}
\label{sec:estimator}

$F_0$ is estimated in three stages in two domains: YIN in the time domain and
harmonic summation in the frequency domain each give a blind coarse estimate,
and a harmonic least-squares refinement searches a $\pm 60$-cent window around
each expected partial of the coarse estimate, locating the partial by parabolic
interpolation of the log-magnitude spectrum and combining the first eight with
weights $k^2|X|^2$. The refinement is run once from each coarse estimate; the
YIN-seeded value is reported and the disagreement between the two, in cents, is
logged per trial as the cross-check, which the robustness variant applies at
a 5-cent threshold on the synthetic sweeps and a 20-cent threshold on real
recordings. Like the learned trackers of Section \ref{sec:method-pitch}, pYIN \citep{mauch2014pyin} is excluded, because it estimates one period from the whole waveform rather than fitting partials, so it cannot read the per-partial structure these sweeps measure, and it returns as the negative control of Appendix
\ref{sec:tuninganalysis}; the
cost is the octave failures the gate handles. Because the coarse stages work in different domains, an octave
error in one is very unlikely to be matched by the other. Table
\ref{tab:floor} gives the estimator's floor on uncoded stimuli.

\begin{table}[htbp]
\caption{Estimator noise floor on uncoded stimuli. Every effect in the paper is
compared against these values; anything not clearing the floor by more than its
confidence interval is reported as null.}
\label{tab:floor}
\begin{center}
\footnotesize
\begin{tabular}{lccc}
\toprule
\textbf{Stimulus} & \textbf{Median $|$error$|$ (c)} & \textbf{95th pct (c)} & \textbf{Max (c)} \\
\midrule
Harmonic complex, 24 kHz   & $1\times10^{-5}$ & $4\times10^{-5}$ & $6\times10^{-5}$ \\
Harmonic complex, 16 kHz   & $2\times10^{-5}$ & $7\times10^{-5}$ & $1\times10^{-4}$ \\
Harmonic complex, 44.1 kHz & $<10^{-5}$        & $3\times10^{-5}$ & $6\times10^{-5}$ \\
Pure sinusoid (control)    & $4\times10^{-5}$ & $4\times10^{-4}$ & $5\times10^{-4}$ \\
\bottomrule
\end{tabular}
\end{center}
\end{table}

\subsubsection{The YIN stage on its own.}
The corpus histograms (Table \ref{tab:corpora}), the MusicGen readings
(Appendix \ref{sec:musicgen}) and the phonology contours use the YIN
stage alone on 64-ms frames, without the cross-check or the refinement.
What separates them from the other real-audio analyses is not polyphony but
what is wanted from the frames. These three want a \emph{density} over every
frame of arbitrary material, so discarding frames is not free: the refinement
fits eight partials of one harmonic series, which a chord does not have, and
gating on the cross-check would throw away exactly the frames that make the
density. The residual protocol of Appendix \ref{sec:ecological-full} reads
GTZAN and Saraga clips and does the opposite, wanting one tracked voice
rather than a density: six partials per frame with a hard cross-check gate,
retaining 23 to 40\% of frames across the runs of Table \ref{tab:ecological}.
Two refinements seeded in different domains rarely land within 20 cents unless a single harmonic series dominates, so the gate
keeps the monophonic-enough frames and discards the chords --- which is what
makes the refinement admissible there, at the price of a residual measured on
a selected subset, audited there against input position. \texttt{test\_yin\_bias.py}
characterises the YIN stage on the sweep's harmonic complexes at 721
fundamentals from 110 to 880~Hz in 5-cent steps: its error is $+0.29$ cents
on average at 22.05~kHz and $+0.16$ at 32~kHz (95\% range $[-0.2, 1.9]$,
maximum 3.0), sharp by the parabolic-interpolation error at short lags,
growing with pitch (0.13, 0.17 and 0.58 cents over the three octaves) and
flat across the within-semitone position (bin means within 0.15 cents of each
other), so on clean tones it neither sculpts the density nor moves its peak
by more than a fraction of a cent; the refined estimator reads the same
frames to $10^{-2}$ cents. On MusicGen's polyphonic output the two stages
agree on the density's shape (peak-to-mean 4.28 against 4.27) but not its
offset: on a 40-clip subset YIN puts the circular-mean position 2.8 cents above the 12-TET pitch and the refined estimator 0.4, against YIN's \GenPeakOffset{} on the full 60, so that offset is uncertain by a few cents and we rest
no claim on it. The 7-cent attractor offset has independent support from the
fine-tuned arms' zero crossings on synthetic tones (Table
\ref{tab:relocate}), read with the refined
estimator (Section \ref{sec:causal}). The flat-sampling expectations
\PeakNullSpeech{} and \PeakNullMusic{} are simulated by
\texttt{flat\_sampling\_null.py} (500 multinomial draws over 50 bins at each
corpus's count): 1.070 [1.047, 1.099] at LibriSpeech's \citep{panayotov2015librispeech} 53,678 estimates and
1.037 [1.025, 1.053] at GTZAN's 180,859; the tuning-flattened GTZAN corpus
at 1.073 and LibriSpeech at 1.113 both sit just above their nulls' 97.5th percentiles, so neither is exactly flat; the \CausalSpecific{} cents attributed to the corpus's tuning is therefore a lower bound and the flattened arm's residue may still carry grid structure.

\subsection{Resampling unit and interval construction}
\label{sec:resampling}

The off-grid bias and the Bonferroni-adjusted interval that decides the
pull are both read at a condition's on-grid reference, and both are
percentile bootstraps over that condition's trials, with seeds redrawn per
condition so stimulus noise is not shared across rows. This is the smallest unit in the design: the interval covers scatter over repetitions of one stimulus at one detuning, and is not a cluster interval over detunings, registers or timbres. The full grid has 132 detuning-by-register-by-timbre cells, which the headline interval does not resample; Appendix \ref{sec:population} supplies a stimulus-level interval instead, and Table
\ref{tab:unitmap} states the unit for every other quantity. The band-limited reading of Section \ref{sec:method-pitch} is this same estimator restricted to the partials below a condition's band edge.

\subsection{Exclusion rules and refused conditions}
\label{sec:exclusion}

Two rules exist, at different granularities, and only one is primary. The
\emph{tracking gate} drops a trial whose estimate is more than 200 cents
from nominal. The
justification is one of domain: the largest grid effect the signed metric
can express is 50 cents, so a trial landing two semitones away is outside
the region in which grid bias is defined, whether the estimator failed or
the codec moved the pitch that far (SNAC 24k does the latter, with median
errors of hundreds of cents). It removes 12 of the headline run's 53,020 trials, none at
the 440~Hz reference, but is not zero everywhere: Table \ref{tab:exclusion}
gives the rate for every sweep run, and for DAC 16k it is \GateExclDac\%.
Ungated its registration
slope is \SlopeDacNoGate{} \SlopeDacNoGateCI{} against \SlopeDac{} gated,
still inside $1 \pm 0.15$, so the gate does not create the registration; what
it buys is precision, the ungated fit being the loosest of any admitted
condition.
The eighteen conditions we score are the thirteen neural ones, the vocoder,
and Opus and MP3 at two bitrates each; the two octave repeats of EnCodec 24k
at 3~kbps are excluded from that count, since they repeat a condition already
in it, and the table prints twenty rows because they are shown. Those
eighteen conditions, as twenty runs, are the set Figure \ref{fig:guards} ranges over and Table \ref{tab:exclusion} lists, and eighteen less the four refused --- DAC 44k,
SNAC 24k, Opus at 12~kbps and MP3 at 32~kbps --- is the fourteen admitted.
The HE-AAC and CELT sweeps carry their own gate figures in
Table \ref{tab:sbr} instead.
For DAC 16k the gate's rate is flat across the semitone over the whole sweep but not
at the on-grid reference, where the bias of Figure \ref{fig:conditions} is measured
(Table \ref{tab:gateprofile}): there it rises from 48\% in the 0 to 10 cent
bin to 62.5\% in the 40 to 50 cent bin, a gate correlated with grid distance.
What it removes are subharmonic returns at residuals near $\pm 1200$
cents, so folding modulo 1200 and keeping every trial is the right check:
that gives $-0.14$ [$-0.27$, 0.01] against the gated $-0.13$, the same
null with a tighter interval. 

Opus is gated at 47\%, the highest rate of any admitted condition after DAC 16k, and gets the same check.
Folding its residuals modulo 1200 cents and keeping every trial gives an
amplitude of 1.61 $\pm$ 0.39 cents and a bias of $+0.02$
[$-0.31$, 0.38], against $1.57 \pm 0.37$ and $0.00$ [0.00, 0.42] gated,
so the classical control's null is not a product of the gate either. 

\begin{table}[htbp]
\caption{Tracking-gate rate for DAC 16k by distance $|\delta|$ from the
nearest grid point, over the whole sweep and at the on-grid reference
alone; EnCodec at 3~kbps gates 0.0\% in every bin.}
\label{tab:gateprofile}
\begin{center}
\footnotesize
\begin{tabular}{lccccc}
\toprule
$|\delta|$ (c) & 0--10 & 10--20 & 20--30 & 30--40 & 40--50 \\
\midrule
All trials ($n = 38{,}560$)      & 65.1\% & 64.4\% & 65.1\% & 65.2\% & 65.7\% \\
On-grid reference ($n = 3{,}856$) & 48.0\% & 49.5\% & 56.8\% & 59.4\% & 62.5\% \\
\bottomrule
\end{tabular}
\end{center}
\end{table} The \emph{estimator cross-check} additionally drops
trials on which the spectral and autocorrelation estimators disagree. It is
reported only as a robustness variant because it does not fire uniformly:
under an on-grid reference its exclusions concentrate 40 to 50 cents from a
grid point, and under a reference detuned by 50 cents they concentrate 0 to
10 cents from one. On the headline run it raises the off-grid-to-on-grid error ratio from
\RatioEncodec{} to \RatioEncodecStrict{} and the bias from \BiasEncodec{} to
\BiasEncodecStrict{} cents while leaving the registration slope at 1.0011,
so no exclusion rule creates the effect. For the speech-shaped stimuli the cross-check discards most trials,
tripping the retention guard of Appendix \ref{sec:refused} on the EnCodec vowel condition, which is the practical reason
it cannot be the primary rule.

\begin{table}[htbp]
\caption{Tracking-gate exclusion rate, twenty runs over the eighteen
measured conditions plus two octave repeats (text),
with the two
guard values of Appendix \ref{sec:refused}: the amplitude coefficient of
variation across detunings, and retention after the gate.}
\label{tab:exclusion}
\begin{center}
\footnotesize
\begin{tabular}{llccc}
\toprule
\textbf{Run} & \textbf{Codec} & \textbf{Gated} & \textbf{Amplitude cv} & \textbf{Retention} \\
\midrule
detune\_encodec3         & EnCodec 24k, 3 kbps    & 0.0\%  & 0.012 & 1.00 \\
detune\_encodec24kbps    & EnCodec 24k, 24 kbps   & 0.0\%  & 0.009 & 1.00 \\
detune\_encodec48        & EnCodec 48k, 6 kbps    & 2.7\%  & 0.027 & 0.97 \\
detune\_mimi             & Mimi                   & 0.4\%  & 0.119 & 1.00 \\
detune\_vowel\_speechtok & SpeechTokenizer, vowels & 0.0\% & 0.137 & 1.00 \\
detune\_dac16            & DAC 16k                & \GateExclDac.1\% & 0.208 & 0.349 \\
detune\_snac32           & SNAC 32k               & 0.0\%  & 0.084 & 1.00 \\
detune\_wavtok$^\dagger$ & WavTokenizer, 0.9 kbps & 1.2\%  & 0.041 & 0.99 \\
detune\_vowel\_encodec   & EnCodec 24k, vowels    & 1.5\%  & 0.052 & 0.98 \\
detune\_dac24            & DAC 24k                & 0.0\%  & 0.104 & 1.00 \\
detune\_snac44           & SNAC 44k               & 2.3\%  & 0.183 & 0.98 \\
detune\_bigvgan$^\dagger$ & BigVGAN (vocoder)     & 1.8\%  & 0.074 & 0.98 \\
\midrule
detune\_dac44            & DAC 44k (refused)      & 5.5\%  & 0.407 & 0.95 \\
detune\_snac             & SNAC 24k (refused)     & 93.2\% & 0.572 & 0.068 \\
\midrule
detune\_encodec3\_220    & EnCodec 24k at 220 Hz  & 0.4\%  & 0.017 & 1.00 \\
detune\_encodec3\_880    & EnCodec 24k at 880 Hz  & 9.2\%  & 0.096 & 0.91 \\
detune\_opus6            & Opus 6 kbps            & 46.7\% & 0.233 & 0.53 \\
detune\_opus12           & Opus 12 kbps (refused) & 17.9\% & 0.621 & 0.82 \\
detune\_mp316            & MP3 16 kbps            & 0.0\%  & 0.065 & 1.00 \\
detune\_mp332            & MP3 32 kbps (refused)  & 0.0\%  & 0.802 & 1.00 \\
\bottomrule
\end{tabular}
\end{center}
$^\dagger$ The WavTokenizer and BigVGAN sweeps, also reported in Tables \ref{tab:c4} and \ref{tab:bandedge}.
\end{table}

DAC 16k's null is discussed with its power in Appendix \ref{sec:dacpower},
and Appendix \ref{sec:causal-full} gives the EnCodec fine-tuning contrast of Section \ref{sec:causal} on that codec (Table \ref{tab:causal-dac}).

\subsection{The refused conditions in full}
\label{sec:refused}

Four conditions are refused: SNAC 24k and DAC 44k among the neural codecs
(Table \ref{tab:c4}), and Opus at 12~kbps and MP3 at 32~kbps among the
classical controls (Table \ref{tab:classical}). Fitting a phase regression to SNAC at 24~kHz produced a slope of
$-0.92$ at $R^2 = 0.61$, which has the form of a finding and is not one:
that codec destroys these stimuli, with median errors of 201 cents on-grid
and 551 off-grid, 6.8\% of trials surviving, and per-condition sinusoid
fits below $R^2 = 0.081$. The phases were noise and the regression a line
through noise. A different failure, an amplitude too unstable to carry a phase (cv 0.407), gave DAC 44k an apparent slope of $1.0170$
at $R^2 = 0.994$ from amplitudes of 0.06 to 0.18 cents.

Per-condition $R^2$ does not discriminate these cases, since a genuine
small-amplitude effect has low $R^2$ against trial noise while still
giving a precise phase from a thousand trials --- SNAC 44k sits at $R^2$
of 0.03 to 0.06 and regresses at 0.997. Two tests do, and both follow from
the prediction: the amplitude must be flat across detuning, because the
claim is that detuning moves the phase and nothing else, and a condition
retaining almost no trials has no phase to speak of. The thresholds are an
amplitude coefficient of variation of at most 0.35 and a retention of at
least 25\%. Both are recorded in the registration file, and neither decides a verdict:
on every run's values, each reported
condition has cv at most 0.233 and retention at least 0.349, while the
nearest refusals are DAC 44k at cv 0.407 (retention 0.95) and SNAC 24k at retention 0.068 (cv 0.572), so the reported set is
the same for any cv limit in $[0.233, 0.407)$ and any retention limit in
$(0.068, 0.349]$.

\begin{figure}[htbp]
\centering
\includegraphics[width=\linewidth]{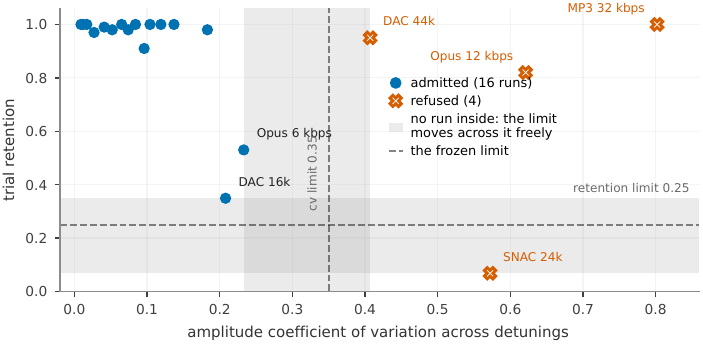}
\caption{\textbf{The two guards, and why their values do not decide the
reported set.} Every run of Table \ref{tab:exclusion} --- runs, not
conditions, so the octave repeats are separate points. Each band spans
values with no run inside it, so a limit crossing it changes nothing.}
\label{fig:guards}
\end{figure}

Because DAC 16k's retention of 0.349 is the lowest of any admitted condition, Figure \ref{fig:guards} plots how the reported set depends on where the two thresholds are put. The admitted set is the same fourteen conditions at every
cv limit from 0.25 to 0.40 crossed with every retention limit from 0.15
to 0.34, and DAC 16k is admitted throughout; only raising the cv limit to
0.45 changes anything, by admitting DAC 44k. 

\noindent Each admissible range is bounded on one side by Opus and DAC 16k and on the other by a refusal, so DAC 16k is the admitted run nearest the retention limit.

\section{The measurement in full}
\label{sec:exp1-full}

\subsection{Registration, the codebook probe and the corpora}

One caution on reading
the table that follows: six of its eleven codec rows clear zero on the printed intervals, which is the paper's count; folding in the between-run component of Appendix \ref{sec:betweenrun} gives five at Satterthwaite degrees of freedom, dropping the vowel condition from [0.19, 0.60] to $[-0.14, 1.00]$, and four at $t_4$. Rerunning
the registration under the estimator's cross-check leaves every fitted slope interval inside the margin, SpeechTokenizer's included: its cross-check
slope is 0.9893 [0.9043, 1.0743] where its primary slope, 0.8559 [0.8240,
0.8878], is the one row that does not register. So the single registration failure holds under the primary rule only: the cross-check, whose retention guard refuses the EnCodec vowel condition, registers all ten conditions it admits. The cross-check column is omitted here for width.

\begin{table}[htbp]
\caption{Registration for every measured neural condition, the vocoder and
two fine-tuned arms included. Slope is against $3.6^\circ$/cent; a dash is a
quantity the row lacks. $^\ast$99.55\% over the eleven codec rows, the
Bonferroni family ($z = 2.84$); 95\% for the vocoder and fine-tuned rows, outside it.}
\label{tab:c4}
\begin{center}
\scriptsize
\setlength{\tabcolsep}{4pt}
\resizebox{\linewidth}{!}{%
\begin{tabular}{llcccc}
\toprule
\textbf{Codec} & \textbf{Point, stimulus} &
\textbf{Slope [95\% CI]} & \textbf{$R^2$} & \textbf{Phase} & \textbf{Bias (c)$^\ast$} \\
\midrule
EnCodec 24k          & 3 kbps, tones  & \SlopeEncodec{} \SlopeEncodecCI{} & \SlopeEncodecRsq{} & $+155^\circ$ & $+12.55$ [10.71,\,13.67] \\
EnCodec 24k          & 24 kbps, tones & 0.9972 [0.9922,\,1.0021] & 0.99996 & $+151^\circ$ & $+8.03$ [6.45,\,8.81] \\
EnCodec 48k, music   & 6 kbps, tones  & 1.0188 [1.0042,\,1.0334] & 0.99969 & $+174^\circ$ & $+6.54$ [5.83,\,7.80] \\
WavTokenizer         & 0.9 kbps, tones & \WavSlope{} \WavSlopeCI{} & 0.99992 & $\WavPhase^\circ$ & $+7.61$ [6.44,\,8.52] \\
BigVGAN (vocoder)    & mel input, tones & \VocSlope{} \VocSlopeCI{} & 0.99982 & $\VocPhase^\circ$ & $+4.82$ [3.91,\,5.64] \\
Mimi                 & Q8, tones      & 0.9576 [0.9293,\,0.9858] & 0.99869 & $+132^\circ$ & $+1.19$ [$-0.15$,\,2.86] \\
SpeechTokenizer      & Q8, vowels     & 0.8559 [0.8240,\,0.8878] & 0.99792 & $+114^\circ$ & $-0.03$ [$-0.21$,\,0.14] \\
DAC 16k              & Q6, tones      & 1.0199 [0.9570,\,1.0827] & 0.99432 & $+82^\circ$  & $-0.13$ [$-0.55$,\,0.07] \\
SNAC 32k             & default, tones & 0.9638 [0.9259,\,1.0018] & 0.99767 & $+149^\circ$ & $+0.61$ [0.18,\,1.02] \\
EnCodec 24k          & 3 kbps, vowels & 1.0109 [0.9897,\,1.0321] & 0.99934 & $+164^\circ$ & $+0.43$ [0.19,\,0.60] \\
DAC 24k              & Q8, tones      & 0.9785 [0.9508,\,1.0062] & 0.99880 & $+121^\circ$ & $+0.01$ [$-0.22$,\,0.13] \\
SNAC 44k             & default, tones & 0.9949 [0.9542,\,1.0356] & 0.99749 & $-125^\circ$ & $-0.14$ [$-0.29$,\,0.07] \\
\midrule
EnCodec, FT original clips & 3 kbps, tones & 0.9991 [0.9914,\,1.0068] & 0.99991 & -- & -- \\
EnCodec, FT flattened clips & 3 kbps, tones & 0.9975 [0.9900,\,1.0051] & 0.99991 & -- & -- \\
\midrule
DAC 44k              & Q4, tones      & \multicolumn{4}{c}{\emph{not measurable}} \\
SNAC 24k             & default, tones & \multicolumn{4}{c}{\emph{not measurable}} \\
\bottomrule
\end{tabular}}
\end{center}
\end{table}

\begin{table}[htbp]
\caption{Codebook probe: positions of code-assignment boundaries within
the semitone, pooled over four quantiser levels, tested for circular
concentration. The Rayleigh test rules out strong grid alignment, not a
weak one; the last three rows say how weak.}
\label{tab:probe}
\begin{center}
\footnotesize
\begin{tabular}{lc}
\toprule
Boundaries located                       & \ProbeBoundaries \\
Mean distance to nearest grid point      & \ProbeMeanDist{} cents \\
Expected under uniform                   & 25.0 cents \\
Mean resultant length $\bar{r}$          & 0.008 \\
Rayleigh $p$                             & \ProbeRayleighP \\
Rayleigh $p$ on doubled angles           & 0.83 \\
Chi-square $p$, ten 10-cent bins         & 0.65 \\
Per-level Rayleigh $p$ (four levels)     & 0.16, 0.91, 0.29, 1.00 \\
\midrule
Detectable $\bar{r}$ at 80\% power        & \ProbeFloor \\
\quad as mean distance to nearest grid point & \ProbeFloorCents{} cents \\
Power at the measured $\bar{r}$          & \ProbePower\% \\
\bottomrule
\end{tabular}
\end{center}
\end{table}

\begin{table}[htbp]
\caption{Within-semitone $F_0$ density of the training corpora as
peak-to-mean, where 1.0 is flat, against the floor sampling alone gives at
that size. The flattened corpus is Section \ref{sec:causal}'s manipulation,
which leaves timbre, instrumentation and production untouched.}
\label{tab:corpora}
\begin{center}
\footnotesize
\begin{tabular}{lccc}
\toprule
\textbf{Corpus} & \textbf{$F_0$ estimates} & \textbf{Peak/mean} &
\textbf{Flat floor} \\
\midrule
GTZAN, Western music        & 180{,}859 & \MusicPeak   & \PeakNullMusic \\
GTZAN, tuning smeared flat  & 175{,}552 & \DetunedPeak & \PeakNullMusic \\
GTZAN, quantised to 24-TET  & \QuarterCount & \QuarterPeakZero at 0~c, \QuarterPeakFifty at 50~c & \PeakNullMusic \\
LibriSpeech, speech         & 53{,}678  & \SpeechPeak  & \PeakNullSpeech \\
\bottomrule
\end{tabular}
\end{center}
\end{table}

\paragraph{On the codebook probe and prior reports of pitch structure.}
\citet{paek2025sae} report discretised pitch features read directly from
codec latents, which bears on our Rayleigh null. The two probe different objects: theirs is a learned feature over continuous latents, ours
is the circular distribution of code-assignment \emph{boundaries} within a
semitone. A latent space can carry pitch information in a form our test does not probe, and our null bounds the claim that assignment boundaries align \emph{strongly} with 12-TET, leaving a weak alignment open. Neither result excludes the other.

\subsection{The octave test, the residual's shape and the corpora}
\label{sec:extra-figures}
\begin{figure}[htbp]
\centering
\includegraphics[width=\linewidth]{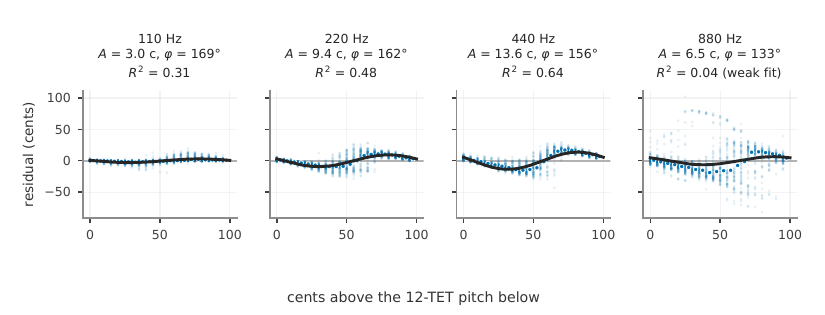}
\caption{\textbf{The period is one semitone, not one frequency interval.}
A 100-cent-period sinusoid at four references an octave apart; stride
structure would halve its period each octave. Fits are from the octave run,
so 440~Hz reads 13.6 against Figure \ref{fig:shape}'s 13.91.}
\label{fig:octaves}
\end{figure}

\begin{figure}[htbp]
\centering
\includegraphics[width=\linewidth]{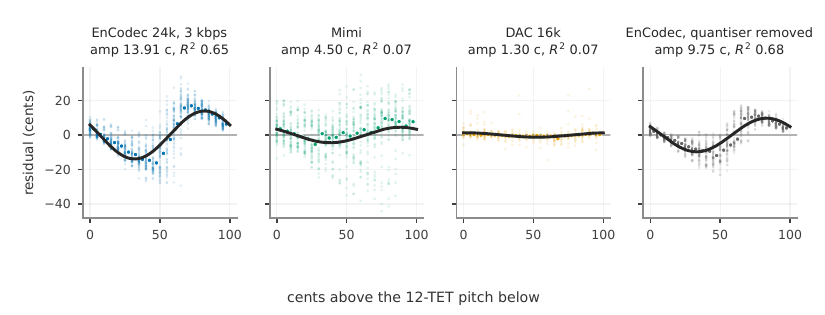}
\caption{\textbf{The residual, one panel per condition.} Folded into one
semitone at 440~Hz, the rightmost panel EnCodec with the quantiser
removed. Pale points are trials, solid points binned medians, the curve
the fit; titles are single-condition fits, not means over detuning.}
\label{fig:shape}
\end{figure}

\begin{figure}[htbp]
\centering
\includegraphics[width=\linewidth]{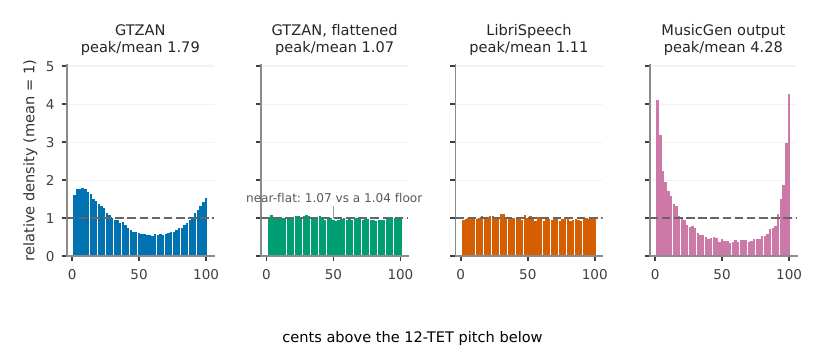}
\caption{\textbf{What the corpora put where, and a generator.}
Within-semitone $F_0$ density of Western music, its tuning-flattened copy,
speech and MusicGen's output. Flat-sampling floors: 1.04 for both GTZAN
arms, 1.07 speech, 1.12 MusicGen. The flattened arm reads 1.07, near-flat
and not flat.}
\label{fig:histograms}
\end{figure}

Figures \ref{fig:octaves} to \ref{fig:histograms} carry the octave test,
the residual's shape and the corpus densities; each caption states what it shows. Two further notes apply. The amplitudes in the titles of Figure
\ref{fig:shape} are single-condition fits at the 440~Hz reference, so they
differ from the mean over detuning: 13.91, from the single-reference pass of
Appendix \ref{sec:accum}, against Table \ref{tab:statmap}'s 13.72 for
EnCodec, and 4.50 against 4.97 for Mimi and
1.30 against 1.78 for DAC 16k, the last two read off the same fits as the
figure rather than off any table, at $R^2 = 0.07$, which marks them weak. And the
waveform comparison of Appendix \ref{sec:foil-full}, sinusoid $R^2 = 0.654$ against sawtooth
$0.586$, is that same 440~Hz condition.

\begin{table}[htbp]
\caption{\textbf{The reading rises with vibrato depth from 10 cents up.} EnCodec at 3~kbps on
complexes carrying 5.5~Hz vibrato of the stated depth, on the
two-reference sweep of Appendix \ref{sec:generator}. Only the trend across
depth is read here; the level is not comparable with the headline run.}
\label{tab:vibrato}
\begin{center}
\footnotesize
\begin{tabular}{lccc} \toprule \textbf{Vibrato depth (c)} & \textbf{Coded grid bias (c)} & \textbf{Uncoded $|r|$ (c)} & \textbf{Uncoded signed (c)} \\ \midrule 0 & 9.06 & 0.00 & $-0.00$ \\ 5 & 9.03 & 0.42 & $-0.00$ \\ 10 & 9.86 & 1.04 & 0.01 \\ 20 & 12.72 & 2.42 & 0.06 \\ 40 & 16.03 & 3.31 & 0.07 \\ \bottomrule
\end{tabular}
\end{center}
\end{table}

\subsection{Registration at other octaves}
\label{sec:registers}

The headline registration sweep detunes a 440~Hz reference. Repeating it with
the reference at 220 and 880~Hz gives relative slopes of 0.992
[0.982,\,1.003] with amplitude $9.43 \pm 0.16$ cents at 220~Hz and 0.968
[0.936,\,0.999] with amplitude $5.99 \pm 0.58$ cents at 880~Hz (ten detuning conditions and a $t(8)$ interval throughout, the 100-cent
point folding onto $d = 0$), both at $R^2 > 0.998$. The 880~Hz interval [0.936, 0.999] just excludes 1 but lies inside $1 \pm 0.15$, so the lock holds at both registers, less precisely at 880. These
amplitudes are means over the ten detunings of a registration sweep,
where Appendix \ref{sec:octave-full}'s 9.38 and 6.46 are single-condition
fits from the octave run, which is why the two differ by up to 8\%. 

\subsection{The octave sweep, and the edge as a transition}
\label{sec:octave-full}

A period of one semitone is a period in \emph{log} frequency. Convolutional
strides, frame rates and filter lengths impose structure in \emph{linear}
frequency, whose period in cents halves with every octave. Sweeping four
reference pitches an octave apart, a 100-cent-period fit succeeds at three of them,
with amplitudes of 2.99, 9.38, 13.64 and 6.46 cents at 110, 220, 440 and
880~Hz and phases of 169, 162, 156 and 133 degrees, a range of 36 degrees. A linear-frequency origin would have made these fits fail (Figure
\ref{fig:octaves}). Amplitude varies strongly with octave and peaks near 440~Hz, a pattern taken up below; the 880~Hz fit is the noisiest of the four ($R^2 = 0.04$), so the argument rests on the three lower registers. The 880~Hz reference tone keeps all eight partials, since $8 \times 880 = 7040$~Hz clears 95\% of Nyquist
at every rate in Table \ref{tab:checkpoints}. The second tone sits at
$880 \times 2^{\theta/1200}$, so partial 8 leaves the band above
$\theta \approx 835$ cents and partial 7 above $\theta \approx 1066$, and the
generator drops them rather than aliasing (Appendix \ref{sec:generator}).
The top three tenths of the 880~Hz sweep is therefore read on six or seven
partials by an estimator fitting eight with $k^2$ weights, putting the
heaviest weight on partials that are not there. Restricted to $\theta \le 600$ cents, where all eight survive,
the fit's $R^2$ rises from 0.04 to 0.31 and the amplitude from 6.46 to
9.1 cents. Much of the 880~Hz anomaly is a stimulus artefact; what remains after the
restriction is smaller and is taken up below. The lower registers are
unaffected: at 440~Hz the second tone's eighth partial reaches 7040~Hz.

\begin{table}[htbp]
\caption{\textbf{The band edge is a property of the codec, not of the
octave.} EnCodec 24k at 3~kbps. $b^{\mathrm{unif}}$ is Equation
\ref{eq:pullshare} and $b^{\mathrm{soft}}$ the soft-edge fit. Edge from the twelve-partial stimulus, count from the probe; dash,
undefined; brackets, 99.55\% trial bootstraps, 110~Hz from the octave run.}
\label{tab:registeredge}
\begin{center}
\scriptsize
\begin{tabular}{lcccccc}
\toprule
\textbf{Reference} & \textbf{Edge (kHz)} & \textbf{At or above} & $\bar\ell$
& $b^{\mathrm{unif}}$ \textbf{(c)} & $b^{\mathrm{soft}}$ \textbf{(c)} &
\textbf{Measured (c)} \\
\midrule
110 Hz & 1.32 ($12f_0$) & 0 of 8 & --   & 0.0  & 2.52  & 2.75 [1.94, 3.55] \\
220 Hz & 1.32 ($6f_0$)  & 3 of 8 & 0.95 & 14.3 & 9.40  & 8.66 [7.31, 9.94] \\
440 Hz & 1.32 ($3f_0$)  & 6 of 8 & 0.90 & 27.0 & 12.50 & 12.55 [10.71, 13.67] \\
880 Hz & 1.76 ($2f_0$)  & 7 of 8 & 0.79 & 27.7 & 13.94 & 5.50 [4.12, 6.85] \\
\bottomrule
\end{tabular}
\end{center}
\end{table}

Equation \ref{eq:ladder} makes $f_{\mathrm{e}}$ the lowest
\emph{regenerated partial}, so per register it can only take values $kf_0$
and its
resolution is the partial spacing --- 110~Hz at the bottom register and
880~Hz at the top. Within that resolution the edge is \emph{identically}
1320~Hz at three of the four registers; at 880~Hz the design can bound it
only to $(0.88, 1.76]$~kHz and we report the attained value. The 880~Hz register does not resolve an edge, since the attainable edges either side of 1.32~kHz there are 880 and 1760~Hz, and is excluded from the edge columns of Tables \ref{tab:bandedge} and \ref{tab:edge-sens}, so EnCodec's 3~kbps entry is the 1.3~kHz the three lower registers
agree on and not the 1.4~kHz a mean over all four would give, and its $\bar\ell$ is the 440~Hz reading.

The table is the sharpest statement of what the account does and does not
buy. The edge does not move with the octave --- at 110, 220 and 440~Hz
it is the same 1320~Hz, reached as the twelfth, sixth and third partial
--- so it is the moving count of partials above a fixed frequency, not any
change in the codec, that drives the reading. But $b^{\mathrm{unif}}$ over-predicts the measured bias
everywhere it predicts anything --- 0.61 of prediction at 220~Hz, 0.46 at
440, 0.20 at 880 --- and at 110~Hz it predicts nothing at all while 2.75
cents is measured. Both failures come from the same two idealisations, and
correcting them gives the $b^{\mathrm{soft}}$ column.

\paragraph{The edge is a transition, and regenerated partials roll off.}
$b^{\mathrm{unif}}$ treats the edge as a step and weights every partial
above it equally. Neither holds. 

\begin{proposition}[Leading-order form of the transition]
\label{prop:softedge}
Let $T(f) \in (0,1)$ be the fraction of a partial's energy the decoder
transmits rather than regenerates, smooth and decreasing, with the soft
edge $f_{\mathrm{e}}^{\mathrm{soft}}$ defined by
$T(f_{\mathrm{e}}^{\mathrm{soft}}) = \tfrac12$ --- a continuous quantity,
distinct from Equation \ref{eq:ladder}'s discrete $f_{\mathrm{e}}$, which is
a multiple of $f_0$. Write $o = \log_2(f/f_{\mathrm{e}}^{\mathrm{soft}})$, read $T$ as a function of $o$, and let $L(o) = \log\!\big(T/(1-T)\big)$. Then,
to first order in $o$,
\begin{equation}
1 - T \;=\; \frac{1}{1 + e^{-o/w}} + O(o^2),
\qquad w \;=\; -\Big(\tfrac{dL}{do}\Big|_{o=0}\Big)^{-1} > 0,
\label{eq:softedge}
\end{equation}
so the regenerated share $\rho_k = \bar\ell\,\big(1 - T(o_k)\big)$ is
logistic in log frequency for \emph{any} smooth transmitted fraction.
\end{proposition}

\begin{proof}
$L$ is smooth wherever $T \in (0,1)$, and $L(0) = 0$ because $T = \tfrac12$
at the edge. Expanding about $o = 0$ gives $L(o) = \dot L(0)\,o + O(o^2)$
with $\dot L = dL/do$, and $\dot L(0) < 0$ since $T$ decreases, so
$w > 0$. Inverting the logit, $1 - T = \big(1 + e^{L}\big)^{-1}$, and
substituting $L = -o/w$ gives Equation \ref{eq:softedge}. Note that
$\dot L$ is the derivative in \emph{octaves}: the derivative in frequency
differs from it by a factor $f\ln 2$.
\end{proof}

The logistic is the leading-order form near the edge rather than a fitted
family, and $w$ is the reciprocal log-odds slope of $T$ there,
measured in octaves. It is the model's one \emph{fitted} parameter, but not
its only degree of freedom: $\bar\ell$ is held and the roll-off $\nu$, defined below, is chosen at the low end of its measured range, so the model carries one
fitted parameter and two chosen constants. Two sensitivities follow. At the top of the measured 4.5 to 7~dB attenuation
range --- 7~dB over the same 0.415 octaves the paragraph below uses, so
$\nu = 16.9$~dB per octave --- a refitted width holds only two of the four
registers within 9\%. And the expansion above is local while the fit
evaluates it out to $|o| \approx 8w$ at 110~Hz, where none of the fitted 2.5 cents comes from a partial within one width of the edge.

The weighting adds no fitted parameter. The estimator weights partial $k$
by $k^2|X_k|^2$, which is flat across $k$ for the $1/n$ input, so a
regenerated partial enters only through its attenuation: returning $A_{\mathrm{dB}}$
dB down, it carries weight $10^{-A_{\mathrm{dB}}/10}$ relative to a transmitted one. That is
the estimator's definition, not an assumption. Taking $A$ linear in log
frequency above the edge and zero below it, $A_{\mathrm{dB}} = \nu\max(o, 0)$ --- a
transmitted partial is not boosted, only an invented one is attenuated ---
the slope $\nu$ is anchored to a measurement rather than fitted:
regenerated partials at 3~kbps return 4.5~dB down, and the first partial
above a 1320~Hz edge at a 440~Hz reference sits $0.415$ octaves up, so
$\nu = 10.8$~dB per octave --- anchored at the low end of the 4.5 to 7~dB
range Table \ref{tab:bound-check} reports. The predicted reading is
then the weight-averaged displacement, $|\delta_0| \sum_k w_k \rho_k / \sum_k w_k$.

We hold $\bar\ell$ at 0.90, the 440~Hz value, at every register: Table
\ref{tab:registeredge} leaves it undefined at 110~Hz, and using each row's
own value moves the 220~Hz prediction outside 9\%. Fitting the single
remaining parameter on the four registers in log ratio,
so that each counts equally, gives $w = 0.45$ octaves
(\texttt{analyze\_softedge.py}). \textbf{One fitted width then reproduces,
in sample, three of the four registers to within 9\%}, 110~Hz among them, and 440~Hz
to within a tenth of a cent: 2.52 against 2.75, 9.40 against 8.66, 12.50
against 12.55. The 110~Hz reading needs no second mechanism. It is the same one, acting on the partials the step model places wholly below the edge: at 110~Hz the seventh and eighth partials, at 770 and
880~Hz, sit 1.7 and 1.3 widths below the edge --- outside the transition on
a one-width reading, but far nearer it than the fundamental's eight --- and
that is where the 2.75 cents comes from. The prediction is an extrapolation in either case.

The 880~Hz register is over-predicted, by a factor of 2.5. Part of that is the stimulus artefact above. Restricted to
$\theta \le 600$ cents, where all eight survive, the measured off-grid bias
rises from 5.50 to 7.8 [5.9, 9.7] and the over-prediction falls from 2.5 to
1.8. It does not fall to 1. Dropping partials from the model changes its
prediction by less than 2\%, because the roll-off has already given the
high partials almost no weight, so the missing partials cannot be the whole
story --- what they change is the measurement, not the prediction.

What remains at 880~Hz sits in one register: the only one whose partial spacing cannot resolve the
edge, bounded only to $(0.88, 1.76]$~kHz, and the only one whose $\bar\ell$
falls below 0.85. A model with one fitted parameter and two chosen
constants that agrees at three of four registers, and at two of four if the
roll-off is taken at the other end of its range, is a better account than the reference it replaces, with one register left open.

\subsection{Which partials move}
\label{sec:spectral}

\begin{figure}[tb]
\centering
\includegraphics[width=\linewidth]{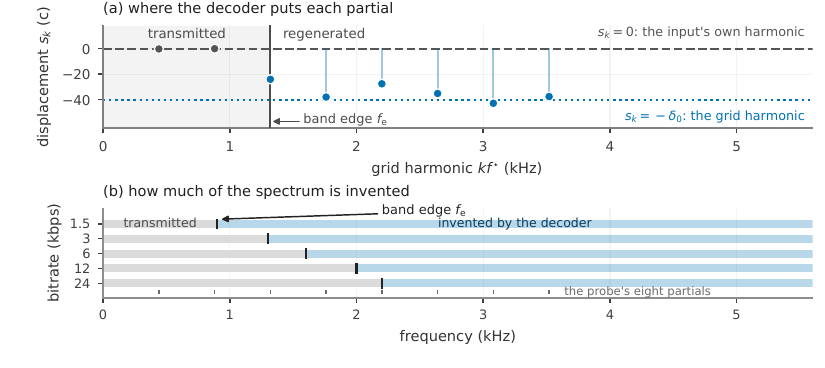}
\caption{\textbf{What the decoder invents, and where it puts it.} (a) The
eight partials the estimator fits, 440~Hz at $\delta_0 = +40$ cents,
EnCodec at 3~kbps, plotted at the grid harmonics $kf^{\star}$ with the
input partials 40 cents above each.
(b) The transmitted/invented split across five bitrates.}
\label{fig:bandedge}
\end{figure}

\begin{table}[htbp]
\caption{\textbf{What the estimator reads against what the partials did.}
\emph{Uniform-weight} is the mean per-partial displacement over eight
partials, \emph{Reading} what the amplitude-weighted fit returns. The ratio is below one because a regenerated partial returns 4.5 to 7~dB down.}
\label{tab:bound-check}
\begin{center}
\scriptsize
\begin{tabular}{lcccccc}
\toprule
\textbf{Bitrate} & \textbf{Edge} & \textbf{At or above} & $\bar\ell$ & \textbf{Uniform-weight (c)} & \textbf{Reading (c)} & \textbf{Ratio} \\
\midrule
\multicolumn{7}{l}{\emph{$\delta_0 = -40$ cents}} \\
1.5 kbps & H2 (880 Hz) & 7 & 1.04 & 36.5 & 24.4 & 0.67 \\
3 kbps   & H3 (1320 Hz) & 6 & 1.00 & 30.1 & 20.7 & 0.69 \\
24 kbps  & H5 (2200 Hz) & 4 & 0.86 & 17.3 & 7.3  & 0.42 \\
\midrule
\multicolumn{7}{l}{\emph{$\delta_0 = +40$ cents}} \\
1.5 kbps & H2 (880 Hz) & 7 & 0.81 & 28.4 & 18.1 & 0.64 \\
3 kbps   & H3 (1320 Hz) & 6 & 0.85 & 25.6 & 16.9 & 0.66 \\
24 kbps  & H5 (2200 Hz) & 4 & 0.58 & 11.7 & 5.9  & 0.50 \\
\bottomrule
\end{tabular}
\end{center}
\end{table}

Table \ref{tab:spectral} gives the per-partial detail for EnCodec 24~kHz at
three bitrates and both detuning signs, all at a 440~Hz reference, the most
direct picture of the mechanism; Table \ref{tab:bound-check} is read off it; the sweep over every codec, four registers,
twelve partials, the fine-tuned decoders and sixty NSynth notes is
summarised in Table \ref{tab:bandedge} and Figure \ref{fig:bandedge}.
Both are computed from unrounded displacements, so neither reproduces exactly from the printed rows of Table \ref{tab:spectral}. Tables \ref{tab:bound-check} and \ref{tab:bandedge} report $\bar\ell$ on different scopes and need not agree: the former is 440~Hz at $\delta_0 = \pm40$ exactly, where the latter is a single-register reading, 440~Hz except where a row says otherwise, over every $|\delta_0| \ge 20$.

At 24~kbps the edge is H5, but H8 displaces 4.4 cents and,
on the sharp side, H5 and H6 displace 1.7 and 5.9, giving
$\bar\ell = 0.86$ and $0.58$. Restricted to partials that moved at all
(a 20-cent cut) the same rows give 1.11 and 1.07. So on this reading, which
conditions on displacement and is an upper bound (Appendix
\ref{sec:confirmatory-pass}), regenerated partials go most of the way to the
grid harmonic at every bitrate; what falls with bitrate is how many of them
there are. We keep the inclusive definition
because Equation \ref{eq:pullshare} needs it --- the estimator averages
over its whole partial set --- but the inclusive $\bar\ell$ is not ``how
far a regenerated partial moves''. The 1.5 and 3~kbps rows are unaffected.

Three accounts of a residual in a harmonic-fit estimator's reading differ
in the high-resolution spectrum of the decoded tone: a moved fundamental
gives one displaced line, an added grid component gives a second line
beside an unmoved one, and regenerated partials leave the fundamental where
it was and move the lines above a band edge. \texttt{spectral\_check.py} synthesises twelve-partial tones at 440 and
220~Hz, detuned by $\delta \in \{0, \pm 20, \pm 30, \pm 40\}$ cents, codes
them through EnCodec 24~kHz at three bitrates, and locates each partial to
0.09-cent bins at 440~Hz under the 4.4~Hz main lobe of the 0.9~s Hann
window of Section \ref{sec:method-pitch}. At every
bitrate and detuning the decoded line at $f_0$ sits within \CodecFundMax{}
cents of the input \emph{on the mean over repetitions}, which is what Table
\ref{tab:spectral} prints, with its $-3$~dB width unchanged, and the level
at the 12-TET frequency is 25 to 60~dB below it. Single repetitions scatter wider than that mean, and we give the spread
rather than the bound alone: the largest at 440~Hz is \CodecFundRepMax{}
cents at 1.5~kbps, and over the whole sweep \CodecFundSweepMax{} against a
median of \CodecFundMedian{} (\texttt{spectral\_sweep.csv}). The claim rests
on the mean --- that the fundamental carries no displacement locked to the
detuning --- and not on no repetition ever moving. Above the band edge the line at the input
frequency is 10 to 40~dB down and a new line sits near, in the cleanest
cases exactly on, the corresponding harmonic of the nearest 12-TET
fundamental; the partial at the edge shows two lines of comparable level.
Both of Section \ref{sec:edgedef}'s thresholds are referred to the
input partial and not to the strongest decoded line, which matters at the
edge: the energy there divides between the two lines, so they sit within a
few decibels of each other while both fall more than 10~dB below the input.

\begin{table}[htbp]
\caption{Displacement of each decoded partial, cents, at 440~Hz and
$\delta_0 = \pm 40$; means over repetitions, so a partial carrying two lines
(H3 at 3~kbps) reads between them. Est.\ 8 is our estimator on all eight
partials, Est.\ 1--2 on the first two.}
\label{tab:spectral}
\begin{center}
\scriptsize
\setlength{\tabcolsep}{3.5pt}
\begin{tabular}{llrrrrrrrr|rr}
\toprule
\textbf{Bitrate} & $\delta_0$ & \textbf{H1} & \textbf{H2} & \textbf{H3} & \textbf{H4} & \textbf{H5} & \textbf{H6} & \textbf{H7} & \textbf{H8} & \textbf{Est.\ 8} & \textbf{Est.\ 1--2} \\
\midrule
1.5 kbps & $-40$ & $-0.0$ & $+46.5$ & $+39.0$ & $+35.5$ & $+49.2$ & $+42.2$ & $+39.8$ & $+39.9$ & $+24.4$ & $+4.3$ \\
1.5 kbps & $+40$ & $-0.2$ & $-29.9$ & $-40.8$ & $-24.6$ & $-34.9$ & $-33.9$ & $-34.3$ & $-28.8$ & $-18.1$ & $-2.0$ \\
3 kbps   & $-40$ & $-0.0$ & $+0.0$  & $+26.9$ & $+40.2$ & $+51.9$ & $+42.1$ & $+35.1$ & $+44.6$ & $+20.7$ & $-0.0$ \\
3 kbps   & $+40$ & $-0.2$ & $-0.0$  & $-24.0$ & $-37.9$ & $-27.5$ & $-35.1$ & $-42.8$ & $-37.5$ & $-16.9$ & $-0.1$ \\
24 kbps  & $-40$ & $+0.0$ & $+0.0$  & $-0.0$  & $+0.0$  & $+53.2$ & $+43.3$ & $+37.2$ & $+4.4$  & $+7.3$  & $+0.0$ \\
24 kbps  & $+40$ & $+0.0$ & $-0.0$  & $+0.1$  & $-0.9$  & $-1.7$  & $-5.9$  & $-42.8$ & $-42.4$ & $-5.9$  & $-0.0$ \\
\bottomrule
\end{tabular}
\end{center}
\end{table}

A decoder whose grid sits displaced from $f^{\star}$ reads the two signs of
detuning unequally, so the half-sum of the \emph{Est.\ 8} column estimates
that displacement: $(24.4 - 18.1)/2 = 3.2$ cents at 1.5~kbps and
$(20.7 - 16.9)/2 = 1.9$ at 3~kbps, against the 6.9 crossing of the
original-clips arm (Table \ref{tab:relocate}) --- an arm fine-tuned on
GTZAN, where the half-sum is read on stock EnCodec, so the two are not
matched and the gap between them is not all displacement. The 24~kbps row gives 0.7 on a residual too small to carry the statistic. 

The vocoder is the one condition whose \emph{fundamental} moves: reading
BigVGAN's H1 through the same spectral procedure gives $\VocFundMove{}$
\VocFundMoveCI{} cents, against $|s_1| \le 0.2$ for every EnCodec row of
Table \ref{tab:spectral}. 

Part of both the half-sum and the 6.9-cent crossing is arithmetic rather than corpus. Equation
\ref{eq:ladder} refers $\ell_k$ to $k f^{\star}$, but $\{k f^{\star}\}$ is
not the chromatic grid: $5 f^{\star}$ sits 13.7 cents below the nearest 12-TET pitch and
$7 f^{\star}$ 31.2 cents below it, while $k = 3, 4, 6, 8$ sit within 2
cents. Over the six partials above a 3~kbps edge the mean gap
is $+6.83$ cents if every partial lands on the chromatic pitch, and $+1.6$ if $k = 7$ follows $7f^{\star}$ as Table \ref{tab:spectral} shows; the
half-sum statistic above gives 1.9. So part of the 6.9-cent crossing is
arithmetic present with no codec in the loop, and the rest arises in the coded path. A partial landing on
the 12-TET pitch nearest $5 f^{\star}$ scores $\ell_5 = 1.34$ at
$\delta_0 = -40$ and $0.66$ at $+40$, which is the direction every row of
Table \ref{tab:bandedge} takes and a source of the $\bar\ell > 1$
overshoots. We therefore do not read the 6.9-cent crossing as corpus evidence on
its own; the retuning arms of Appendix \ref{sec:causal-full}, which move
the crossing by a predicted amount, are what carry that claim.

\begin{table}[htbp]
\caption{\textbf{Band edge and ladder fraction}
(others: Tables \ref{tab:sbr}, \ref{tab:bwe}). Edge: mean over resolving registers. $\bar\ell$ per sign and their mean over $|\delta_0| \ge 20$, at 440~Hz, DAC 16k's at 880~Hz; brackets, BCa over up to twelve clusters, read as spread (Appendix \ref{sec:whatcovers}); dash, absent. \emph{Ref.}: grid read against.}
\label{tab:bandedge}
\begin{center}
\scriptsize
\setlength{\tabcolsep}{4pt}
\begin{tabular}{llccccc}
\toprule
& & & \multicolumn{3}{c}{\textbf{Ladder fraction}} & \\
\cmidrule(lr){4-6}
\textbf{Codec} & \textbf{Operating point} & \textbf{Edge (kHz)} & $\delta_0 < 0$ & $\delta_0 > 0$ & \textbf{Mean} & \textbf{Ref.} \\
\midrule
EnCodec 24k & 1.5 kbps & 0.9 kHz & 0.94 [0.88, 0.99] & 0.81 [0.71, 0.90] & 0.88 & 12-TET \\
EnCodec 24k & 3 kbps & 1.3 kHz & 0.96 [0.91, 1.00] & 0.84 [0.76, 0.92] & 0.90 & 12-TET \\
EnCodec 24k & 6 kbps & 1.6 kHz & 0.93 [0.86, 0.99] & 0.80 [0.69, 0.91] & 0.87 & 12-TET \\
EnCodec 24k & 24 kbps & 2.2 kHz & 0.86 [0.75, 0.96] & 0.58 [0.42, 0.74] & 0.72 & 12-TET \\
EnCodec 32k & 2.2 kbps & 1.4 kHz & 0.92 [0.86, 0.98] & 0.83 [0.74, 0.92] & 0.88 & 12-TET \\
EnCodec 48k, music & 6 kbps & 1.6 kHz & 0.91 [0.83, 0.99] & 0.66 [0.52, 0.80] & 0.79 & 12-TET \\
EnCodec, quantiser bypass & -- & 2.2 kHz & 0.84 [0.75, 0.93] & 0.71 [0.58, 0.84] & 0.78 & 12-TET \\
EnCodec, fine-tuned on GTZAN & 3 kbps & 2.0 kHz & 0.93 [0.87, 0.99] & 0.84 [0.75, 0.93] & 0.89 & 12-TET \\
EnCodec, fine-tuned on flattened GTZAN & 3 kbps & 2.0 kHz & 0.62 [0.50, 0.74] & 0.55 [0.41, 0.69] & 0.59 & 12-TET \\
EnCodec, fine-tuned on semitone GTZAN & 3 kbps & 2.0 kHz & 0.92 [0.85, 0.99] & 0.84 [0.74, 0.94] & \CtrlSemitone{} & 12-TET \\
EnCodec, fine-tuned on 0/100-cent GTZAN & 3 kbps & 2.0 kHz & 0.90 [0.82, 0.98] & 0.82 [0.71, 0.93] & \CtrlMixed{} & 12-TET \\
EnCodec, fine-tuned on $+33$-cent GTZAN & 3 kbps & 2.0 kHz & 0.91 [0.84, 0.98] & 0.82 [0.72, 0.92] & 0.87 & own grid \\
EnCodec, fine-tuned on 24-TET GTZAN & 3 kbps & 2.0 kHz & 0.88 [0.79, 0.96] & 0.79 [0.67, 0.90] & 0.84 & own grid \\
EnCodec, fine-tuned on Saraga & 3 kbps & 2.0 kHz & 0.85 [0.76, 0.94] & 0.76 [0.64, 0.88] & 0.81 & own grid \\
DAC 16k & Q6 & 4.4 kHz & 0.89 [0.78, 1.00] & 0.81 [0.68, 0.94] & 0.85 & 12-TET \\
WavTokenizer & 0.9 kbps & \WavEdge{} kHz & \WavLadderFlat{} [0.81, 0.95] & \WavLadderSharp{} [0.69, 0.89] & 0.84 & 12-TET \\
BigVGAN (vocoder) & mel input & 2.6 kHz & \VocLadder{} [0.60, 0.82] & 0.64 [0.51, 0.77] & 0.68 & 12-TET \\
Mimi & Q8 & 3.4 kHz & 0.79 [0.66, 0.92] & 0.71 [0.56, 0.86] & 0.75 & 12-TET \\
SNAC 32k & default & 3.1 kHz & 0.90 [0.79, 1.01] & 0.82 [0.69, 0.95] & 0.86 & 12-TET \\
\midrule
EnCodec 24k, NSynth notes & 3 kbps & 1.3 kHz & 0.83 [0.72, 0.94] & 0.74 [0.60, 0.88] & 0.79 & 12-TET \\
\bottomrule
\end{tabular}
\end{center}
\end{table}

\subsubsection{A saturating pull as an alternative to the ladder} One alternative to a ladder follows from a clipped model of the residual, and the readings used elsewhere in the paper do not separate it from a ladder. Equation \ref{eq:ladder} scores a partial against the distance
from the tone to the nearest grid pitch, and every tabulated ladder fraction is read at $|\delta_0| \ge 20$ cents. But (P1) failed against a
clipped model whose knee sits at 22 [19, 26] cents, so those readings run from just below the knee upward, largely where the residual has saturated. A regenerated
partial displaced by a bounded number of cents reproduces the same
$\bar\ell$ there: at $|\delta_0| = 40$ a cap of about 36 cents and a ladder
at 0.90 are the same measurement. One version of that alternative is
already excluded. A displacement with no grid in it has a fixed direction,
so it would read $\bar\ell$ of opposite signs at the two detuning signs, and every row of
Table \ref{tab:bandedge} is positive at both --- the
same argument Appendix \ref{sec:causal-full} makes against a global
transposition. What survives is a pull toward the grid that saturates,
which is not a rival to the grid claim but a statement about how far
$\bar\ell$ may be extrapolated.

Two things weigh against the cap
indirectly: the retuning arm of Appendix \ref{sec:causal-full} moves the
whole structure by 33 cents onto a location named in advance, which a cap
fixed in the codec does not predict, and the partials land near grid pitches
rather than at a constant offset from the input. Neither is decisive on its own, so we read $\bar\ell$ as a function of $|\delta_0|$ directly, where a pull saturating at $c$ cents reads $\min(c/|\delta_0|, 1)$. Read at twelve
signed detunings from 5 to 50 cents at the 440~Hz reference and 3~kbps, on a
run that reproduces Table \ref{tab:spectral} at the same rate and reference,
$\bar\ell$ is flat at about 0.87 across the range.

The low end carries the result. Below the clipped model's 22-cent knee they separate:
any cap at or above the knee is pinned at $\bar\ell = 1.00$ at
$|\delta_0| = 5$ and 10, since the partial reaches the grid and can go no
further, while a proportional ladder reads its usual value. It reads 0.87. The
high end says the same thing with more room: a 22-cent cap requires 0.44 at
$|\delta_0| = 50$ against 1.00 at 20, a factor of two, and the measured column
does not fall.

We therefore read the ladder as proportional and not as a bounded
displacement, on this evidence rather than on the two indirect arguments above, and $\bar\ell$ is not a statement confined to $|\delta_0| \ge 20$. The reading is 0.87 against the 0.90 quoted from the
primary condition, a difference inside the spread these readings carry.

\subsubsection{Sensitivity of the band edge to the level thresholds}
\label{sec:edge-sensitivity}

Equation \ref{eq:ladder} calls a partial transmitted when its decoded line
is within 6~dB of the input's and regenerated when it is more than 10~dB
down with the strongest nearby line elsewhere. Both numbers are choices,
and the band edge is the paper's central explanatory variable, so we
sweep them. Table \ref{tab:edge-sens} gives the EnCodec 24~kHz edge at
three bitrates under three threshold pairs, tightened to 3/6~dB and
loosened to 10/15~dB.

The placement clause is the one ingredient Section \ref{sec:edgedef}
names as conditioning on the estimand, so it is swept alongside the two dB
numbers rather than held fixed. Dropping the clause at each
of the three pairs moves the 3~kbps edge to 0.88~kHz at all three and the
headline $\bar\ell$ to 0.79, 0.78 and 0.77 from tight to loose. So the
clause is worth more than the thresholds are --- about 0.12 of ladder
fraction against 0.02 across the dB sweep --- and the two do not interact.
Dropping the clause moves the edge by one partial, within the one-partial tolerance of Table \ref{tab:edge-sens}. The clause's cost is in $\bar\ell$, so a reader who rejects it should read every $\bar\ell$ in this paper as up to 0.17 high and every edge as an upper bound, with the tier separation intact (Appendix \ref{sec:confirmatory-pass}).

\begin{table}[htbp]
\caption{Band edge (kHz) for EnCodec 24~kHz under three level-threshold
pairs. The edge moves by at most one partial and the ordering across
bitrate is never reversed, so no conclusion in Section
\ref{sec:spectral-main} turns on the choice.}
\label{tab:edge-sens}
\begin{center}
\footnotesize
\begin{tabular}{lccc}
\toprule
\textbf{Thresholds (transmitted / regenerated)} & \textbf{1.5 kbps} & \textbf{3 kbps} & \textbf{24 kbps} \\
\midrule
3 / 6~dB (tight)    & 0.9 & 1.3 & 2.0 \\
6 / 10~dB (reported) & 0.9 & 1.3 & 2.2 \\
10 / 15~dB (loose)  & 1.3 & 1.3 & 2.2 \\
\bottomrule
\end{tabular}
\end{center}
\end{table}

A partial more than 10~dB down with no strong line within 100 cents is
neither transmitted nor regenerated by these rules. We count it as
\emph{deleted}; it enters neither $\bar\ell$ nor the band edge, and
deletions are under 4\% of partials at every bitrate reported.
Where no partial is regenerated at all, the band edge is right-censored
at $0.95\,f_s/2$, the highest partial the generator admits. Counted over
spectral-sweep tones the rate is 0\% for EnCodec at every bitrate and
12\% for SNAC 32k, whose edge sits at 3.1~kHz. It is complete
for SNAC 44k, DAC 24k and the two vowel conditions, whose partials the
level rules classify as neither transmitted nor regenerated at any
reference we ran. Those four Table \ref{tab:bandedge} omits for right-censoring, as it omits SNAC 24k and DAC 44k under the guards of Appendix \ref{sec:refused}, which Table \ref{tab:confirmatory} reads instead; Figure \ref{fig:conditions} marks six rows \emph{not resolved}: those four plus Opus and MP3, which lie outside the spectral sweep.

\subsubsection{Measuring the edge on a codec we do not tabulate}
\label{sec:edgeprocedure}

Everything above describes how we measured $f_{\mathrm{e}}$ on the
conditions of Table \ref{tab:bandedge}. A reader whose codec is not in that
table needs the same procedure stated in one place, so here it is.

\begin{enumerate}
\item Synthesise a harmonic complex at a reference where the codec's
  plausible edge falls inside the partial set. 440~Hz with eight partials
  is our default; if the edge lands above every partial, move up an octave,
  as we do for DAC 16k, whose 4.4~kHz edge exceeds the eighth partial at
  440~Hz and forces a reading at 880~Hz.
\item Code and decode it, and take the spectrum on a 0.9~s Hann window at
  0.09-cent bins.
\item Around each input partial, classify the strongest line within 100
  cents by the rule of Section \ref{sec:edgedef}, which we do
  not restate here so that the two cannot drift apart. It scores level and
  placement jointly, so a full-level partial that has moved counts as
  transmitted; reading the clauses disjunctively instead would call it
  regenerated and put the edge lower.
\item The edge is the lowest regenerated partial, right-censored at
  $0.95 f_{\mathrm{s}}/2$ when no partial qualifies.
\end{enumerate}

A practitioner inherits three things, and they bound what the reading is worth. The first is that the edge is binned: every edge in
Table \ref{tab:confirmatory} is one of five values,
two to six times the 440~Hz reference, and quantities read across checkpoints inherit that: the
correlation with regenerated count, the tier rule and the eight checkpoints
we describe as sitting at EnCodec's own edge are all statements about a
variable binned at 440~Hz, so decoders whose true edges differ by up to a
few hundred hertz are called equal before any of it is computed. Reading
each edge again at an incommensurate reference would interleave the bins.
The second is resolution: the edge resolves only to the partial spacing, which
is $f_0$, so it is known to $\pm f_0/2$. The third is threshold sensitivity: it moves by at most one partial across the threshold range we swept (Table
\ref{tab:edge-sens}), which is the tolerance the 6 and 10~dB choices carry.

\subsection{The uniform-weight reference}
\label{sec:pullshare-def}

The refined estimator weights partial $k$ by $w_k \propto k^2|X_k|^2$
with $X_k$ the decoded amplitude, so for small displacements its residual
is the weighted mean of the per-partial displacements. A regenerated partial returns 4.5 to 7~dB down --- not the 10 to 40~dB
by which its \emph{input-frequency} line has fallen, which is a different
line --- so those weights are not known before the measurement. We therefore write the reference quantity
with the \emph{input-referred} weights $w_k^{\text{in}} \propto
k^2|X_k^{\text{in}}|^2$, which for a $1/n$ stimulus are uniform over the
estimator's eight partials. With the reference on the grid ($d = 0$, so $\delta_0 = \delta$),
that quantity is
\begin{equation}
b^{\text{unif}}(\theta) \;=\; |\delta_0|\;\bar\ell\;\,\frac{\sum_{k f_0 \ge f_{\mathrm{e}}} w_k^{\text{in}}}{\sum_k w_k^{\text{in}}},
\label{eq:pullshare}
\end{equation}
where $\bar\ell$ is the mean ladder fraction over the partials at or above
the band edge, transmitted ones included, and both sums run over the eight
partials the estimator fits. This is not a theoretical bound but an
identity: under uniform weights the right-hand side is exactly the mean of
the measured per-partial displacements, and we use it as the reference
against which the estimator's actual reading is compared. Two effects make
the measured bias smaller. A regenerated partial comes back attenuated, so
the decoded weights favour the transmitted partials the input-referred
weights treat equally; and a partial near the edge is a split line, which
the least-squares fit reads between its two positions rather than at the
stronger one Equation \ref{eq:ladder} takes. Both push the reading below
$b^{\text{unif}}$, and Table \ref{tab:bound-check} reports by how much, at both signs of $\delta_0$.

\subsection{The headline effect over a population of stimuli}
\label{sec:population}

We sweep six spectral envelopes --- the three of the main protocol
(Section \ref{sec:method-pitch}) and three more --- across the four registers of
Table \ref{tab:registeredge} at 3~kbps, twenty-four stimulus cells, and
resample both margins of that crossed design
(\texttt{analyze\_stimulus\_population.py}; Appendix \ref{sec:whatcovers} gives the three
variants and why this is the one we report). The 880~Hz
column carries the stimulus artefact of Appendix \ref{sec:octave-full}, but
dropping it leaves the median at 4.37 over the remaining eighteen cells, so
the population figure does not depend on it.

\begin{figure}[htbp]
\centering
\includegraphics[width=0.82\linewidth]{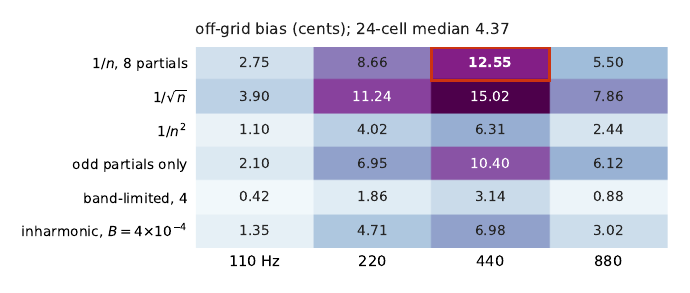}
\caption{\textbf{The headline stimulus against its own population.} Table
\ref{tab:population} as a map: rows are spectral envelopes, columns the four
reference registers, colour repeats the printed value. The boxed cell is the
tone we headline, at the 92nd percentile of the twenty-four.}
\label{fig:population}
\end{figure}

\begin{table}[htbp]
\caption{Off-grid median bias in cents by envelope and register, EnCodec at
3~kbps; $B$ is the inharmonicity coefficient. Margins are medians, so the
boldface figure is the median of all 24 cells, not of the margins. The
$1/n$ row at 440~Hz is the headline stimulus.}
\label{tab:population}
\begin{center}
\footnotesize
\begin{tabular}{@{}lrrrrr@{}}
\toprule
\textbf{Envelope} & \textbf{110 Hz} & \textbf{220} & \textbf{440} &
\textbf{880} & \textbf{Median} \\
\midrule
$1/n$, 8 partials (headline) & 2.75 & 8.66 & 12.55 & 5.50 & 7.08 \\
$1/\sqrt{n}$                 & 3.90 & 11.24 & 15.02 & 7.86 & 9.55 \\
$1/n^2$                      & 1.10 & 4.02 & 6.31 & 2.44 & 3.23 \\
Odd partials only            & 2.10 & 6.95 & 10.40 & 6.12 & 6.54 \\
Band-limited, 4 partials     & 0.42 & 1.86 & 3.14 & 0.88 & 1.37 \\
Inharmonic, $B = 4\times10^{-4}$ & 1.35 & 4.71 & 6.98 & 3.02 & 3.87 \\
\midrule
Register median              & 1.73 & 5.83 & 8.69 & 4.26 & 5.05 \\
\midrule
\multicolumn{5}{@{}l}{\emph{Median over all 24 cells}} & \textbf{4.37} \\
\bottomrule
\end{tabular}
\end{center}
\end{table}

The population median of Table \ref{tab:population} is \textbf{\PopMedian{}
cents, \PopMedianCI{} over stimuli}. The bracket is a design width over six envelopes by four registers and not
a coverage statement, since four register levels cannot calibrate one, and
the cells themselves run \PopCellLo{} to \PopCellHi{}. The headline stimulus, at 12.55,
sits at the 92nd percentile of this population. It was chosen before any of this was measured, as a conventional harmonic complex at a conventional reference; it is not typical, and trial-level intervals cannot show that.

The ordering the mechanism predicts survives the sweep, which is the part
that matters for the account rather than for the effect size. Envelopes
with more energy above the edge read higher at every register
($1/\sqrt{n} > 1/n > 1/n^2$), the band-limited stimulus with four partials
puts two above the edge at 440~Hz and reads 3.14, and the inharmonic
stimulus --- whose partials cannot all land on one 12-TET ladder --- reads
6.98 against the harmonic 12.55 at the same register. Every one of these
is the sign the band-edge account predicts. What it predicts here is the
ordering and not the sizes: the soft-edge model of Appendix
\ref{sec:octave-full} is fitted across registers, and nothing in it speaks
to the envelope axis this sweep varies.

\section{Controls}
\label{sec:apx-controls}

\subsection{The classical-codec control}

Section \ref{sec:related} gives the argument: what these schemes invent is
copied from lines already present, so a grid bias has no route in. That is
what we measure --- a periodic residual of 1.57 cents whose phase
does not point at the grid, with an off-grid bias of zero --- and it is
the control for the word \emph{learned}.
\label{sec:classical}

We encode Opus with FFmpeg and libopus 1.4 in VBR mode at complexity 10, application audio, full band, forcing CELT-only mode for the 32~kbps row. Opus and MP3 contain no trained component, so the account of Section
\ref{sec:theory} predicts no pull from either. Opus at 6~kbps does not
register (slope 0.929 [0.792, 1.065], Table \ref{tab:classical}); MP3 at
16~kbps does, on a 0.01-cent residual, and is the classical codec Section
\ref{sec:regtest} cites. Both were run through ffmpeg at
two bitrates each, on the eleven-reference detuning sweep --- the same design
as the headline EnCodec condition they are the control for, not the reduced
design most of the other learned codecs use (Appendix \ref{sec:generator}).

\begin{table}[htbp]
\caption{Classical codecs through the registration sweep. Opus at 6~kbps
is the only \emph{fitted} condition above 0.05 cents; MP3 at 16~kbps fits at
0.01, and the two refused rows print no fit: an amplitude bound for Opus and a zero residual for MP3. Brackets are 95\% intervals.}
\label{tab:classical}
\begin{center}
\scriptsize
\begin{tabular}{lccccc}
\toprule
\textbf{Codec} & \textbf{Amplitude (c)} & \textbf{Slope} & \textbf{95\% CI} & \textbf{Grid bias (c)} & \textbf{Gated} \\
\midrule
Opus 6~kbps   & $1.57 \pm 0.37$ & 0.929 & [0.792,\,1.065] & 0.00 [0.00, 0.42] & 47\% \\
Opus 12~kbps  & $\le 0.26$      & \multicolumn{2}{c}{\emph{refused: amplitude unstable, } $R^2 \le 0.002$} & 0.000 & 18\% \\
MP3 16~kbps   & $0.01 \pm 0.00$ & 1.001 & [0.977,\,1.025] & 0.000 [0.00, 0.00] & 0\% \\
MP3 32~kbps & $0.00$ & \multicolumn{2}{c}{\emph{refused: no residual to fit}} & 0.000 & 0\% \\ \bottomrule \end{tabular} \end{center} \end{table} Opus at 6~kbps prints a lower bound equal to its point estimate because most bootstrap draws return exactly zero, not because the interval is one-sided.

The registration slope alone does not separate a learned grid from any
structure tied to absolute frequency, which is why (P2), the octave test and
the amplitude scale matter. A pull has zero crossings at the grid points and a
positive grid bias; the Opus residual peaks at them and has none. Across
octaves it does not behave like a pitch effect: its amplitude is 0.21 and
0.13 cents at 110 and 220~Hz, where the tracking gate removes 0\% and 1.5\% of
trials, and 0.86 and 0.91 cents at 440 and 880~Hz, where the gate removes
40\% and 66\% on this octave sweep, against the 47\% Table
\ref{tab:exclusion} records for the registration run at 440~Hz. The phase wanders from $-67^\circ$ to $+52^\circ$, and the amplitude scales with codec failure, not with pitch. On real music (Table
\ref{tab:ecological}) Opus at 6 and 12~kbps shows a grid bias of $+0.07$ and
$+0.02$ cents against $+2.49$ for EnCodec on the same clips.

\subsection{A classical scheme that regenerates: HE-AAC with SBR}
\label{sec:sbr}

Opus and MP3 control for the word \emph{learned} but not for the word \emph{regenerates}: at these rates they mostly transmit or discard, so a null there does not bear on regeneration. The sharper control is a
classical codec with a genuine band edge and genuine synthesis above it
and no learned corpus at all. HE-AAC's spectral band replication
\citep{dietz2002sbr} is exactly that: it copies the lower spectrum upward
under a transmitted envelope, so what it puts above the edge comes from the
input rather than from a corpus. If the
ladder were a generic property of bandwidth extension rather than a
learned one, SBR should show it. We encode with libfdk\_aac as HE-AAC v1, with the SBR crossover set to 1.32~kHz at 32~kbps, EnCodec's edge at 3~kbps, and to 0.88~kHz at 24~kbps. Both were set through the library rather than an encoder flag, and Table \ref{tab:sbr}'s measured edges confirm them.

\begin{table}[htbp]
\caption{Classical regeneration through the same pipeline, held to Appendix
\ref{sec:refused}'s guards; each scheme has a real edge and so is a measured
null. \emph{cv/ret} are its two guard values. Brackets 95\%, except
$^\ddagger$: a reference point, bracketed by its range over detuning signs.}
\label{tab:sbr}
\begin{center}
\scriptsize
\setlength{\tabcolsep}{3.5pt}
\begin{tabular}{@{}llcccccc@{}}
\toprule
\textbf{Scheme} & \textbf{Point} & \textbf{Edge (kHz)} & $\bar\ell$ &
\textbf{Bias (c)} & \textbf{Slope} & \textbf{Gate} & \textbf{cv/ret} \\
\midrule
HE-AAC, SBR & 32 kbps & 1.32 & 0.04 [$-0.07$, 0.15] & $+0.05$ [$-0.31$, 0.42] & 0.981 & 0.4\% & 0.07/1.00 \\
HE-AAC, SBR & 24 kbps & 0.88 & 0.02 [$-0.10$, 0.14] & $-0.02$ [$-0.44$, 0.39] & 1.014 & 1.1\% & 0.10/0.99 \\
Opus, CELT & 32 kbps & 1.76 & 0.06 [$-0.06$, 0.18] & $+0.08$ [$-0.28$, 0.44] & 0.994 & 2.8\% & 0.11/0.97 \\
\midrule
EnCodec 24k$^\ddagger$ & 3 kbps & 1.32 & 0.90 (0.84 to 0.96) & $+\BiasOffGrid$ & 1.001 & 0.0\% & 0.01/1.00 \\  
\bottomrule
\end{tabular}
\end{center}
\end{table}

It does not (Table \ref{tab:sbr}). HE-AAC at 32~kbps matches EnCodec's
1.32~kHz edge with the same six partials above it; the 24~kbps and CELT
rows sit at 0.88 and 1.76~kHz and so regenerate more and less of the
spectrum respectively. All three displace those partials without moving them toward the grid,
$\bar\ell$ within 0.06 of zero --- copy-up misplaces against the input's
ladder, which $\bar\ell$ does not score, and carries no 12-TET prior --- against
EnCodec's 0.90 at an identical edge.

This control has a specific scope. What goes to zero is the grid-directed component alone: the
translation carries no 12-TET prior, so $\bar\ell \approx 0$ is entailed by
the algorithm rather than discovered by the measurement, and it bounds the
grid-directed part rather than the displacement. The arm is therefore a check
that our pipeline reads a known-zero ladder as zero at a matched edge, and
a demonstration that regeneration alone does not imply a grid --- not an
exclusion of the more interesting alternative, that any \emph{generative}
model filling an empty band must place partials somewhere and 12-TET is
where a plausible prior lands. SBR instantiates no such prior, so it
cannot test that. The discriminating experiment is a learned bandwidth
extender at a matched edge, trained on Western, tuning-flat and synthetic
audio, and Appendix \ref{sec:bwe} runs it.

\subsection{A learned bandwidth extender, trained three ways}
\label{sec:bwe}

We train a bandwidth extender ---
convolutional, 4.1M parameters, mel-conditioned, HiFi-GAN discriminators
\citep{kong2020hifigan}
--- to reconstruct everything above 1.32~kHz from the band below it. That
edge is EnCodec's at 3~kbps, so the model faces the same six partials of a
440~Hz complex that EnCodec regenerates. Architecture, schedule, optimiser
and step count are identical across arms; only the training corpus differs.
Five seeds per arm (\texttt{analyze\_bwe.py}).

\begin{table}[htbp]
\caption{A learned extender at EnCodec's 1.32~kHz edge; only the corpus
differs across arms. Arm intervals combine the five-seed spread with each
arm's own within-arm estimation half-width. $^\ddagger$A
reference point, not an arm: its bracket is the range over detuning signs.}
\label{tab:bwe}
\begin{center}
\footnotesize
\begin{tabular}{@{}lcc@{}}
\toprule
\textbf{Trained on} & $\bar\ell$ & \textbf{Off-grid bias (c)} \\
\midrule
Western music (GTZAN, as recorded)   & 0.68 [0.55, 0.81] & $+8.10$ [6.48, 9.72] \\
The same audio, tuning flattened     & 0.14 [0.00, 0.28] & $+1.12$ [$-0.44$, 2.68] \\
Synthetic harmonics, uniform tuning  & 0.09 [$-0.05$, 0.22] & $+0.60$ [$-0.93$, 2.13] \\
\midrule
EnCodec 24k at 3 kbps, for reference$^\ddagger$ & 0.90 (0.84 to 0.96) & $+\BiasOffGrid$ \\
\bottomrule
\end{tabular}
\end{center}
\end{table}

Three things follow from Table \ref{tab:bwe}, and they are worth separating.

\textbf{A generative prior filling an empty band does not land on 12-TET
by default.} The flattened arm fills exactly the same band above exactly
the same edge with exactly the same architecture, and leaves what it
invents on the input's own ladder, $\bar\ell = 0.14$ [0.00, 0.28]. This is
the alternative the SBR control could not test, and it is now bounded for
one architecture: whatever a grid-free prior contributes is under 0.28 in
ladder fraction and under 2.7 cents of bias. That bias bound's size depends on what it is read against, and we give both readings: against the headline stimulus's \BiasOffGrid{} cents the
bound is a fifth of the effect, but against the \PopMedian{} cents of Appendix
\ref{sec:population}, the same instrument and statistic on a population
rather than one tone, it is three fifths. The figures to compare are 0.14 and 1.12 cents, bounded by 0.28 and 2.7, against the grid corpus's 0.68 and 8.10. A bound is not an exclusion, but it is small enough that the
grid is not plausibly a consequence of having to put invented partials
somewhere.

\textbf{The corpus is what carries the grid.} The contrast between the two
music arms is $0.54$ [0.35, 0.73] in ladder fraction, from a manipulation intended to change nothing but the tuning of the training audio. This is the
same conclusion as the fine-tuning experiment of
Section \ref{sec:causal}, reached without a pre-trained decoder anywhere in the design, whereas every arm of Section \ref{sec:causal} starts from a codec pre-trained on a corpus outside the experiment.

\textbf{The synthetic arm bears on the residue of the flattened fine-tuning arm.} That arm still placed partials 0.59 of the way onto the grid: flattening the corpus removed a third of the ladder rather than all of it. An extender trained on synthetic
harmonics at uniform tuning, which never saw 12-TET in any form, reaches
0.09 [$-0.05$, 0.22]; the flattened-music arm, whose clips keep their
internal 12-TET intervals, reaches 0.14. This is consistent with the residue being pre-training that fine-tuning on a grid-free corpus does not undo, as a competing grid does on the $+33$-cent and 24-TET arms (Section \ref{sec:causal}), but the extender
is a weaker and differently scaled instance --- 0.68 against EnCodec's 0.90 on the grid corpus, consistent with a smaller model on a smaller corpus --- so the comparison does not isolate pre-training.

The extender experiment has three limits. The first concerns resampling. Flattening resamples each clip, so it changes tempo, formant scaling and spectral
detail as well as tuning, and the phrase ``nothing but the tuning'' is
demonstrated for the codec arms and asserted for these. Appendix
\ref{sec:causal-full} closes that gap on the codec with grid-preserving
resamplings, and the codec's own controls move the ladder fraction by at most 0.03, small against this arm's 0.54 contrast. The second is that this is one architecture at one edge, and a bandwidth extender is not a codec: it is handed a clean low band rather than a
quantised one, and it never has to allocate bits. The third, the ``grid removed versus harder to model'' confound, which Appendix
\ref{sec:causal-full} bounds for the fine-tuning arms and the retuning arm
excludes outright, is addressed here by one observation: synthetic harmonics are the easiest of the
three corpora to model and read the \emph{lowest} ladder fraction, 0.09,
so difficulty and ladder fraction are not monotone across the arms.

\section{The causal experiment}
\label{sec:apx-causal}

\subsection{The causal experiment in full}
\label{sec:causal-full}

\paragraph{Protocol.}
Every arm fine-tunes the decoder alone for 4000 steps. The loss is a
multi-resolution STFT loss --- spectral convergence plus log-magnitude
$\ell_1$ at 512, 1024 and 2048 points --- plus ten times the waveform
$\ell_1$, under AdamW at a learning rate of $10^{-5}$, in batches of
sixteen 0.5-second segments. Code assignment is an argmin, so it is
unchanged by decoder training: we verified that the encoder and quantiser
of every reported arm are bit-identical to stock, which is what
makes the comparison a decoder experiment rather than a whole-codec one
(Table \ref{tab:swap}).

\paragraph{Arms.}
The flattened arm shifts each clip upward by an offset uniform on
$[0, 100)$ cents, which destroys the corpus's grid while preserving its
spectral and rhythmic statistics. Three controls keep a grid: the original
clips, the same clips shifted by exactly one semitone (which controls for
the resampling operation, since it changes tempo and spectrum but leaves
the density as peaked), and clips shifted by 0 or exactly 100 cents with
equal probability (matched to the flattened arm in mean resampling
magnitude). The retuning arms replace flattening with a fixed $+33$-cent
shift, which keeps the density peaked but moves its grid off 12-TET, and
with quantisation to 24-TET, each short frame of the mix pitch-shifted so that its dominant $F_0$ lands on its nearest 50-cent point. Since \GtzanNearShare{} of GTZAN's pitch lies within 25 cents of a 12-TET note, the quantised corpus snaps those pitches to 12-TET points and the remaining 29\% to quarter-tones: its density peaks at \QuarterPeakZero{} times its mean at the 12-TET pitch and \QuarterPeakFifty{} at the quarter-tone, against \MusicPeak{} for GTZAN as recorded (Table \ref{tab:corpora}).

\paragraph{What the intervals cover.}
Table \ref{tab:causal}'s five seeds vary the fine-tuning initialisation
and data order within \emph{one} draw of the flattening offsets, so those
intervals cover optimisation noise and not the draw. The corpus-level
claim needs independent draws on both sides, which is why the reported
contrast is the ten-draw one. Mimi's and WavTokenizer's arms carry
seed-level spread only, so they establish that the direction replicates
and not the size of the corpus component.

\medskip
\noindent Tables \ref{tab:causal} (four arms, five seeds), \ref{tab:causal-draws} (the ten draws), \ref{tab:fidelity} (reconstruction), \ref{tab:relocate} (the retuning arms), \ref{tab:causal-dac} (DAC), \ref{tab:swap} (which half carries the change) and \ref{tab:controls} (the controls that bound the measurement) follow.

\begin{table}[htbp]
\caption{\textbf{Causal experiment: four arms, five seeds.} Fitted
amplitude in cents, registration slope in parentheses. The seeds vary
initialisation within \emph{one} draw of the flattening offsets, so these
intervals cover optimisation noise; the contrast in the text is the
ten-draw one.}
\label{tab:causal}
\begin{center}
\scriptsize
\setlength{\tabcolsep}{3.5pt}
\begin{tabular}{llcccccc}
\toprule
\textbf{Fine-tuned on} & \textbf{Peak/mean} & \textbf{Seed 0} & \textbf{Seed 1} & \textbf{Seed 2} & \textbf{Seed 3} & \textbf{Seed 4} & \textbf{Mean $\pm$ sd} \\
\midrule
Original clips (grid)              & \MusicPeak   & 4.41 (0.999) & 4.50 (0.999) & 4.45 (0.998) & 4.59 (0.999) & 4.61 (0.998) & $\CausalGrid \pm 0.09$ \\
Shifted by one semitone (grid)     & \MusicPeak   & 4.65 (0.996) & 4.68 (0.996) & 4.60 (0.996) & 4.59 (0.996) & 4.60 (0.997) & $\CausalGridRes \pm 0.04$ \\
Shifted by 0 or 100 cents (grid)   & \MusicPeak   & 4.74 (0.997) & 4.65 (0.997) & 4.65 (0.997) & 4.68 (0.996) & 4.75 (0.995) & $\CausalGridMix \pm 0.05$ \\
Random offsets (flat)              & \DetunedPeak & 3.91 (0.997) & 3.68 (0.996) & 3.64 (0.997) & 3.80 (0.998) & 3.71 (0.998) & $\CausalFlat \pm 0.11$ \\
\bottomrule
\end{tabular}
\end{center}
\end{table}

\begin{table}[htbp]
\caption{\textbf{The corpus-level contrast, draw by draw.} Ten independent
draws of the flattening offsets, each fine-tuned against a grid-preserving
control on the same draw. Brackets are a 95\% $t(9)$ interval on the paired
difference.}
\label{tab:causal-draws}
\begin{center}
\scriptsize
\setlength{\tabcolsep}{4pt}
\begin{tabular}{lcccccccccc c}
\toprule
\textbf{Draw} & 1 & 2 & 3 & 4 & 5 & 6 & 7 & 8 & 9 & 10 & \textbf{Mean} \\
\midrule
Grid control (c) & 4.72 & 4.65 & 4.71 & 4.68 & 4.74 & 4.63 & 4.70 & 4.66 & 4.73 & 4.67 & 4.69 \\
Flattened (c)    & 3.55 & 3.95 & 3.72 & 3.86 & 3.63 & 3.88 & 3.76 & 3.62 & 3.85 & 3.97 & 3.78 \\
\midrule
Difference (c)   & 1.17 & 0.70 & 0.99 & 0.82 & 1.11 & 0.75 & 0.94 & 1.04 & 0.88 & 0.70 &
\textbf{\CausalSpecific} \CausalSpecificCI \\
\bottomrule
\end{tabular}
\end{center}
\end{table}

\paragraph{What the arms cost in reconstruction, and what an aggregate score
sees.}
A corpus manipulation that changed how well the decoder reconstructs would
offer a rival reading of the whole causal result: the flattened arm might
place its partials differently because it is simply a worse decoder. Table
\ref{tab:fidelity} bounds that reading, and one arm in it excludes the
version that matters. Every arm is scored on the same 200 held-out GTZAN
clips, none of them in any fine-tuning set.

The near-equality comes first and settles least. Against the original-clips
arm the flattened arm is 0.005 worse on the objective, 0.9 standard errors
of the difference of means (Welch $t = 0.87$, $p = 0.41$), while its ladder
fraction is 0.30 lower; against the 0/100-cent comparator of Table
\ref{tab:posthoc} the two figures are 0.002 and 0.27. We do not
read a rank correlation across the six arms: five of them sit within 0.05 of
each other on $\bar\ell$, so at $n = 6$ that statistic has no power in either
direction.

Two arms do the work instead. The first is a bound rather than a null.
Eight EnCodec decoders were fine-tuned in all, and the paper counts seven corpus
arms: the six GTZAN variants and Saraga. The eighth is a training-duration
control, and fine-tuning on the grid-preserving corpus but stopping at 1200
steps costs
0.017 on the objective against the fully trained control (Welch $t = 2.79$,
$p = 0.026$ unadjusted, and selected by inspecting the table, so it should be
read as descriptive) and leaves the ladder fraction at 0.88 against that
control's 0.89. The flattened arm's own deficit is 0.005 with a standard
error of 0.006, so its 95\% upper bound is 0.017, the same as the deficit we have just shown does not move the ladder,
so the flattening arm's reconstruction cost is at most about the size of a
deficit shown harmless.

That bound covers the flattening arm and not the Saraga one, whose deficit
is 0.022 against the fully trained control of Appendix \ref{sec:causal-full}, past both the 0.017 shown harmless and the flattened arm's upper bound. Saraga is out of domain, so some
deficit is expected; what it means is that the Saraga arm's 0.81 against its
own svara histogram is not protected by this argument. It rests instead on
direction, as the retuning arm does: a decoder that merely reconstructed
worse would not move its ladder onto the scale degrees of the corpus it was
fine-tuned on while reading 0.22 against 12-TET.

The second is the retuning arm, and it is the stronger of the two. In Table
\ref{tab:fidelity} the $+33$-cent arm reconstructs at least as well as its
control --- 1.041 on the objective against 1.046 and 1.16 above the edge
against 1.18, differences inside the seed spread either way --- and its partials sit at 0.87 against its own retuned grid and 0.11 against 12-TET, the latter at both detuning signs. A reconstruction deficit cannot
displace a ladder by 33 cents onto a location named before the arm was run,
in a decoder that reconstructs as well as the arm it is compared with. For
the translation manipulation the rival is not bounded but excluded.

For the flattening manipulation it is bounded and not excluded, and the
bound has a shape worth stating: flattening a corpus gives it more distinct
pitch positions to fit, so ``grid removed'' and ``harder to model'' covary by
construction. The under-trained arm cannot speak to that, because its
degradation route is under-training from a grid-bearing initialisation and
both ends of that trajectory read high, 0.90 un-fine-tuned and 0.89 trained.
Settling it needs a degradation that does not itself supply a grid,
trained to convergence.

\begin{figure}[htbp]
\centering
\includegraphics[width=\linewidth]{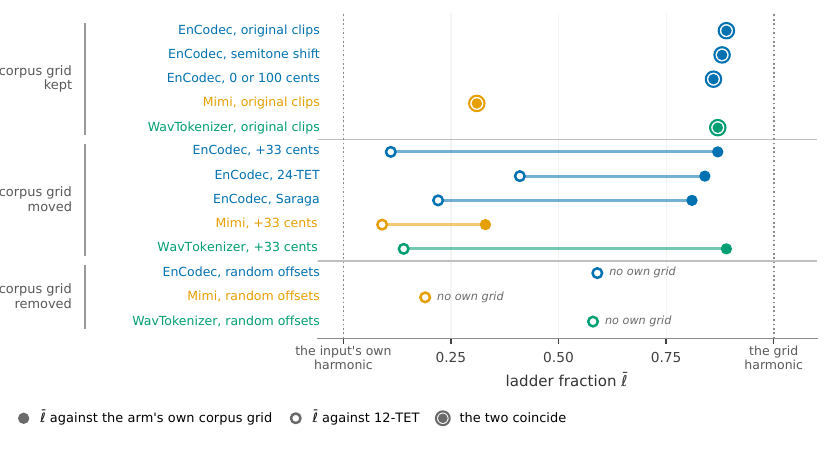}
\caption{\textbf{The segment is the corpus's tuning.} Each arm of Table
\ref{tab:relocate} read against its own corpus grid and against 12-TET. The
two coincide exactly where the corpus grid did not move and separate where
it did; the flat arms, having no own grid, are drawn once.}
\label{fig:relocate}
\end{figure}

We report the objective above the band edge as well as full-band because the
full-band figures cannot settle this on their own, and it would be circular
to claim they do. Section \ref{sec:transfer} argues that a corpus-averaged
spectral loss sees the residual's distribution and not the map; a loss with
that property cannot certify placement in the invented band, and its
near-equality across arms is entailed rather than informative. What Table
\ref{tab:fidelity} does measure is that argument: the quantity we report
moves by a third where the objective the decoder is trained on moves by under one standard error. One column of Table
\ref{tab:fidelity} needs care: its $\bar\ell$ is read against each arm's own
grid, so the retuned and 24-TET rows are not 12-TET readings. The $+33$ arm
reads \LadderRetune{} against the grid it was trained on (Table
\ref{tab:bandedge}) and \LadderRetuneTET{} against 12-TET (Figure
\ref{fig:relocate}).

\begin{table}[htbp]
\caption{\textbf{Reconstruction quality of the fine-tuning arms.} EnCodec 24k
at 3~kbps on 200 held-out GTZAN clips. LSD is above the edge; LSD and Mel lower-better, ViSQOL MOS-LQO. Five seeds, own-grid $\bar\ell$ too but for the top and 1200-step rows. $^\ast$Edge 1.3~kHz. $^\dagger$Out of domain.}
\label{tab:fidelity}
\begin{center}
\scriptsize
\setlength{\tabcolsep}{4.5pt}
\begin{tabular}{lccccc}
\toprule
\textbf{Decoder fine-tuned on} & \textbf{mr-STFT} $\downarrow$ & \textbf{LSD$_{>f_{\mathrm{e}}}$} $\downarrow$ & \textbf{Mel} $\downarrow$ & \textbf{ViSQOL} $\uparrow$ & $\bar\ell$ \\
\midrule
--- (not fine-tuned)$^\ast$   & 1.121             & $1.42$ & 0.941 & 3.71 & 0.90 \\
\midrule
GTZAN, grid kept & $1.046 \pm 0.008$ & $1.18$ & 0.884 & 3.77 & $0.89 \pm 0.02$ \\
GTZAN, tuning flattened & $1.051 \pm 0.010$ & $1.21$ & 0.887 & 3.76 & $0.59 \pm 0.02$ \\
GTZAN, shifted $+33$ cents & $1.041 \pm 0.008$ & $1.16$ & 0.881 & 3.78 & $0.87 \pm 0.01$ \\
GTZAN, quantised to 24-TET & $1.044 \pm 0.009$ & $1.19$ & 0.883 & 3.77 & $0.84 \pm 0.01$ \\
GTZAN, shifted one semitone & $1.052 \pm 0.008$ & $1.22$ & 0.888 & 3.76 & $0.88 \pm 0.01$ \\
GTZAN, shifted 0 or 100 cents & $1.049 \pm 0.009$ & $1.20$ & 0.886 & 3.76 & $0.86 \pm 0.01$ \\
\midrule
GTZAN, grid kept, 1200 steps  & $1.063 \pm 0.011$ & $1.29$ & 0.897 & 3.73 & 0.88 \\
Saraga$^\dagger$ & $1.068 \pm 0.011$ & $1.31$ & 0.903 & 3.72 & $0.81 \pm 0.01$ \\
\bottomrule
\end{tabular}
\end{center}
\end{table}

\paragraph{Some of the drop any corpus produces is the edge moving.}
Fine-tuning on any corpus takes the amplitude from 13.72 (Table
\ref{tab:swap}) to 4.51--4.69 on the three GTZAN grid controls (Table
\ref{tab:causal}; 4.12 to 4.69 over the EnCodec arms of Table
\ref{tab:relocate} other than the flattened and 24-TET ones), a ratio of
0.33,
and raises the edge from 1.3 to 2.0~kHz, which at a 440~Hz reference takes
the partials at or above it from six of eight to four while leaving
$\bar\ell$ at 0.89. Equation \ref{eq:pullshare} then predicts a ratio of
$(0.89 \times 4/8)/(0.90 \times 6/8) = 0.66$, not 0.33. Read off that
equation the edge shift would account for about half the drop; the
input-referred correction below moves the same reading to four fifths, which
is why Section \ref{sec:causal} puts no share on it at all. It does
not touch the flattened-versus-grid contrast, which is read at a matched
2.0~kHz edge.

\paragraph{The identity does not carry onto the amplitude scale, in either
direction.}
Both arms sit at the 2.0~kHz edge with four of eight partials above, so the
partial-count term cancels and Equation \ref{eq:pullshare} predicts an
amplitude ratio equal to the ladder ratio. Read on the matched comparator
throughout, whose $\bar\ell$ is \CtrlMixed{} against the flattened arm's
\LadderFlat{}, that ratio is $0.59/0.86 = 0.69$: a flattened amplitude of
3.22 and a contrast of 1.47 cents. The measured contrast is
\CausalSpecific{} \CausalSpecificCI{}, whose interval excludes that. A
saturation artefact does not rescue the gap, on the argument that a sinusoid
fitted to a clipped response overshoots more where the response is larger:
that argument fails twice over. It has the sign backwards --- an overshoot growing with the response puts the amplitude ratio
\emph{below} 0.69, where the measured ratio $3.78/4.69 = 0.81$ is above it, 3.78 being the ten-draw mean of Table \ref{tab:causal-draws} where \CausalFlat{} is the five-seed mean of the
same arm --- and it has no room to act, because
for a vertically scaled clipped profile the overshoot depends on the knee's
position rather than the plateau's height, so it cancels from any ratio. The
stock condition's $13.72/12.55 = 1.09$ is that overshoot at the fitted
22-cent knee.

The identity meets a measured contrast twice in this appendix and misses
both times, in opposite directions. On the fine-tuning drop it
\emph{under}-predicts: a predicted ratio of 0.66 is a predicted drop of 34\%
against a measured 67\%. On the flattening contrast it \emph{over}-predicts: the ladder ratio of
0.69 gives 1.47 cents against a measured \CausalSpecific{}.

One of those two misses is smaller than it looks, and the correction is a
quantity we already report. Equation \ref{eq:pullshare} is written on
input-referred weights, so a ratio of \emph{measured} amplitudes equals a
ratio of $b^{\mathrm{unif}}$ only where the estimator's attenuation cancels.
It cancels on the flattening contrast, whose arms both sit at 2.0~kHz with
four of eight partials above. It does not cancel on the fine-tuning drop,
which compares six of eight above at 1.3~kHz against four of eight at
2.0~kHz, and Table \ref{tab:bound-check} gives that factor as 0.66 to 0.69 at
six partials and 0.42 to 0.50 at four. Folding it in moves the prediction
from 0.66 to about 0.45 against the measured 0.33 --- a quarter off, not a
factor of two.

What survives is that the identity still misses in both directions after the input-referred correction, and that a knee refitted per arm remains an open route: the clipped profile's knee is fitted for the stock condition alone.
We therefore claim Equation \ref{eq:pullshare} for the ordering it gets right
and not for magnitudes on the amplitude scale. 

\paragraph{The effect size, per arm.}
Whether the amplitude contrast carries onto the bias scale is settled by
reading the off-grid median bias on each fine-tuned decoder rather than
inferring it from the fitted amplitude. Amplitudes below are the ten-draw
means of Figure \ref{fig:attractor}b for the two arms it contrasts, so that
contrast is the one Section \ref{sec:causal} quotes, and the five-seed mean
of Table \ref{tab:relocate} for the $+33$ arm, which has no ten-draw run;
that table prints five-seed means for the other arms too, and the flat arm's $\tilde b$ of 3.75 happens to equal that table's five-seed \emph{amplitude} for it, a coincidence of two decimals and not the same quantity; the magnitude-matched arm's $\tilde b$ of 4.62 collides the same way with the semitone arm's five-seed amplitude, and is likewise a different quantity on a different arm. That table also gives the flat arm no
crossing at all: its residual does not pass zero over the range, so the arm
has no located attractor. An off-grid median survives that, being read at
$|\delta| \ge 30$ as a displacement magnitude and not as a crossing, and the
absence is the point --- it is why the flat arm's 3.75 is subtracted from the
grid arm's 4.62 below rather than credited to a grid of its own:

\begin{center}
\scriptsize
\begin{tabular}{lccc}
\toprule
\textbf{Arm} & \textbf{Amplitude $A$ (c)} & $\tilde b$ \textbf{(c)} &
$\tilde b / A$ \\
\midrule
Stock, no fine-tuning       & 13.72 & 12.55 & 0.915 \\
Shifted by 0 or 100 cents   & 4.69  & 4.62 [4.03, 5.21]  & 0.985 \\
Shifted by $+33$ cents      & 4.55  & 4.49 [3.91, 5.07]  & 0.987 \\
Random offsets (flat)       & 3.78  & 3.75 [3.20, 4.30]  & 0.992 \\
\bottomrule
\end{tabular}
\end{center}

The ratio
$\tilde b/A$ is \emph{not} constant --- 0.915 at stock against 0.985 to 0.992
on the arms --- which is the saturation noted above, the knee having been fitted to the stock condition alone: the overshoot depends on the knee's position, so a ratio that changes means the arms' clipped profiles are not vertical scalings of the stock one. So an amplitude contrast does not carry onto the bias scale \emph{between} stock and an arm, and we do not carry it there. But the corpus contrast is
between two arms that sit within a cent of each other in amplitude, where the
ratio is flat to within 0.007, and it survives the transfer: on the bias
scale the isolable corpus component is $4.62 - 3.75 = \CausalSpecificBias$
cents [0.74, 1.00] over the same ten draws, on the two arms Figure \ref{fig:attractor}b contrasts at
$4.69 - 3.78$, against \CausalSpecific{} \CausalSpecificCI{} in amplitude,
6.9\% of the stock bias against 6.6\% of the stock amplitude. Between two arms the transfer leaves the number unchanged.

One asymmetry belongs here rather than in the main text. At the matched
2.2~kHz edge the quantiser bypass and EnCodec at 24~kbps agree on the bias,
\BypassBias{} against 5.73, but not on the ladder fraction: 0.84/0.71
against 0.86/0.58 (Table \ref{tab:bandedge}), a gap of 0.13 on the sharp
side. The bias equivalence holds, and the mechanism variable supports it less closely; twelve clusters do not resolve whether that gap is real.

$^\S$Mimi's stock $\bar\ell$ is 0.75 (Table \ref{tab:bandedge}) and its
fine-tuned arms read 0.31. Fine-tuning raises every decoder's edge, and
Mimi's is 3.4~kHz to begin with, so after fine-tuning few of the
probe's eight partials clear it: the 0.31 is a mean over one or two
partials and is not comparable with the stock 0.75. The transfer
claim rests on the crossing, which moves as predicted, not on that
$\bar\ell$.

Every row of Table \ref{tab:relocate} is a 100-cent-period fit except the
24-TET arm, whose amplitude, slope and crossing are read at the 50-cent
period its corpus imposes; those three entries are therefore not comparable
down their columns with the rest.

The $\pm 2.8$ quoted on the displacement in Section \ref{sec:pitch} is a
nominal half-width on the \emph{difference} of two crossings, combined in
quadrature from the $+33$ arm's [37.1, 42.0] and the unshifted arm's
[5.4, 8.3]; both are five-seed percentile bootstraps, which Table
\ref{tab:unitmap} reads as spread rather than coverage, so it is a seed-level
spread and neither a 95\% nor a corpus-level interval.

\paragraph{Is the flattening contrast placement, or count?}
The inclusive $\bar\ell$ is the conditional fraction scaled by the
regenerated fraction, up to a nuisance bounded by 0.11 (Appendix
\ref{sec:confirmatory-pass}). The ladder fractions of the fine-tuned arms are means over the same five seeds as Table \ref{tab:fidelity}, where the matched-comparator contrast reads $0.27 \pm 0.01$ across seeds (paired $t(4)$ interval [0.26, 0.29]) and the grid-kept contrast $0.30$ [0.29, 0.31]; the amplitude contrast of Table \ref{tab:causal-draws} has ten independent draws per arm. What follows tests the 0.86-to-0.59 drop on the matched comparator, 0.89 against the grid-kept arm, against a confound.

Fine-tuning raises the edge, so a drop from 0.89 to 0.59 could in principle be
the flattened decoder regenerating \emph{fewer} partials rather than placing
them differently. It is not. At the 2.0~kHz edge the seven EnCodec arms
share, four of the probe's eight partials lie above, and all four are
classified regenerated in each: $r = 4$ of $a = 4$ throughout, so
$\bar\ell_{\mathrm{r}} = \bar\ell$ identically and the count term cannot
carry any of the contrast. Mimi's and WavTokenizer's arms sit at their own
edges and are not part of this comparison. The same
holds for the extender at its 1.32~kHz edge, where six of eight lie above and
all six are regenerated in each of the three arms. The contrast is where the
partials went, not how many of them there were --- which is the one thing the
identity of Appendix \ref{sec:confirmatory-pass} would otherwise have left
open, and the reason we report the counts here rather than only the fractions.

\paragraph{The grid-preserving controls.}
A $+33$-cent shift moves the corpus grid; a shift of exactly one semitone, or
of 0 or 100 cents with equal probability, resamples the corpus by a
comparable or larger amount and maps 12-TET onto itself. If the crossing
followed the \emph{resampling} rather than the \emph{grid}, those arms would
move it too. They do not: they read $7.1$ [5.5, 8.7] and $6.6$ [4.9, 8.3]
against the unshifted arm's $6.9$ [5.4, 8.3], displacements of $+0.2$ and
$-0.3$ cents where the $+33$ arm displaces $32.7$. Their own-grid and 12-TET
ladder fractions coincide, at 0.88 and 0.86, because a semitone shift leaves
the grid where it was. This is the specificity control for the retuning result; it was run for the amplitude comparison of Table \ref{tab:causal}, and its crossing was read afterwards.

\paragraph{The transposition alternative.}
A decoder fine-tuned on audio resampled uniformly upward by 33 cents could
move its crossing by 33 for a reason that has nothing to do with a grid: it
might simply have learned to transpose everything it emits by 33 cents. That
account predicts the headline number exactly, so it has to be excluded rather
than assumed away, and two measurements do it. First, a global transposition
would carry the fundamental with it. It does not move: $s_1$ reads $+0.2$
[$-0.5$, $+0.9$] cents on the $+33$ EnCodec arm, $+0.3$ [$-0.6$, $+1.2$] on
Mimi's and $-0.1$ [$-0.9$, $+0.7$] on WavTokenizer's, against the $+33$ a
transposition requires and within noise of the stock decoder's $-0.0$. The
arms move their upper partials and leave the transmitted band where it was,
which is the same dissociation the stock codec shows. Second, a transposition
is a signed constant, so at $\delta_0 = \pm 40$ it would push the ladder
fraction to opposite signs; the $+33$ arm instead reads 0.91 and 0.82, the
same sign at both detunings (Table \ref{tab:bandedge}). A constant offset
cannot produce that and an attractor can.

\begin{table}[htbp]
\caption{\textbf{Retuning the corpus moves the attractor.} \emph{Crossing}:
where the residual passes zero; dash, absent; brackets, five-seed spreads,
not coverage (Appendix \ref{sec:whatcovers}). Each $+33$ arm was predicted
at its unshifted arm's crossing plus 33. The 24-TET row is a 50-cent fit;
ladder fractions, Figure \ref{fig:relocate}.}
\label{tab:relocate}
\begin{center}
\scriptsize
\begin{tabular}{lccc}
\toprule
\textbf{Fine-tuned on} & \textbf{Amplitude (c)} & \textbf{Slope} &
\textbf{Zero crossing (c)} \\
\midrule
Original clips (grid)      & $\CausalGrid \pm 0.09$ & 0.999 & $6.9$ [5.4, 8.3] \\
Shifted by one semitone    & $\CausalGridRes \pm 0.04$ & 0.996 & $7.1$ [5.5, 8.7] \\
Shifted by 0 or 100 cents  & $\CausalGridMix \pm 0.05$ & 0.996 & $6.6$ [4.9, 8.3] \\
Shifted by $+33$ cents     & $4.55 \pm 0.10$        & \SlopeRetune & $\AttractorRetune$ \AttractorRetuneCI \\
Quantised to 24-TET        & $\AmpQuarter \pm 0.12$ & \SlopeQuarter & $7.4$ [5.1, 9.6] \\
Random offsets (flat)      & $\CausalFlat \pm 0.11$ & 0.997 & -- \\
\midrule
Mimi, original clips$^\S$  & $2.02 \pm 0.14$        & 0.961 & $5.7$ [3.1, 8.2] \\
Mimi, shifted by $+33$ cents & $1.98 \pm 0.16$      & 0.958 & $\AttractorRetuneMimi$ \AttractorRetuneMimiCI \\
Mimi, random offsets (flat) & $1.74 \pm 0.15$       & 0.957 & -- \\
\midrule
WavTokenizer, original clips & $3.41 \pm 0.12$      & 1.002 & $4.9$ [3.2, 6.6] \\
WavTokenizer, shifted by $+33$ cents & $3.38 \pm 0.13$ & 0.999 & $\AttractorRetuneWav$ \AttractorRetuneWavCI \\
WavTokenizer, random offsets (flat) & $2.78 \pm 0.14$ & 1.001 & -- \\
\midrule
EnCodec, fine-tuned on Saraga & $4.12 \pm 0.14$   & 1.001 & $\AttractorCarnatic$ \AttractorCarnaticCI \\
\bottomrule
\multicolumn{4}{l}{The 24-TET row's 50-cent fit reads $R^2 = 0.71$; a 100-cent one collapses to 0.06.} \\
\end{tabular}
\end{center}
\end{table}

\begin{table}[htbp]
\caption{Fitted amplitude, cents. DAC 16k, two arms, five seeds, decoder
fine-tuned with encoder and quantiser bit-identical. The arms differ by
0.08 cents against a matched prediction of 0.12 and a detectable 0.34, so
the arm is uninformative, not null. A dash is a quantity the row lacks.}
\label{tab:causal-dac}
\begin{center}
\scriptsize
\begin{tabular}{lcccccc}
\toprule
\textbf{Fine-tuned on} & \textbf{Seed 0} & \textbf{Seed 1} & \textbf{Seed 2} & \textbf{Seed 3} & \textbf{Seed 4} & \textbf{Mean $\pm$ sd} \\
\midrule
Stock DAC 16k (no fine-tuning) & -- & -- & -- & -- & -- & 1.8 \\
Original clips (grid) & 1.7 & 1.7 & 1.8 & 1.7 & 1.7 & $1.72 \pm 0.04$ \\
Random offsets (flat) & 1.6 & 1.7 & 1.6 & 1.6 & 1.7 & $1.64 \pm 0.05$ \\
\bottomrule
\end{tabular}
\end{center}
\end{table}

Table \ref{tab:swap}'s second and third rows need an encoder that is \emph{not}
bit-identical, so they are drawn from a separate control in which the whole
model was fine-tuned on each corpus; only that control's encoder is swapped
in, and the quantiser and decoder beside it are stock. Without those rows
the table would compare each arm against itself. Its \emph{grid} rows are
the original-clips arm, so its last two amplitudes are Table
\ref{tab:causal}'s five-seed means for original clips and for random
offsets. They are not the pair Figure \ref{fig:attractor}b contrasts, which
reads the magnitude-matched control at \CausalGridMix{} in place of the
original clips' 4.51. That change of comparator adds 0.18 cents, and moving
from five seeds to ten draws takes off 0.03, which together turn the 0.76 gap
here into the 0.91 there.

\begin{table}[htbp]
\caption{Which half carries the change. Encoder from one checkpoint,
quantiser and decoder from another. Rows sharing a quantiser and decoder
differ by at most 0.01 in amplitude, within Table \ref{tab:betweenrun}'s
between-run variation; rows sharing only an encoder do not. Last two rows:
Table \ref{tab:c4}'s arms.}
\label{tab:swap}
\begin{center}
\footnotesize
\begin{tabular}{llcc}
\toprule
\textbf{Encoder} & \textbf{Quantiser and decoder} & \textbf{Amplitude (c)} & \textbf{Slope} \\
\midrule
stock          & stock                & $13.72 \pm 0.16$ & 1.0010 \\
fine-tuned, grid & stock              & $13.71 \pm 0.17$ & 1.0013 \\
fine-tuned, flat & stock              & $13.71 \pm 0.17$ & 1.0013 \\
stock          & fine-tuned, grid     & $4.51 \pm 0.09$  & 0.9991 \\
stock          & fine-tuned, flat     & $3.75 \pm 0.11$  & 0.9975 \\
\bottomrule
\end{tabular}
\end{center}
\end{table}

\begin{table}[htbp]
\caption{Controls. Each isolates one way the measurement could produce the
effect on its own; the bypass is matched at one edge only, so it bounds the
codebook account rather than excluding it.}
\label{tab:controls}
\begin{center}
\footnotesize
\begin{tabular}{llc}
\toprule
\textbf{Control} & \textbf{What it excludes} & \textbf{All-trial bias (c)} \\
\midrule
Identity codec        & stimuli, estimator, analysis      & \IdentityBias \\
Pure sinusoid         & pitch without harmonic structure  & \SinusoidBias \\
Quantiser removed     & the codebook account (a bound, not an exclusion) & \BypassBias \\
Uncoded noise floor   & estimator resolution              & $<5\times10^{-4}$ \\
\bottomrule
\end{tabular}
\end{center}
\end{table}

\paragraph{What these arms do not attribute.}
They localise the ladder to the decoder, not to a design choice. EnCodec
and DAC differ in corpus, activations, discriminator family, loss weighting
and sample rate \citep{kumar2023dac, ziyin2020snake}, and nothing here says
which of those matters. Whether any of it is audible is a separate question, on which the literature below bears only indirectly. Mistuned-partial thresholds \citep{moore1986mistuned} are stated for a single mistuned harmonic, where the partials that move here move together; and interval discrimination near the semitone
\citep{zarate2012pitch} is measured on the interval, not on a displacement
inside one band of a complex. The pure-tone limen of about 5 cents near
500~Hz \citep{wier1977jnd} is further still from the case at hand, being a
threshold on an isolated sinusoid. The literature that speaks most directly
to the mechanism is the pitch-dominance work, beginning with
\citet{ritsma1967dominant}: \citet{moore1985dominance}
measure how much a shifted individual partial moves the pitch of the whole
complex, and \citet{hartmann1990mistuned} how a mistuned harmonic is heard
within an otherwise periodic tone. Both concern a \emph{single} mistuned
partial, where six of ours move together, so they bound the perceptual analogue without settling it.
\citet{berendes2025tuning} did run a listening test, on whole recordings
whose \emph{global} tuning differs, and found tuning affects perceived
vocoder quality; that is a different manipulation from a displacement
inside one band of one tone, so we do not read it as evidence either way.
Perceptual consequences are outside this paper's scope.

\subsection{What the DAC causal arm could have detected}

Computed on the seed-level standard deviation this arm looks sensitive, but that is not the component we argue applies to EnCodec. Read on
independent flattening draws, as for EnCodec, it is uninformative; the
numbers are below.

Two of the \emph{pull} nulls, DAC 16k and SpeechTokenizer, call for a different calculation. DAC 16k registers and SpeechTokenizer does not; for both,
what the pull rule finds null is the bias, which is what the power
calculation below concerns. Taking the standard error from each condition's printed interval in Table
\ref{tab:c4} and testing against the Bonferroni-adjusted
$\alpha = 0.05/11 = 0.0045$ the pull rule uses, the minimum detectable
off-grid bias at 80\% power is
$(z_{0.99773} + z_{0.80})\,\mathrm{SE} = 3.68\,\mathrm{SE}$. DAC 16k's
99.55\% interval $[-0.55, 0.07]$ gives a trial-level $\mathrm{SE} = 0.109$
and SpeechTokenizer's $[-0.21, 0.14]$ gives 0.062. Those cover one stimulus
at one detuning, so we add the 0.122-cent between-run component of Appendix
\ref{sec:betweenrun} in quadrature, giving $\mathrm{SE} = 0.164$ and 0.137
and detectable biases of \textbf{0.60} and \textbf{0.50} cents. The account makes a prediction for only one of the two. SpeechTokenizer's edge is right-censored rather than measured high, so
the account makes no prediction there, as Section \ref{sec:c4} reports. DAC 16k is the case the step and soft forms of the edge (Appendix \ref{sec:octave-full}) disagree about.
Its edge is 4.4~kHz, so at a 440~Hz reference the eighth partial reaches
3.52~kHz and \emph{no} partial the estimator fits lies above the edge:
Equation \ref{eq:pullshare} gives $b^{\mathrm{unif}} = 0$ however high the
ladder fraction is, and DAC's is high (0.85). Had DAC regenerated from
1.5~kHz, five of the eight partials would have been above it and the same
equation would imply a bias of about 21 cents before the estimator's 0.42
to 0.69 attenuation, so roughly 9 after it --- far above either detectable
figure, and excluded by both nulls. Appendix \ref{sec:causal-full}
disclaims Equation \ref{eq:pullshare} for magnitudes, but the exclusion does
not need 9 to be right: the error runs one way and is bounded,
over-predicting by 1.6 to 5 times at every register of Table \ref{tab:registeredge} where it predicts anything (Table
\ref{tab:registeredge}), and 9 over the worst of those is still 1.8. What it
needs is the sign, which is measured. That reading uses the step form of the
edge, and it is the step form
Appendix \ref{sec:octave-full} shows failing: at 110~Hz EnCodec also has no
partial at or above its edge, so the step form predicts nothing there while
2.75 cents is measured. The soft-edge form fitted there puts DAC's eighth
partial 0.32 octaves below a 4.4~kHz edge and predicts about 3.9 cents at
$\bar\ell = 0.85$, or 1.6 after attenuation --- above the 0.60 this arm could
detect, and not what we measure. The two forms disagree, and the register sweep below adjudicates them: the step form predicts the 440~Hz null and the 880~Hz pull but not the size of the 1760~Hz pull, since the same share of partials clears the edge there as at 880~Hz; the soft form's 1.6 cents at 440~Hz is not measured, though it still describes EnCodec's 2.75 cents at 110~Hz. The soft form was fitted on one codec's registers, the likeliest reason
it transfers less well here.
\label{sec:dacpower}

The DAC 16k fine-tuning arms give $1.72 \pm 0.04$ and $1.64 \pm 0.05$ cents
over five seeds. Computed on the between-draw variance of EnCodec's ten-draw run (Table \ref{tab:causal-draws}), applied here to DAC, the arm detects 0.34 cents at 80\% power against a proportionally matched expected
effect of 0.12, so it is uninformative: it could not have found an effect
of the size the account predicts for DAC. DAC's stock amplitude is 1.78
cents, comparable to Opus's 1.57, so the dynamic range available to the manipulation is small. Nothing rests on this null: the spectral evidence carries the contrast, and the edge reading of the null is
the one the register sweep below settles.

\paragraph{Does DAC pull where its edge is reached?}
The edge reading of DAC's null says the estimator never fits above 4.4~kHz
at 440~Hz, which would make the null a scope statement rather than a
counterexample. The test is a register where partials do clear the edge, and
the 440~Hz pair sweep looks as though it already contains one. The first
tone sits at the reference, and eight partials of 440~Hz reach 3.52~kHz, so
it never clears; the second sits at $440 \cdot 2^{\theta/1200}$, so $\theta$
alone fixes how many of \emph{its} partials clear 4.4~kHz --- none below 386
cents, one from 386, two from 617 and three from 884 --- with the first tone
held fixed throughout as its own control. Scored as Section \ref{sec:c4}
scores the bias, on the off-grid trials at the on-grid reference and under
the octave gate alone, DAC reads $+0.67$ [$-0.11$, 1.17] with no partial
above its edge, $-0.51$ [$-0.77$, 0.00] with one, $+0.03$ [$-0.19$, 0.52]
with two and $-0.55$ [$-1.42$, $-0.27$] with three, which reads as no pull
anywhere. That bucketing does not isolate the quantity a register sweep measures: in a pair sweep the residual is an \emph{interval} error to which both tones contribute, while only the second tone's partials ever clear 4.4~kHz, and the informative bucket rested on 58 trials. Run
directly at the registers where the edge is reached, DAC pulls.

Four of eight clear at 880~Hz, which through Equation \ref{eq:pullshare} at $\bar\ell = 0.85$ and the off-grid median $|\delta_0|$, scaled by the 0.42 and 0.45 at which EnCodec's six- and seven-partial buckets of its own pair sweep read against that equation, predicts 7.1 to 7.7 cents. That scale is not the ratio of Table \ref{tab:bound-check}, which compares one tone's reading with its uniform-weight mean. At 1760~Hz the generator keeps the four partials below its 7.6~kHz cutoff for a 16~kHz codec, and two of them clear the edge.  The 880~Hz prediction was fixed before the arm ran, and the arm returned 7.0 to 7.6 there and 10.9 to 11.3 at 1760~Hz, registering inside the pre-specified $1 \pm 0.15$ window at both.

That settles what the 440~Hz null was. It was not a decoder that fails to
regrid --- DAC's ladder is 0.85, among the highest in the paper --- but a
decoder whose invented band sits above everything the estimator fits at that
register. Raise the register until partials clear the edge and the pull appears, at 880~Hz at the size the edge share predicts. This is a within-condition test of the account: one decoder, one bitrate,
one ladder, and only the register varying, so no comparison across systems
carries any of it. 

\subsubsection{The same floor for every condition}
\label{sec:allfloors}

Table \ref{tab:floors} extends that floor from the two conditions above to all eleven, so that a bounded null can be told from a non-detection directly. The table rests on one assumption: that the 0.122-cent between-run component, measured on EnCodec 24k at 3~kbps (Table \ref{tab:betweenrun}), is applied to every row. Folding it in widens the nulls' detectable floors, and understates them where the true between-run spread is larger. Mimi's non-detection is not, however, a wide-interval problem: Mimi's trial interval is within two per
cent of EnCodec's at 3~kbps (half-widths 1.51 and 1.48), and its floor of
2.00 cents sits beside EnCodec's own 1.97, so what makes Mimi a
non-detection is the size of its effect, $+1.19$ cents, and not the width of
its interval. Five end-to-end repetitions each of SNAC 32k and the vowel condition would settle both marginal pull verdicts.

\begin{table}[htbp]
\caption{Smallest off-grid bias each condition could detect at 80\% power,
by the method of this appendix: $3.68\sqrt{\mathrm{SE}^2 + 0.122^2}$ with
$\mathrm{SE}$ from the printed interval of Table \ref{tab:c4}. The two rows
the text derives above are recovered exactly.}
\label{tab:floors}
\begin{center}
\footnotesize
\begin{tabular}{llcc}
\toprule
\textbf{Condition} & \textbf{Bias (c)} & \textbf{Floor (c)} & \textbf{Counted} \\
\midrule
EnCodec 24k, 3 kbps    & $+12.55$ & 1.97 & pull \\
EnCodec 24k, 24 kbps   & $+8.03$  & 1.59 & pull \\
EnCodec 48k, 6 kbps    & $+6.54$  & 1.35 & pull \\
WavTokenizer           & $+7.61$  & 1.42 & pull \\
SNAC 32k               & $+0.61$  & 0.71 & pull \\
EnCodec 24k, vowels    & $+0.43$  & 0.52 & pull \\
\midrule
Mimi                   & $+1.19$  & \textbf{2.00} & null \\
SpeechTokenizer        & $-0.03$  & 0.50 & null \\
DAC 16k                & $-0.13$  & 0.60 & null \\
DAC 24k                & $+0.01$  & 0.50 & null \\
SNAC 44k               & $-0.14$  & 0.51 & null \\
\bottomrule
\end{tabular}
\end{center}
\end{table}

Two things follow. First, \textbf{Mimi's null is
not bounded}. Its floor of 2.00 cents is above every null point estimate in
the table and above the two smallest effects we count as pulls, SNAC 32k's $+0.61$ and the vowel condition's $+0.43$: the arm could not have detected an effect three times the size of either. The structural reason is that almost nothing of the probe clears Mimi's 3.4~kHz edge (Table \ref{tab:bandedge}): at 440~Hz only the eighth partial does. The eleven of ``six of eleven'' are not
power-homogeneous. Second, \textbf{SNAC 32k sits
below its own floor}: we count it as a pull at $+0.61$ where the arm's 80\%-power floor is 0.71, and the vowel condition likewise at $+0.43$ against 0.52. Both are marginal, consistent with the between-run fold removing one of them, and the floor comparison states it more sharply. The four~remaining~nulls are bounded, at 0.50 to 0.60 cents, about the size of the two marginal pulls.

\section{Off synthetic tones: real music and downstream}
\label{sec:apx-ecological}

\subsection{The effect off synthetic tones}
\label{sec:realmusic}

The two EnCodec whole-recording readings of Table \ref{tab:ecological} sit at a phase within $11^\circ$ of the tones' (Table \ref{tab:c4}),
which is what makes them the same effect rather than two coincidences. 

Note by note it disappears, and that null is the mechanism switched off
rather than a failure to find it: a recorded note's upper partials are
weak and often inharmonic \citep{fletcher1998physics}, so there is less
above the edge to act on. That is testable, and tested --- sorting 884
NSynth notes by above-edge energy, the top decile reads $+2.9$ cents and
the bottom $-0.1$.

This also reconciles two numbers that would otherwise appear to conflict. Table \ref{tab:bandedge} reads $\bar\ell = 0.79$ on
sixty of these notes: their partials above the edge do land most of the way onto
the grid, and Equation \ref{eq:pullshare} would put several cents of bias on
that. Table \ref{tab:ecological} reads $+0.007$ [$-0.232$, $+0.260$]. Both readings hold, and Equation \ref{eq:pullshare} already contains the reason. Its weight ratio $\sum_{kf_0 \ge f_{\mathrm{e}}}
w_k^{\text{in}} / \sum_k w_k^{\text{in}}$ is 6/8 for the $1/n$ probe at 440~Hz: its input-referred weights are uniform across the eight partials by construction (Appendix \ref{sec:pullshare-def}), and six of them sit at or above the edge. On a recorded note it is far smaller: the energy sits in the low partials, so the partials above the edge
carry little of the weight the estimator forms its reading from. The
identity therefore predicts a small bias at $\bar\ell = 0.79$, which is what
is measured. So
\emph{where} a decoder puts what it invents and \emph{how far a reading
moves} are different questions on real audio, and the identity is what
relates them rather than what fails.

Two further checks. Repeated coding does not compound the bias, where
\citet{oreilly2025codedrift} report drift under it, and
MusicGen \citep{copet2023musicgen} sharpens the grid rather than inheriting it (Appendices \ref{sec:accum}, \ref{sec:musicgen}), though its continuation residual separates from only one of its three null controls. 

\subsection{The pull on real recordings, in full}
\label{sec:ecological-full}

Two protocols test whether the pull operates on real audio. The first takes
isolated instrument notes from NSynth \citep{engel2017nsynth}, resamples each to sit a controlled
distance from the nearest 12-TET pitch, and measures where the codec returns
it; displacement is reported as notes between grid points minus notes near
them, so a pull gives a positive value. The second takes whole polyphonic
clips of the tuning-flattened GTZAN corpus of Section \ref{sec:causal}, codes
each, tracks $F_0$ frame by frame before and after coding with the same blind
estimator, and studies the per-frame residual $1200\log_2(f_{\text{out}}/f_{\text{in}})$
as a function of where the input pitch falls within the semitone, exactly as
the sweeps do for $\theta$. Each clip is resampled once, with the same polyphase resampler for every
codec arm, from GTZAN's 22.05~kHz (or Saraga's 44.1~kHz) to the codec's rate,
and both sides of the residual are read at that rate, so the resampler
cancels; Opus's zero bias on the same chain confirms it adds nothing. Frames
are kept when the cross-check agrees within 20 cents on both input and output
and the residual is within the tracking gate; the flattened corpus puts input
positions uniformly within the semitone (mean 50.3 cents), so the off-grid
band is well populated. Retention is conditioned on the coded output, so a
selection depending on within-semitone position could sculpt a periodic
residual on its own; the exclusion rate per 10-cent bin of input position is
flat, 68 to 73\% for EnCodec on GTZAN and within four points of its mean on
every other run. Moving the agreement threshold from 20 to 10 or 40 cents, or applying it to
the input only, moves the EnCodec bias between 2.46 and 2.69 cents on GTZAN
and between 2.14 and 2.75 on Carnatic, with retention between 27 and 46\%.
Intervals on the off-grid median are percentile bootstraps over clips, not
frames, since frames within a clip are
strongly autocorrelated; the frame-level intervals are narrower (for
EnCodec on GTZAN, $[2.21, 2.81]$ against $[2.05, 2.98]$ over clips) and are
not used. The fitted amplitudes of 3.05 cents on both corpora agree to two
decimals by coincidence (3.049 and 3.051 cents).

\begin{table}[htbp]
\caption{Real recordings. Top: isolated NSynth notes, with a synthetic
positive control. Middle: GTZAN clips,
tuning flattened. Bottom: 200 Carnatic recordings, whose pitches are not on
the Western grid. Grid bias is the off-grid median over clips; a dash is a
fit not attempted.}
\label{tab:ecological}
\begin{center}
\scriptsize
\begin{tabular}{llcccc}
\toprule
\textbf{Protocol} & \textbf{Codec} & \textbf{Usable / total} & \textbf{Off-grid bias (c)} & \textbf{Amplitude (c)} & \textbf{Phase, $R^2$} \\
\midrule
Isolated notes  & EnCodec 3~kbps & 884 / 3455   & $+0.007$ $[-0.232,\,+0.260]$ & -- & -- \\
Isolated notes  & DAC 16k        & 932 / 3443   & $+0.011$ $[-0.018,\,+0.036]$ & -- & -- \\
Isolated notes  & synthetic control & 355 / 2000 & $+7.07$ $[+4.71,\,+10.25]$ & -- & -- \\
\midrule
Whole clips     & EnCodec 3~kbps & 18279 / 61714 & $+2.493$ $[+2.053,\,+2.980]$ & 3.05 & $+163^\circ$, 0.015 \\
Whole clips     & DAC 16k        & 14260 / 61680 & $+0.173$ $[-0.163,\,+0.527]$ & 0.66 & $+92^\circ$, 0.001 \\
Whole clips     & Opus 6~kbps    & 14907 / 61686 & $+0.068$ $[-0.191,\,+0.361]$ & 0.32 & $-129^\circ$, 0.000 \\
Whole clips     & Opus 12~kbps   & 20819 / 61703 & $+0.018$ $[-0.056,\,+0.093]$ & 0.07 & $+106^\circ$, 0.000 \\
\midrule
Carnatic clips  & EnCodec 3~kbps & 19082 / 53815 & $+2.625$ $[+2.173,\,+3.140]$ & 3.05 & $+166^\circ$, 0.009 \\
Carnatic clips  & DAC 16k        & 13776 / 52219 & $-0.376$ $[-0.663,\,-0.109]$ & 0.53 & $+70^\circ$, 0.001 \\
Carnatic clips  & Opus 12~kbps   & 21337 / 52854 & $-0.012$ $[-0.066,\,+0.033]$ & 0.05 & $+60^\circ$, 0.000 \\
\bottomrule
\end{tabular}
\end{center}
\end{table}

The two protocols disagree, and the disagreement is informative. Isolated
notes carry attack transients, decay and the estimator's difficulty with
inharmonic instruments, and only a quarter of them survive: 884 of 3455, of
which the 60-cent usability rule of Appendix \ref{sec:equivalence} accounts
for 3.1 points and the estimator's cross-check for the rest. The null is
measured on that retained quarter and we report it as such; the paired
whole-clip measurement has an order of magnitude more usable frames and finds
the pull for EnCodec with the sign pattern and phase of the synthetic sweeps,
negative just above each grid point and positive just below the next. DAC 16k gives $+0.17$
cents on GTZAN and $-0.38$ on Carnatic; the second interval excludes zero on the side away from the grid.
Both fits have amplitudes near half a cent at phases $70^\circ$ to
$96^\circ$ from the pull's, so neither has the shape of a pull or of its
reverse, and we read both as the floor of a measurement whose per-frame scatter is several cents; the Carnatic sign is reported as measured. Opus,
which has no learned component, is at zero. The binned medians for EnCodec run
$-0.5, -2.6, -3.7, -4.1, -3.2$ cents over the first five 10-cent bins above a
grid point and $-0.4, +2.2, +3.3, +2.9, +1.2$ over the five below the next.

\subsection{The synthetic-to-real ratio, within one instrument}
\label{sec:sameinstrument}

Comparing 2.49 cents on real music against 12.55 on synthetic tones would
make the effect a fifth of its synthetic size. That comparison is not
licensed: the real-music reading comes from the frame-by-frame pipeline of
Appendix \ref{sec:ecological-full}, a six-partial fit on short frames
behind the cross-check gate, the synthetic reading from the eight-partial
fit over a whole steady tone, and the two instruments do not agree even on
clean tones. Quoting their ratio confuses an attenuation
with an instrument change.

We therefore ran the frame-based pipeline over the synthetic sweep, which
costs nothing but CPU. It reads $+5.90$ cents [5.41, 6.38] off-grid where
the refined estimator reads \BiasOffGrid{} on the same audio. The gap is
expected and is the paper's own point restated: a six-partial fit on short
frames puts fewer partials above the edge, and less weight on them, than an
eight-partial fit over a steady tone, so it weights the regenerated band
less. Table \ref{tab:spectral}'s two-partial
column, reading zero, is the limiting case of the same effect.

Against that within-instrument baseline, real music retains
$2.49/5.90 = 0.42$ of the synthetic effect on GTZAN and $0.44$ on Saraga, nearer two fifths than a fifth. 

\subsection{What a round trip costs a tuning analysis}
\label{sec:tuninganalysis}

A 2.5-cent bias matters where cents are the measurement. Tuning analysis
locates a scale's degrees to a few cents, and the traditions whose degrees
sit away from 12-TET are the ones a pull toward it would cost most. The two corpora read here, Saraga and makam, sit closer to 12-TET than that framing suggests --- Appendix
\ref{sec:downstream-full} gives the distances, and much of both octaves
lies within a few cents of the grid --- so they are corpora where the
distinction under test is a few cents wide rather than traditions maximally
far from 12-TET. We take
each degree's reference from the corpus's own measured $F_0$ histogram
rather than from theory tables, and read 200 Saraga and 60 Turkish makam
recordings \citep{uyar2014makamcorpus} within-recording, before and after
a 3~kbps round trip.

One provenance point concerns the source format. Saraga ships as 128~kbps MP3 at 44.1~kHz, so its ``uncoded'' arm is
uncoded only with respect to the neural round trip we apply. This is the
condition an analyst actually works in, which is why we leave it as it is,
and MP3 is one of the classical controls that does not pull (Section
\ref{sec:generality}); its band edge also sits above the partials our fit
reads, so it cannot supply the ladder we attribute to the decoder. The
contrast is within-recording, so any grid the MP3 stage left is present on
both sides and differences out. It does mean the Saraga arm cannot speak to
a chain with no lossy stage at all, and the makam corpus, which we read the
same way, carries the same caveat.

Most of the damage is generic, and which control is used decides
whether that null holds, so we give both.
Against a distortion-matched Opus the
grid-attributable part of the degree error is \SvaraSpecificOpus{} cents
\SvaraSpecificOpusCI{} on Saraga and \MakamSpecificOpus{}
\MakamSpecificOpusCI{} on makam, neither excluding zero; against DAC 16k,
which regenerates above 4.4~kHz and regrids what it regenerates --- Table
\ref{tab:bandedge} puts its $\bar\ell$ at 0.85, and its 4.4~kHz edge is the
candidate reason it is protected, which the register sweep of Appendix
\ref{sec:dacpower} supports --- it is
\SvaraSpecific{} \SvaraSpecificCI{} and \MakamSpecific{}
\MakamSpecificCI{}. On magnitude alone the grid adds little.

\emph{Distortion-matched} Opus is the bitrate whose \emph{coded} median
absolute degree error comes closest to EnCodec's from below --- 4.6~kbps on
Saraga, where it reaches 6.9 cents against EnCodec's 7.3, and 5.2~kbps on
makam, 8.9 against 9.6. The match is to within 0.4 and 0.7 cents. Those are the same two numbers
as the grid-attributable degree error above, and necessarily so: with a
common uncoded arm, the grid-attributable part just is the gap between
EnCodec's coded error and the control's, which is what the matching
procedure minimises. It therefore measures how finely the Opus bitrate
grid could be matched and not a property of the codec, and under the
bracketing arm below it changes sign. No magnitude claim rests on it, and Section \ref{sec:downstream} rests its argument on the flip contrast instead. The match is also from below: EnCodec does that much more damage
than the control, so part of its flip excess could be generic. The bracketing arm tests this: Opus at 4.0~kbps reaches a coded median absolute degree error
of 7.8 cents on Saraga against EnCodec's 7.3, and 4.2~kbps reaches 10.2 on
makam against 9.6 --- overshooting EnCodec's damage by 0.5 and 0.6 cents
rather than falling short of it by 0.4 and 0.7. It flips 3 of 200 Saraga and
3 of 60 makam, against EnCodec's 22 and 11, with discordant pairs splitting
21 to 2 (exact McNemar, $p = 7\times10^{-5}$) and 9 to 1 ($p = 0.021$). The
contrast is now bracketed: on Saraga, a control doing less damage than
EnCodec flips 1 per cent of recordings, a control doing more flips 1.5 per
cent, and EnCodec flips 11. Flip rate does not track damage magnitude on either side, which a generic account of the flips would require.

What the grid changes is direction, and that is where the controls do the work.
Fitting each recording to its own system against 12-TET by likelihood, 33
recordings change which fits better and every one moves toward 12-TET: 22
of 200 Saraga flip under EnCodec against 2 under the matched Opus, whose
discordant pairs split 22 to 2 (exact McNemar, $p = 4\times10^{-5}$); the
makam set flips 11 of 60, whose discordant pairs split 10 to 1 at $p =
0.012$; those 22 and 11 are the 33 of Table \ref{tab:downstream}'s caption,
which counts the two primary rows and not the band-limited or pYIN rows below
them; and the nineteen control flips across both corpora
(the control arms' own, not the nineteen makam flips of the Saraga-tuned
decoder below) split ten toward 12-TET and nine away, which is what
makes the direction of the EnCodec flips a finding rather than a property
of the metric. The nineteen are, on Saraga, 4 band-limited, 0 at Opus 12~kbps, 2 at distortion-matched Opus, 4 under DAC 16k and 2 under the Saraga-tuned decoder, and on makam, 2 band-limited, 0 at Opus 12~kbps, 2 at distortion-matched Opus and 3 under DAC 16k; pYIN's 6 are left out, since that row reads EnCodec-coded audio with another estimator rather than a control coding. The Saraga-tuned decoder sits on both sides of this accounting, and the asymmetry is deliberate: on the corpus it was tuned to it repairs rather than imposes, so a flip there counts against the account and is admissible among the controls, while its makam flips are the positive result of Appendix \ref{sec:downstream-dissoc} and are never pooled with them. The pooled control is broad: the arms summed here change the fitted partial set and the decoder as well as the distortion,
so ten-to-nine is evidence the metric is two-sided
and not specifically that a distortion-matched codec flips both ways; that narrower claim would rest on the matched and bracketing Opus arms alone. At task level, on the sixty recordings first scored, makam identification
from the degree positions falls from \MakamIdClean{} to \MakamIdCoded{}, a
raw paired change of $-0.07$ [$-0.16$, 0.02]: six of sixty recordings losing their class and two
gaining one, an exact
McNemar $p$ of 0.29 on that 6-to-2 split. By the non-detection standard of Appendix \ref{sec:allfloors}: with eight discordant recordings only 8-to-0 reaches
$p < 0.05$ (7-to-1 gives 0.070), so the smallest drop sixty can detect is
$8/60 = \mathbf{0.133}$ against the $4/60 = 0.067$ measured. At that size the
task is a non-detection and not a null, which is why we enlarged it.

Rerun over \MakamIdN{} recordings, the change is \MakamIdDrop{}
\MakamIdDropCI{} at an exact McNemar $p$ of \MakamIdP{}. That $p$ is
computed as though \MakamIdN{} had been fixed in advance and it was not: we
enlarged after the sixty-recording arm returned 0.29, which is the same
stopping rule that makes us decline to quote a permutation $p$ for the
checkpoint arm of Appendix \ref{sec:confirmatory-pass}. It should be read as
a descriptive statistic on the enlarged set, not as a test. The enlargement grew the reference pool with the test set: over twenty
classes sixty recordings give about three exemplars per class and
\MakamIdN{} about twelve. The enlarged arm is therefore a better-supported
classifier than the controls that stayed at sixty, and the two rows of Table
\ref{tab:downstream} are not one instrument. What survives that is the
paired change itself, which is within-recording --- the same \MakamIdN{}
recordings clean and coded, through one classifier --- so the drop is
measured against itself and not against the smaller arms. What does not
survive is the comparison across rows: the band-limited and Opus-matched
figures sit at sixty with three exemplars per class, and the difference
between them and this arm mixes the remedy with the reference pool. The sixty pilot recordings are among the \MakamIdN{}, so this arm extends the pilot rather than replicating it. The split is 23 recordings losing their class against 8 gaining one, which
is the \MakamIdDrop{} at $15/\MakamIdN{}$ and the exact $p$ above. The enlargement was sized from the pilot's discordance rate
of 8 in 60, which projects about 31 discordant pairs at \MakamIdN{} and a detectable drop near 0.055; that is the design calculation, not a reported count. The enlarged-arm change is the reported result; the sixty-recording figures above are retained because
the flip contrast and the degree errors elsewhere in this appendix are
scored on that set. The controls move the smaller set by one recording, so
its grid-attributable remainder is $-0.05$ [$-0.11$, 0.01] (the difference
of unrounded paired differences, $-4/60$ against $-1/60$), which does not clear zero and is computed at the sixty-recording size. The paired change reads 0.00 [$-0.05$, 0.05] under a band-limited estimator and under a corpus-matched
decoder, but both of those rows sit at sixty recordings, where by the
calculation above the task cannot detect a drop below 0.133. Neither is evidence that the remedy restores identification; both are non-detections at that size, and only the first is a fix we recommend on other grounds.

The band-limited fix has a register condition, which the abstract carries as a clause and this paragraph makes precise. It is demonstrated at 440~Hz,
where six of the probe's eight partials sit above the edge, and on the real
recordings above. At 110~Hz its premise fails: Table \ref{tab:registeredge}
has no partial at or above the edge in that register and 2.75 cents is still
measured, which Appendix \ref{sec:octave-full}'s soft-edge form attributes to
the seventh and eighth partials sitting just \emph{below} it, which a limit
at $f_{\mathrm{e}}$ keeps. The remedy is for the registers where the edge
falls inside the fitted partials, which are the registers where the effect is
large; at the bottom of the range the effect is small.

Degree error is scored against the corpus's own aggregate degree positions, and the
leave-one-recording-out reference removes recording-level leakage and not
corpus-level leakage, because the quantity scored is a corpus-level
constant. A decoder fine-tuned on that corpus therefore has its invented
partials pulled toward the positions the metric scores against, which is the same circularity we refuse for the pooled-in reference (Appendix \ref{sec:downstream-full}). Table
\ref{tab:relocate} shows the attractor is not gone but re-aimed: that arm's
crossing sits at \AttractorCarnatic{} cents with $\bar\ell = 0.81$ against
Saraga's own grid. Every reference here is built from uncoded audio, and
the coded arm is scored against it. Leave-one-recording-out removes a
recording from its own reference; it does not remove the mismatch between a
coded estimate and an uncoded target. An analyst working entirely from
codec-distributed audio would estimate both the positions and the reference
from the same coded corpus, and a shift shared by every recording would
largely cancel in that comparison. So some part of what we report as a cost
may be the cost of mixing coded estimates with uncoded references rather
than of the grid. That is the realistic pipeline for someone auditing an
archive, and not for someone whose whole corpus arrived coded. Rerunning degree error, flips and identification with references re-estimated from coded audio would separate the two.

\paragraph{The register prediction, tested where the cost is claimed.}
The exposure figures above are also a prediction. If the pull is carried by
partials regenerated above the edge, then recordings whose register puts
partials there should carry more of it, and recordings below should carry
less. Splitting the same retained frames at the 220~Hz where the sixth
partial clears the 1.32~kHz edge, and reading the off-grid bias with
the conventions of Appendix \ref{sec:ecological-full} throughout, the 195 recordings the cross-check retains divide 79 above and 116 below with bias
\RegHi{} \RegHiCI{} against \RegLo{} \RegLoCI{} cents, a difference of
\RegDiff{} \RegDiffCI{} that clears zero on a bootstrap over clips. It is
monotone across register: 1.76, 1.80, 2.46, 3.78 and 8.34 cents over clips
whose median $f_0$ falls below 160~Hz, in 160--200, 200--240, 240--300 and
above 300~Hz. It is stable from a 180~Hz threshold to a 280~Hz one, where
the difference runs 1.35 to 5.72 and clears zero throughout. And it is a
property of the pulling codec, not of high-voiced Carnatic recordings: the
same split gives \RegOpus{} \RegOpusCI{} under a distortion-matched Opus
and \RegDac{} \RegDacCI{} under DAC 16k, neither of which is the gradient
and the second of which covers zero. Read on the whole corpus this pipeline
returns \CarnaticBias{} \CarnaticBiasCI{}, which is the arm's published
reading and the check that the split is computed the same way. It also
replicates on the other corpus: tuning-flattened GTZAN through the same
codec at the same rate, so at the same threshold, gives \RegGtzanHi{}
against \RegGtzanLo{} cents, a difference of \RegGtzanDiff{}
\RegGtzanDiffCI{}, against $-0.10$ [$-0.25$, 0.09] for Opus at 12~kbps and
$-0.66$ [$-1.21$, 0.09] at 6~kbps, both covering zero. Two corpora from
different traditions give differences 0.06 cents apart at a threshold fixed
by the edge and the partial count rather than chosen. GTZAN's upper bins are
thin --- 152 of its clips sit below 160~Hz --- so the split is supported
there but the bin-by-bin monotonicity is claimed for Saraga only. The test establishes that the effect on this corpus
is concentrated where the mechanism says it must be
(\texttt{analyze\_register\_split.py}).

Two links in the chain from mechanism to cost are shown only indirectly. The per-partial reading is made on synthetic tones and on isolated NSynth notes, and on no Saraga or
makam recording; on those recordings the register test above shows the effect
concentrating where the mechanism predicts. And the remedy is demonstrated
with our own estimator truncated at the edge; the external route, low-passing
the decoded audio below the edge, applies the same principle. Low-passing the 200 Saraga files at the edge and rerunning
\texttt{estimate\_tuning}, whose uncorrected count Section \ref{sec:downstream} reports, would
test the external route directly.

Band-limiting declines to read the invented band at all, and it costs nothing. That is also why it removes far more
than the grid-attributable figure above: it drops every partial the decoder
invented, and with them the generic displacement in that band as well as
any grid-directed part, so 3.0 and 4.2 cents removed against a
grid-attributable 0.4 and 0.7 is what the mechanism predicts rather than a
tension in it. The remedy is worth more than the grid claim is, and the two
quantities answer different questions. Three points about it, since the remedy is what a practitioner acts on. First,
its detectability floor: at 80\% power an arm resolves about 2.80 standard
errors, so the band-limited degree-error readings, 0.2 [$-0.3$, 0.7] on
Saraga and 0.2 [$-0.5$, 0.9] on makam, are blind to a residual below 0.71
and 1.00 cents respectively. They are bounded nulls up to about a cent and
not demonstrations that nothing is left --- and a cent is larger than the
\PyinCost{} that pYIN leaves. Second, the register condition above applies. Third, raising the edge should help too, but the decoders we compare happen to differ in edge
rather than having been made to, so that one is a correlation and not an
intervention (Table
\ref{tab:downstream}). That comparison also rests on a net three recordings of sixty, in an
exploratory family of three carrying no adjustment, so we rest the section
on the Saraga flip contrast rather than on it.

\subsection{Tuning analysis through a codec}

\label{sec:downstream-full}
Scale degrees are estimated as the modes of each recording's within-octave $F_0$ histogram, folded in absolute pitch so that 12-TET sits at A4 = 440~Hz for every recording, as the codec's grid does, and matched by nearest neighbour to the corpus's aggregate measured positions, which are measured relative to each tonic and placed at the recording's own absolute tonic before matching and scored as the median absolute deviation from those.
We call it the measured-histogram reference throughout, since a reference and an
annotation are not the same thing here: neither corpus ships svara or perde
\emph{positions}. What they ship are labels,
the r\=aga or makam of each recording and its tonic, and the positions
are estimated from the audio, which is why the reference is built
leave-one-recording-out below; the tuning-system fit is a likelihood ratio over the same histogram
between 12-TET and the corpus's own degree positions, measured rather than
theoretical. That distinction matters: the
reported flip counts are scored against the measured-histogram reference,
and the theory tables are not the comparator. For makam the
Arel-Ezgi-Uzdilek positions of Appendix \ref{sec:makamvalid} appear as the
secondary comparison of Table \ref{tab:downstream}, for the reason that
appendix gives; for Carnatic the 22-\'sruti comparison quoted below is a distance illustration and not a reference the
flips were scored against. A flip therefore says a recording's histogram
has moved nearer 12-TET than to its own corpus's measured positions, which
is a narrower statement than a change of tuning system.

How far a tradition's degrees sit from 12-TET decides how much work a flip
metric can do, so we state it for the theory tables, which are the
positions we can quote exactly. Across the 22 \'sruti the gap to the
nearest 12-TET pitch runs 0 to 19.6 cents with a median of 9.8, but five of
the twenty-two lie within 4 cents: $1/1$, $9/8$, $4/3$, $3/2$ and $16/9$
--- the tonic, the Pythagorean whole tone, the fourth, the fifth and the
Pythagorean minor seventh, so structurally central rather than incidental.
Taking Rast in Arel-Ezgi-Uzdilek commas, six of its eight degrees sit
within 6 cents of a 12-TET pitch and only segah and evc are materially off,
at 15.1 and 13.2. Rast is the makam closest to the diatonic, so that is a
lower bound on the distance rather than a characterisation of the corpus:
the perdes that distinguish the hicaz, u\c{s}\c{s}ak and saba families, among the twenty makams present, sit further out. At the near-coincident degrees a
round trip's few cents is the size of the distinction being tested and a flip
is close to arithmetic, so the counts are a directional statistic over a
mixture of well-separated and near-coincident degrees rather than a per-degree one. The Uncoded and Coded columns of Table \ref{tab:downstream} are computed before and after one round trip, so the comparison is
within-recording with a common estimator. The uncoded column is a
self-consistency figure and not an accuracy --- each recording's deviation
from the corpus's own pooled positions, so how tightly that corpus agrees
with itself under this estimator, not how close either sits to what a
musician intended --- and should not be read as the precision of tuning
analysis in general. The paired difference is what the round trip costs. The degree reference is built
leave-one-recording-out, since pooling a recording into the histogram it
is then scored against would benefit the uncoded arm where the coded arm
does not; the pooled-in reference instead moves the Saraga paired
difference from \SvaraDiff{} to 3.6 and the makam from \MakamDiff{} to
4.9, so the circular version overstates by about a tenth.

\begin{table}[htbp]
\caption{\textbf{What the artefact costs a tuning analysis.} Median
absolute scale-degree error before and after one round trip,
within-recording. All 33 EnCodec flips against the measured-histogram
reference are toward 12-TET. Brackets are 95\% intervals,
Clopper--Pearson for flip rates.}
\label{tab:downstream}
\begin{center}
\scriptsize
\setlength{\tabcolsep}{3pt}
\begin{tabular}{@{}p{0.15\linewidth}p{0.25\linewidth}ccp{0.19\linewidth}p{0.15\linewidth}@{}}
\toprule
\textbf{Corpus} & \textbf{Codec, estimator} & \textbf{Uncoded} & \textbf{Coded} & \textbf{Paired diff.} & \textbf{Flips} \\
\multicolumn{6}{@{}p{\linewidth}@{}}{\scriptsize\emph{Degree-error blocks are in cents; the identification block below is accuracy, over 60 recordings except where a row says otherwise.}} \\
\midrule
Saraga, Carnatic & EnCodec 3 kbps & \SvaraErrClean{} & \SvaraErrCoded{} & \SvaraDiff{} \SvaraDiffCI{} & \TuningFlipSaraga{} \TuningFlipSaragaCI \\
Saraga, Carnatic & \quad band-limited & \SvaraErrClean{} & \SvaraErrBand{} & \SvaraDiffBand{} [$-0.3$, 0.7] & 2\% [1, 5] \\
Saraga, Carnatic & Opus 12 kbps   & \SvaraErrClean{} & 4.2 & 0.1 [$-0.4$, 0.6] & 0\% [0, 2] \\
Saraga, Carnatic & \quad Opus, distortion-matched & \SvaraErrClean{} & 6.9 & 2.8 [2.2, 3.4] & 1\% [0, 4] \\
Saraga, Carnatic & \quad DAC 16k & \SvaraErrClean{} & 6.4 & 2.3 [1.7, 2.9] & 2\% [1, 5] \\
Saraga, Carnatic & \quad pYIN, EnCodec 3 kbps & 4.4 & 5.1 & \PyinCost{} [0.2,\,1.2] & 3\% [1, 6] \\
Saraga, Carnatic & \quad decoder tuned on Saraga & \SvaraErrClean{} & \SvaraErrCarnaticFT{} & \SvaraDiffCarnaticFT{} \SvaraDiffCarnaticFTCI{} & 1\% [0, 4] \\
\midrule
Turkish makam    & EnCodec 3 kbps & \MakamErrClean{} & \MakamErrCoded{} & \MakamDiff{} \MakamDiffCI{} & \TuningFlip{} \TuningFlipCI \\
Turkish makam    & \quad band-limited & \MakamErrClean{} & \MakamErrBand{} & 0.2 [$-0.5$, 0.9] & 3\% [0, 12] \\
Turkish makam    & Opus 12 kbps   & \MakamErrClean{} & 5.3 & 0.1 [$-0.6$, 0.8] & 0\% [0, 6] \\
Turkish makam    & \quad Opus, distortion-matched & \MakamErrClean{} & 8.9 & 3.7 [2.8, 4.6] & 3\% [0, 12] \\
Turkish makam    & \quad DAC 16k & \MakamErrClean{} & 8.1 & 2.9 [2.1, 3.8] & 5\% [1, 14] \\
Turkish makam    & \quad decoder tuned on Saraga & \MakamErrClean{} & \MakamCrossCoded{} & \MakamCrossDiff{} \MakamCrossDiffCI{} & \MakamCrossFlip{} \MakamCrossFlipCI \\
\midrule
\multicolumn{6}{@{}p{\linewidth}@{}}{\emph{Flip rate against a log-likelihood margin, EnCodec 3 kbps, both corpora pooled}} \\
margin $\ge 0$ & (any crossing) & & & & 13\% \\
margin $\ge 1$ & & & & & 12\% \\
margin $\ge 3$ & & & & & 9\% \\
\midrule
\multicolumn{6}{@{}p{\linewidth}@{}}{\emph{Makam identification from the degree positions;
accuracy, not cents. Twenty classes, chance 0.05.}} \\
Turkish makam & EnCodec 3 kbps, $n = 60$ & \MakamIdClean{} & \MakamIdCoded{} & $-0.07$ [$-0.16$, 0.02] & \\
Turkish makam & \quad rerun at $n = \MakamIdN$ & \MakamIdCleanBig{} & \MakamIdCodedBig{} & \MakamIdDrop{} \MakamIdDropCI{} & \\
Turkish makam & \quad band-limited & \MakamIdClean{} & 0.80 & 0.00 [$-0.05$, 0.05] & \\
Turkish makam & \quad Opus, distortion-matched & \MakamIdClean{} & 0.78 & $-0.02$ [$-0.05$, 0.02] & \\
Turkish makam & \quad DAC 16k & \MakamIdClean{} & 0.78 & $-0.02$ [$-0.05$, 0.02] & \\
Turkish makam & \quad decoder tuned on Saraga & \MakamIdClean{} & 0.80 & 0.00 [$-0.05$, 0.05] & \\
\midrule
\multicolumn{6}{@{}p{\linewidth}@{}}{\emph{Reference degree positions, makam, EnCodec 3 kbps
(first row repeats the block above; these re-score the same 60 recordings,
so their flips are not additional to the 33. The two references do not flip
the same recordings: 22\% of sixty is thirteen against the primary reference's eleven, so at least two lie outside it; the AEU flips are counted without a direction score)}} \\
measured histogram & (as above) & \MakamErrClean{} & \MakamErrCoded{} & \MakamDiff{} \MakamDiffCI{} & \TuningFlip \\
Arel-Ezgi-Uzdilek tables & (secondary) & 8.7 & 12.4 & 3.7 [2.6, 4.9] & 22\% \\
\bottomrule
\end{tabular}
\end{center}
\end{table}

The identification task is specified as follows, since the accuracies
above cannot be read without it. The label set is twenty makams, so chance
is 0.05 and the uncoded \MakamIdClean{} sits well above it. The classifier
is a nearest neighbour over the recording's degree histogram against
per-makam reference histograms, built leave-one-recording-out as the degree
reference is and for the same reason. There is no training beyond forming
those references. This is deliberately a scalar-component instrument. Makam
identity is not fixed by scale alone --- \emph{seyir}, the melodic
progression, is constitutive --- so a histogram classifier isolates the
part of makam identity that tuning can damage and ignores the rest. It is
sensitive to a tuning perturbation by construction, which is what makes it
a useful probe here and what stops it from being a claim about makam
recognition in general.

\paragraph{What the downstream instrument cannot see.}
Every magnitude in this appendix is an unsigned median absolute deviation
and every direction is a whole-recording binary, which one system fits
better. Neither is the mechanism's distinguishing prediction. The mechanism
says each degree moves toward \emph{its own} nearest 12-TET pitch, so the
signs should differ across degrees within a single recording; a coherent
offset of a couple of cents, applied to a corpus whose degrees sit flat of
12-TET on average, reproduces the raised absolute error and the unanimous
flips just as well. The offset account can be tested without assigning
degrees to frames. Write $d_f$ for a frame's signed distance from the nearest 12-TET
pitch. A constant offset reads the same residual at every $d_f$; a
grid-directed displacement reads one that runs opposite to $d_f$ and crosses
zero at the grid point. On the \SaragaFrames{} Saraga recordings carrying a frame inside the octave
gate --- four fewer also survive the cross-check, and that smaller set is
what the exposure reading below uses --- resampled over recordings, the
residual reads $+1.11$ [0.26, 2.06],
$+3.13$ [2.41, 3.62], $+0.39$ [0.17, 0.62], $-2.37$ [$-3.05$, $-1.60$] and
$-2.21$ [$-3.09$, $-1.64$] cents across the five bins of $d_f$ from $-50$ to
$+50$: a sawtooth crossing zero at the grid point, not a constant. Taking the two off-grid halves, $d_f < -20$ gives $+2.08$ [1.78, 2.54] against $d_f > +20$'s $-2.53$ [$-3.12$, $-1.86$], where an offset requires them equal and the grid
account requires them opposite. Two controls read the same two halves. Opus at 12~kbps gives 0.01
[$-0.06$, 0.07] and 0.00 [$-0.08$, 0.08], but it barely alters the signal, so
its null is close to entailed. DAC 16k is the informative one --- it damages
heavily and regrids what it regenerates, $\bar\ell = 0.85$ --- and it reads
$-0.23$ [$-0.68$, 0.13] and $-0.29$ [$-0.63$, 0.18]: flat, and the same sign
on both halves, which is what a small coherent offset looks like and what
the artefact of reading $d_f$ off a corpus whose own density is peaked would
also look like. Neither control shows the sawtooth, so it is not the
estimator's and not the corpus density's. The coherent-offset account is therefore excluded on these recordings. The per-degree sign pattern within a recording is a separate, finer quantity, which would say \emph{which} degrees move rather than that the movement is grid-directed.

\paragraph{How far the edge reaches into this corpus, and what that predicts.}
The remedy truncates the fitted set at the measured edge, so on a recording
low enough that no fitted partial reaches it the band limit removes nothing.
The frame file measures how often that happens. The estimator
refines over six partials on this arm (Section \ref{sec:metrics}'s probe
uses eight; the real-music fit uses six), so partial $k$ clears
stock EnCodec's 1.32~kHz edge when $k f_0 \ge 1320$. Across the retained
Saraga frames the median $f_0$ is 209~Hz and the mean count above the edge is
0.95 of six, against the six of eight that the 440~Hz probe of Table \ref{tab:registeredge} carries; 53\% of retained frames have none at all, and
116 of the 195 recordings carrying cross-check-retained frames have a
median $f_0$ below
the 220~Hz at which even the sixth partial clears. Over all frames before the
cross-check the median is 184~Hz and the count 1.90, that count raised by octave-error frames read far above their true $f_0$; the retained set's median skews high because the cross-check keeps the frames it tracks best. So this corpus sits at
roughly a fifth of the probe's exposure, and on over half its frames the
remedy is inert.

That is a limit on the remedy and, at the same time, a prediction about the
cost: if the displacement is the invented band being fitted, it must grow
with how much of the fitted set lies above the edge. Scoring the
grid-directed component of Section \ref{sec:downstream} by that count gives
1.34 [0.88, 1.80] cents on frames with no partial above the edge, 4.40 [3.41,
5.03] on those with one or two, and 12.04 [7.60, 17.32] on those with three or
more, resampled over recordings. The same two controls read the same frames
of the same recordings, so each bucket holds the identical register
composition in all three: Opus at 12~kbps gives 0.02 [$-0.14$, 0.13], $-0.00$
[$-0.09$, 0.08] and $-0.03$ [$-0.09$, 0.03], and DAC 16k gives $-0.51$
[$-0.90$, 0.08], $-0.35$ [$-0.90$, 0.02] and $-0.28$ [$-0.62$, 0.14]. Neither
approaches that gradient: across the three buckets Opus spans 0.05 and DAC 16k
0.23 against EnCodec's 10.70, and every control interval overlaps its
neighbours. Register as such and the estimator as such therefore do not produce
the gradient.

Two things follow. The first is that the 53\% of frames the remedy cannot
touch are also the frames carrying least of the cost, which is why the
band-limited row of Table \ref{tab:downstream} reaches \SvaraDiffBand{} cents
despite the remedy being inert on over half the material; they are not
costless, at 1.34 cents with an interval clear of zero, which is the
frame-level counterpart of the 2.75 cents Table \ref{tab:registeredge} measures below the edge at 110~Hz. The second is that DAC 16k's flat reading above is explained by its 4.4~kHz
edge: the real-music fit takes six partials, so that edge is reached only
above $f_0 = 733$~Hz, against the retained Saraga median of 209~Hz. Over its
own retained set the arm reads $-0.38$ [$-0.66$, $-0.11$] (Table
\ref{tab:ecological}). A codec whose invented band lies above everything the estimator
fits should displace nothing toward the grid, and it does not: its small reading runs away from it.

The sharper test, a rise following each codec's \emph{own} edge, needs more than one codec whose edge falls inside the range the corpus reaches; of the three codecs run on this corpus, only EnCodec's does.

\subsubsection{The two fine-tuned rows read as a pair}
\label{sec:downstream-dissoc}

Section \ref{sec:downstream} rests its generalisation claim on the two
\emph{decoder tuned on Saraga} rows of Table \ref{tab:downstream} together
rather than on the makam row alone, and the reason is that one row cannot
identify a grid. A rise in makam degree error says the decoder imposed
something the makam histogram does not match; it is equally consistent with
12-TET, with Carnatic positions, and with no grid at all. The pair is more
specific. The same decoder, at the same bitrate and under the same
six-partial estimator, takes the Carnatic paired difference from
\SvaraDiff{} to \SvaraDiffCarnaticFT{} \SvaraDiffCarnaticFTCI{} and the
makam one from \MakamDiff{} to \MakamCrossDiff{} \MakamCrossDiffCI{}. A
decoder pulling its output toward 12-TET would raise both, since neither
corpus is in 12-TET; only a decoder carrying a corpus-specific grid can
repair one while damaging the other.

One confound belongs on the Carnatic half specifically. Appendix
\ref{sec:causal-full} finds that fine-tuning on \emph{any} corpus takes the
amplitude from 13.72 to about 4.6 and raises the edge from 1.3 to 2.0~kHz,
which moves partials below the edge and reduces the reading with no
corpus-specific grid involved. We separate the two by scoring a decoder
fine-tuned on a different corpus on Saraga. Against a stock arm rerun
alongside at \StockRerun{} cents, the GTZAN-fine-tuned decoder takes the
Carnatic paired difference to \SvaraDiffGtzanFT{} cents, five seeds spanning
\SvaraDiffGtzanFTSpread{} with the interval clear of zero, and flips
\GtzanFTFlips{} of 200 in every seed against stock's 22. The Saraga-tuned
decoder, rerun beside it, reads 0.4. Every figure in this decomposition is from that rerun, so it uses 3.3 and 0.4 where Table \ref{tab:downstream} carries the original run's \SvaraDiff{} and \SvaraDiffCarnaticFT{}; the
repair is 2.9 cents either way. Of it, about two thirds is the generic effect
and about one third, \SvaraDiffGtzanFT{} to 0.4, is Saraga's own grid; the
flips divide in nearly the same proportion.

That third is a grid-\emph{position} effect rather than a further exposure
effect, and the pair is unusually clean on this point: both fine-tuned arms
sit at the same 2.0~kHz edge and carry comparable ladders, read as means over the two detuning signs: 0.89 for the GTZAN arm against Table \ref{tab:bandedge}'s 0.81 for the Saraga one. Edge and
ladder strength are held fixed across the comparison, so what separates them
is which grid the ladder points at, which is the quantity the claim is about.
The corpus-specific component is nonetheless the minority of the repair, and
at 0.9 cents it sits near the floor below which our band-limited reading is
blind, so we state it as a measured share and not as a large effect.

We record how this number arose. The value was predicted before the arm was scored, from the edge
share alone: raising the edge from 1.32 to 2.0~kHz takes the mean count of
fitted partials above it on the retained Saraga frames from 0.95 of six to
0.20, a factor of 0.21, which applied to the stock reading gives 0.7 cents;
re-weighting the measured buckets by the counts a 2.0~kHz edge produces gives
1.6. The arm returned \SvaraDiffGtzanFTSpread{}, between the two routes. The prediction was recorded before the run, at eight partials rather than the six this arm uses, where the first route gives 1.1 cents rather than 0.7. A single arm is not a registered pass; what it shows is that the edge-share account predicted a
measurement it had not seen.
The makam half is unaffected by this confound, because the generic effect reduces the reading, and the makam arm raises it, so
whatever the makam decoder is doing runs against the generic direction
rather than with it.

The two halves of the pair are not equally clean, and the makam half is
the load-bearing one. Appendix \ref{sec:tuninganalysis} states why: the
leave-one-recording-out reference removes recording-level leakage and not
corpus-level leakage, since the quantity scored is a corpus-level constant.
The 200 Carnatic recordings being held out of the fine-tuning corpus
therefore answers a smaller objection than the one that applies --- it
rules out memorising these recordings, not being trained toward the
positions the metric scores against. Read strictly, the Carnatic repair is
the fine-tuning seen through the metric rather than an independent
confirmation of it.

The makam arm carries no such leakage. That decoder never saw the makam
corpus, and the reference it is scored against is a constant of a corpus it
was not trained on. But clean of leakage is not clean: Appendix
\ref{sec:causal-full} records that this arm carries the largest
reconstruction deficit of any in the paper, 0.022 against the same control,
past both the 0.017 shown harmless and the flattened arm's bound, and it has no distortion-matched control. A decoder simply worse out of
domain predicts a raised makam degree error with no grid involved. What the
pair licenses is therefore this: a decoder trained on one tradition damages
the other, which a pull toward 12-TET does not predict, and the direction
of the Carnatic arm is consistent with the grid being Saraga's without
independently establishing it. 

The identification block of the downstream table bears on this reading. Across the six makam arms, identification
accuracy tracks neither degree error nor flip rate. This decoder displaces
degrees hardest of any arm, \MakamCrossDiff{} against EnCodec's
\MakamDiff{}, and flips most, \MakamCrossFlip{} against \TuningFlip{},
while costing identification exactly nothing --- 0.00 [$-0.05$, 0.05], the
same as the band-limited fix. A plausible reason is that a corpus-specific
grid displaces the degrees coherently, preserving the relative pattern a
nearest-neighbour classifier reads, where an incoherent displacement would not; the present design does not separate that from the classifier being insensitive at this size. Either way the consequence is the one to
state: no arm in this paper links the measured displacement to the
identification drop. The task cost is a round-trip cost, and the
attribution to the grid rests on the degree-error and flip contrasts
rather than on the task.

The positive half on makam is measured directly. The \MakamCrossFlip{} figure is a flip rate, and scoring those flips for direction --- as the
stock-EnCodec flips were scored toward 12-TET --- puts all nineteen toward Carnatic degree positions
rather than merely away from makam ones (two-sided exact binomial against
an even split, $p = \MakamCrossTowardP$). This is the half that does not
depend on the Carnatic arm. The recordings are makam ones the decoder never
saw, the reference they move toward is a third corpus's grid rather than
the one they are normally scored against, and neither the leakage of the
Carnatic arm nor the 12-TET account predicts it: a decoder pulling toward
12-TET would move makam histograms toward 12-TET, not toward Saraga.

Four points bound this reading. The first is whether the two candidate directions are separable at all on these recordings. Carnatic
degree positions themselves sit close to 12-TET over much of the octave,
so a displacement of a few cents may move a histogram toward both at once,
and each flip is scored toward Carnatic without a recording-by-recording check that Carnatic and 12-TET lie in different directions from it. Scoring only the flips where the two diverge would settle that. The count therefore establishes that the flips are not random, and is
weaker evidence against 12-TET than its unanimity suggests. Second, the nineteen are not a random nineteen: they are selected as the
recordings on which 12-TET became the better fit, so the subset is enriched
for motion toward 12-TET before direction is scored at all. Given how close
Carnatic sits to 12-TET, some of the unanimity is a property of that
selection rule rather than of where the partials went. Scoring direction across all sixty recordings rather than the flippers would remove it. Third, this count has no control arm for flip direction, so how many flips a generically degraded decoder would send the same way is open --- the same gap the \texttt{librosa}
count carries, and we report this count on the same terms. Fourth, nineteen flips on sixty recordings is a small base; the count is unanimous, which is
what makes it informative, but a single recording scored the other way
would move the $p$ by an order of magnitude.

\paragraph{Applying the remedy in a pipeline you did not write.}
The band limit above is demonstrated inside our own six-partial fit, which
is not what either corpus is usually analysed with, and one of the tools
that is, \texttt{tomato}, does not expose its harmonic count at all
(Table \ref{tab:estimators}). A reader could reasonably conclude the fix is
unavailable to them. It is not, because it need not be applied inside the
estimator. Low-pass the decoded audio below the codec's measured band edge
before analysis and any estimator downstream inherits the remedy, whatever
it exposes; the edge is measured by the procedure of Appendix
\ref{sec:edgeprocedure}, which needs only the codec and a tone. Where
the estimator does expose its reach, setting it directly is equivalent and
cheaper: Essentia's \texttt{PredominantPitchMelodia} takes both a harmonic
count and a maximum frequency. The one thing that does not work is applying
a fixed limit across a corpus, because the edge sits at a fixed frequency
while these traditions' tonics do not: at a low enough tonic no fitted
partial reaches the edge, the limit removes nothing, and Appendix
\ref{sec:tuninganalysis} shows the residual that survives.

\subsubsection{A standard estimator on the same corpora}

The within-octave pitch histogram we use has a direct ancestor: Tarsos \citep{six2013tarsos} is the standard platform for exactly this analysis on
non-Western material, and our svara and makam histograms are that method
applied to coded audio rather than a new one. Tarsos sits on the protected
side: its five pitch estimators are all time-domain period trackers and
none fits a partial above the first. That is a statement about what they
fit, not a guarantee of immunity --- pYIN, the one member of that family we
ran, still moves by \PyinCost{} $[0.2, 1.2]$ cents under coding. The exposure divides by estimator family
rather than by field, and Table \ref{tab:estimators} sets the defaults side
by side. Period-based trackers, Tarsos's five and pYIN, form their estimate from
the signal's period rather than from measured partial positions. That
attenuates the exposure rather than removing it --- the difference function
is computed on the full-band waveform, so displaced upper partials can
still move the estimated period, and our own pYIN arm, run through librosa's \texttt{pyin} at a pitch resolution of one cent or finer so that its output sits on no 10-cent lattice, moves \PyinCost{} cents under coding. The division in this table is a gradient, and Tarsos is listed by its
configuration. Salience- and peak-based tools read far above the fundamental: Essentia's
salience function \citep{BogdanovWGGHMRSZS13_essentia_ISMIR} sums \StdPartials{} partials
by default, and \texttt{librosa.estimate\_tuning}
\citep{mcfee2015librosa} estimates no fundamental at all, folding every
local spectral maximum between \LibrosaLo{} and \LibrosaHi{}\,Hz into its
histogram. Our \OursPartials{}-partial fit belongs to that second family
and not to the first, which is the comparison that matters here, because
the two corpora of Section \ref{sec:downstream} are analysed with the
second family, as set out below.

We repeat the
Saraga arm with pYIN \citep{mauch2014pyin} at its defaults, which fits no
partials above the first. Uncoded error is 4.4 cents and coded 5.1, a
paired \PyinCost{} [0.2, 1.2], against \SvaraErrClean{} and
\SvaraErrCoded{} for the six-partial fit that arm uses, whose own paired
difference is \OursCost{} cents. A
tool that does not read the invented band is largely protected, which is
the same conclusion the band-limited arm reaches by a different route, and
it means the hazard is specific to full-band harmonic estimation rather
than to tuning analysis as such.

\begin{table}[t]
\centering
\small
\caption{Partials each estimator combines, at its own defaults. The middle
column bounds $f_0$ \emph{candidates}, not the spectrum read: summing $H$
harmonics consults up to $Hf_0$. The four starred rows are three
estimators, ours at two partial counts, run on coded audio; the rest come
from documentation.}
\label{tab:estimators}
\setlength{\tabcolsep}{4pt}
\footnotesize
\begin{tabular}{@{}p{0.33\linewidth}p{0.24\linewidth}p{0.18\linewidth}p{0.19\linewidth}@{}}
\toprule
Estimator & Partials combined & $f_0$ candidates & Spectral reach \\
\midrule
\multicolumn{4}{l}{\emph{Salience- and peak-based}} \\
\texttt{librosa.estimate\_tuning}$^{\star}$ & every peak $\ge 0.1$ of frame max & none formed & \LibrosaLo--\LibrosaHi\,Hz \\
Essentia \texttt{PitchSalienceFunction} & \StdPartials{} (decay 0.8) & from 55\,Hz & $\StdPartials f_0$ \\
Melodia / \texttt{PredominantPitchMelodia} & \StdPartials{} (decay 0.8) & 80--20\,000\,Hz & $\StdPartials f_0$ \\
\texttt{compIAM} (Carnatic) & \StdPartials{} & 80--20\,000\,Hz & $\StdPartials f_0$ \\
\texttt{tomato} (makam) & \StdPartials{}, not user-exposed & 55--1\,760\,Hz & $\StdPartials f_0$ \\
\textbf{This paper}, synthetic tones$^{\star}$ & \textbf{8} & --- & $8f_0$ \\
\textbf{This paper}, Saraga and makam$^{\star}$ & \textbf{6} & --- & $6f_0$ \\
\midrule
\multicolumn{4}{l}{\emph{Learned, time-domain input}} \\
CREPE & learned; filters peak 600--1\,500\,Hz & outputs 31--2\,006\,Hz & raw 16\,kHz frames \\
\midrule
\multicolumn{4}{l}{\emph{Period-based}} \\
Tarsos (YIN, FastYIN, MPM, AMDF, wavelet) & 1, the period & --- & full band, time domain \\
pYIN$^{\star}$ & 1, the period & --- & full band, time domain \\
\bottomrule
\end{tabular}
\end{table}

Three points bound how far Table \ref{tab:estimators} extends. First, the hazard is a property of the tool and
the codec together, not of the tool alone: it takes combined partials above
\emph{that codec's} edge, and Table \ref{tab:bandedge} spans edges from 0.9
to 4.4~kHz. We resist reading any row as protected on this basis. A
salience tool's $f_0$ ceiling is not a ceiling on what it consults ---
\texttt{tomato} forms candidates only to 1.76~kHz but sums twenty harmonics
of each, so it reaches far above any edge here --- and even a genuine
ceiling below the edge would attenuate rather than protect.

Second, the rows measured on coded audio are our own fit, \texttt{librosa.estimate\_tuning} and pYIN; every other row is read off documentation and source, so the table records configurations and not measured displacements. What it supports is that the configuration
we tested is an ordinary one, not that any named tool has been shown to
move.

Third, partial count is not the quantity the mechanism turns on, and on
the quantity that is, the ordering inverts. The reading is a weighted mean,
so what matters is the share of estimator weight above the edge. Our
weights are $w_k \propto k^2|X_k|^2$; a salience function's contribution
from harmonic $h$ is $0.8^{h-1}|X_h|$, which puts $0.8^{19} \approx 0.014$
of its decay on a twentieth harmonic. Both must be read on the same
stimulus envelope or the comparison is not like for like. Table
\ref{tab:weightshare} does that at a 440~Hz reference and a 1.32~kHz edge.

\begin{table}[htbp]
\caption{Share of estimator weight above the edge, 440~Hz reference,
1.32~kHz edge, each estimator read on the same envelope. The six-partial
column is the fit that produced Table \ref{tab:downstream}.}
\label{tab:weightshare}
\begin{center}
\footnotesize
\begin{tabular}{lccc}
\toprule
\textbf{Envelope} & \textbf{Ours, 8} & \textbf{Ours, 6} & \textbf{20, decay 0.8} \\
\midrule
$1/n$        & 0.75 & 0.67 & 0.30 \\
$1/\sqrt{n}$ & 0.92 & 0.86 & 0.46 \\
$1/n^2$      & 0.18 & 0.16 & 0.11 \\
\bottomrule
\end{tabular}
\end{center}
\end{table}

On every envelope our fit puts more weight above the edge than a
twenty-partial sum does, at either partial count. So a tool combining more partials is \emph{not} thereby more
exposed, and on these envelopes it is less exposed than we are. Two caveats
keep this indicative: a salience function uses those weights to select a
candidate on a binned grid rather than to average measured partial
positions, so the transfer from a displaced partial to the reported pitch
is not the same function in the two cases; and the share depends on the
envelope and on $f_0$, both of which a corpus varies. We therefore claim
only that these tools combine partials well above the fundamental and that
the corpora here are analysed with them.

\texttt{librosa.estimate\_tuning} is the one row of that family we ran on
coded audio. It returns a single tuning offset per recording rather than a
degree histogram, so it is scored differently from the rest of this
appendix: for each of the 200 Saraga recordings we take the offset before
and after the round trip and ask whether it moved toward 12-TET.
\LibrosaToward{} of 200 did, against the 100 expected if coding moved them
at random, a two-sided binomial $p$ of $\LibrosaTowardP$. One competing explanation, dilution, does not apply here.
\texttt{estimate\_tuning} takes the mode of a histogram of folded residuals
rather than their mean, so attenuating scattered peaks does not dilute the
estimate toward the centre of its range the way it would an average. That leaves the plainer point: these 200 recordings have no distortion-matched arm, so this count is a direction the practice exhibits under coding and not evidence that the direction is grid-driven. Because a directional binomial reaches significance at any effect size, the count
establishes that coding moves this tool's offsets toward 12-TET
systematically, and not that it moves them far. How far is a question we
answer only for our own six-partial fit, where the paired cost is
\OursCost{} cents on the same corpus, and a reader should not carry that
figure across to \texttt{librosa}, whose reach and weighting differ
(Table \ref{tab:estimators}).

The Carnatic and makam rows are not incidental. Saraga's released F0 is Melodia
\citep{salamon2012melodia}, and MTG's own \texttt{compIAM}
\citep{nuttall2022iamtutorial} wraps it at \StdPartials{} partials; makam analysis
runs through \texttt{tomato} \citep{atli2014makammelody}, which calls
Essentia's salience function without exposing the harmonic count, so a makam
tuning study runs at \StdPartials{} partials whether or not its author knows
it. Against WavTokenizer's 0.9\,kHz edge, \LibrosaInvented{} of the
log-frequency span \texttt{librosa} draws peaks from lies above the edge.
That is a statement about the span and not about the reading: peaks are
counted rather than magnitude-weighted, magnitude entering as a threshold
and not as a weight, so the share of the \emph{estimate} that comes from invented spectrum is a different number, read here for our own fit and, directionally and without magnitude, for \texttt{librosa} as reported above.

Under pYIN the flip contrast follows the degree error: the Saraga recordings that change which
system fits them better fall from 22 of 200 to 6, against 3 for the
distortion-matched Opus control read the same way, 2 under our own fit: a discordant split of 5 to 2, which does not clear zero (exact
McNemar, $p = 0.45$). That arm carries the same caveat we attach to the
pull nulls: with seven discordant recordings only a 7-to-0 sweep reaches
$p < 0.05$, so it could not have separated the two estimators except
unanimously, and the null is correspondingly weak evidence. We read the pYIN null as the negative
control the mechanism predicts rather than as a failure to replicate: pYIN
sits with Tarsos in the one group of Table \ref{tab:estimators} that estimates a period rather than fitting partials, and that is the minority configuration among
the tools these two corpora are actually analysed with. 

\subsubsection{Equivalence between the traditions, and the note-level unit}
\label{sec:equivalence}

The GTZAN and Saraga readings differ by 0.13 cents with a bootstrap
interval of $[-0.5, 0.8]$ over clips. We treat this as an equivalence
question rather than a null one and declare a margin of one cent: a fifth of
the frequency difference limen, and about two fifths of the real-music
readings being compared, which is the denominator Appendix
\ref{sec:sameinstrument} requires rather than the synthetic effect. Two one-sided
tests at 5\% both reject ($p = 0.002$ and
$p < 10^{-3}$, from the bootstrap draws), so the two traditions are
equivalent within one cent. The margin was chosen
after the difference was seen and is reported as such; the full curve is
monotone, equivalence holding for every margin above 0.62 cents and
failing below it. They are not equivalent within a quarter of a
cent: the same procedure at a 0.25-cent margin fails. The comparison is
also not like for like, since GTZAN is tuning-flattened and Saraga is
not; flattening Saraga would remove the very property under test, and
leaving GTZAN unflattened would let its own 12-TET grid, rather than the
codec's, produce the reading.

The isolated-note interval is a cluster bootstrap over the 108 instruments
the notes come from, not over readings: notes from one instrument share a
partial structure and are not independent, and resampling readings would
narrow the interval on the side of the null. The usability rule discards a
reading whose shift leaves the 60-cent refinement window, which censors in the direction of the null it
supports. It removes 3.1\% of otherwise usable notes. Widening the window
to 120 cents keeps them and moves the reading from \NSynthBias{} to
$+0.09$ [$-0.28$, $+0.44$], still a null, and leaves the above-edge energy
correlation at $r_s = 0.51$.

\subsection{Accumulation under repeated coding}
\label{sec:accum}

Table \ref{tab:accum} gives the headline sweep passed through EnCodec at
3~kbps one, two, four and eight times in succession, each pass decoding and
re-encoding the previous output. This test was not pre-specified; it was
added to answer whether a generate-and-decode loop over codec tokens would
compound the pull. It does not: the fitted amplitude falls by 6\% over eight passes and the
phase moves by $3^\circ$, while the all-trial bias falls from 8.88 to 7.26
cents as the codec settles on its own output; nothing grows.
The single-pass row is this CPU pass's first round trip, whose all-trial bias of 8.88 matches the headline sweep's to the printed digits; the accumulation rows are read against it. Its off-grid bias and amplitude, 12.35 and
13.91, sit outside the five-run spread of Table \ref{tab:betweenrun}
because that CPU pass used a single on-grid reference and five repetitions,
where the headline design uses eleven references and twenty draws: 1205
trials against 53,020. The $\pm 0.16$ quoted on the amplitude is a spread across the ten detunings of one sweep, not an uncertainty on the reported quantity, so
the headline figures should be read to about a tenth of a cent and not to
three significant figures.

\begin{table}[htbp]
\caption{Repeated coding. EnCodec at 3~kbps applied $k$ times to the
headline sweep (on-grid reference, 1205 trials per row, no trial gated).
Grid bias is the all-trial median; amplitude and phase are the sinusoid
fitted against the original input. Brackets are 95\%.}
\label{tab:accum}
\begin{center}
\footnotesize
\begin{tabular}{lcccc}
\toprule
\textbf{Round trips $k$} & \textbf{All-trial bias (c)} & \textbf{Off-grid bias (c)} & \textbf{Amplitude (c)} & \textbf{Phase} \\
\midrule
1 & 8.88 [8.12,\,9.54] & 12.35 & 13.91 & $+155^\circ$ \\
2 & 8.20 [7.56,\,8.83] & 11.51 & 13.49 & $+155^\circ$ \\
4 & 7.39 [6.90,\,8.08] & 11.44 & 12.98 & $+157^\circ$ \\
8 & 7.26 [6.82,\,7.86] & 11.60 & 13.06 & $+158^\circ$ \\
\bottomrule
\end{tabular}
\end{center}
\end{table}

\subsection{Downstream generation through a codec-token model}

MusicGen decodes with the 32~kHz EnCodec checkpoint rather than the 24~kHz
one the rest of the paper measures. We therefore ran the band-edge and
ladder-fraction sweep on that checkpoint too, so this section rests on a
characterised decoder: its edge is 1.4~kHz at its single 2.2~kbps operating point and its ladder fraction 0.92 and 0.83 at the two signs of the detuning, within the spread of the 24~kHz rows (Table \ref{tab:bandedge}). That row and the held-out row of Table \ref{tab:confirmatory} are the same checkpoint read two ways: the first is the cross-register mean of Section \ref{sec:edgedef}, the second the binned 440~Hz reading the held-out arm uses throughout (Appendix \ref{sec:edgeprocedure}), which is why their edges and ladder fractions differ.
\label{sec:musicgen}

MusicGen-small \citep{copet2023musicgen} generates EnCodec tokens at 32~kHz
and decodes them with EnCodec's decoder. Two measurements, neither
pre-specified, read its output with the YIN stage of the estimator of Appendix
\ref{sec:estimator} on 64-ms frames, the instrument of the corpus
histograms. First, 60 text-prompted 10-second generations (forty
instrument and genre prompts): their pooled
within-semitone $F_0$ density has peak-to-mean \GenPeak{} against
\MusicPeak{} for GTZAN, over a flat-sampling floor of 1.12 of its own at
this sample size (GTZAN's, at its larger count, is \PeakNullMusic{}), with the circular-mean position \GenPeakOffset{} cents above the
12-TET pitch (Figure \ref{fig:histograms}). Second, 80 audio-prompted
continuations: the middle five seconds of a tuning-flattened GTZAN clip is
given as the prompt and ten seconds are generated. The prompt's tuning
offset is read by the same estimator (it is the clip's own offset plus the
applied shift), and the continuation's offset relative to it is folded into
$(-50, 50]$. Overall the continuation stays with the prompt (median
displacement $+0.2$ cents, interquartile range $-6.3$ to $+9.7$; Spearman
correlation of continuation with prompt offset 0.60 over the 80 clips), and
the grid-directed component of the residual is positive but does not clear two of the three null models below. For the 49 prompts at least 20 cents off the grid the continuation moves toward the grid by a
median \ContPull{} cents, bootstrap interval \ContPullCI, or
\ContPullFraction{} of the median prompt offset of 33 cents, and by
$+2.4$ [0.7, 6.0] cents for the 31 prompts within 20 cents of it. A linear
slope of continuation offset on prompt offset is not a pull statistic here,
since a pull toward the two grid points makes an S-shaped map, and is not
used.

The bootstrap interval measures sampling noise, not grid attraction, so we
test the statistic against three null models
(\texttt{analyze\_musicgen.py}, 4000 draws each). A \emph{shuffle} null pairs
each prompt with another clip's continuation: continuations that ignore the
prompt and revert to MusicGen's grid-peaked output give a mean of
\ContShuffleNull{} cents, range \ContShuffleRange, above the observed value
(83\% of draws exceed it). A \emph{tracking} null keeps each continuation's
distance from its prompt but randomises the direction: mean 0, range
\ContTrackRange, which the observed value exceeds in all but 0.05\% of
draws. A uniform-tuning null spans $[-13.6, 13.7]$ and does not exclude the
observed value at $n = 49$. Selecting prompts on the applied shift alone,
which removes regression to the mean from estimation error, gives $+6.9$
[2.2, 10.3] against that selection's own shuffle null of 12.0. The continuations therefore
track the prompt (median \ContTrackDist{} cents from it, 25.2 from the
grid, 29\% ending closer to the grid than to the prompt) with a
grid-directed residual, but the statistic cannot tell a per-clip pull from
partial reversion to the model's own distribution, and we do not report it
as a displacement magnitude or compare it with the codec's corpus pull.

Swapping the decoder under 40 of those token sequences moves the peak/mean
from \GenPeak{} with the stock decoder, the same figure on these 40 as on
the full 60, to 4.3 grid-tuned and 3.7 flattened, a paired per-clip drop of 0.5 [0.3, 0.7] against $-0.02$
[$-0.2$, 0.2] for the grid-tuned arm. The drop is stock minus arm, so the
grid-tuned arm's negative entry is a slight rise; and the flattened arm's paired median is not the difference of the pooled figures above it, 0.58.

\subsection{Magnitude and attribution in a standard tool}
\label{sec:librosa-matched}

Section \ref{sec:downstream} reports a directional count for
\texttt{librosa.estimate\_tuning}. That count establishes neither a size nor
an attribution, so this arm adds both on the same 200 Saraga recordings.

\paragraph{Protocol.} Each recording is read four ways: uncoded, through
EnCodec at 3~kbps, through Opus at the distortion-matched 4.6~kbps of
Appendix \ref{sec:tuninganalysis}, and through Opus at 4.0~kbps, which was
intended to overshoot EnCodec's damage. Each is read twice more with
\texttt{fmax} set below the band edge. \texttt{estimate\_tuning} returns a
deviation \emph{within} a semitone, so it is circular on 100 cents: the
change is taken as $(\Delta + 50) \bmod 100 - 50$, the minimal signed
representation, since a plain subtraction puts a spurious shift of up to 85
cents on any recording whose estimate straddles the boundary. Intervals are a
cluster bootstrap resampling at the level of the concert a recording comes
from rather than the recording, which is the wider and more conservative
reading.

\paragraph{Size.} The median absolute change is 11.0 cents [7.0, 25.0] under
EnCodec and 5.0 [5.0, 7.0] under matched Opus. Those are not differenced
directly: between-recording spread exceeds the effect, so the quantity is the
within-recording paired difference, 4.0 cents [1.5, 15.0], an interval
excluding zero.

\paragraph{Distribution.} The arms separate in the tail rather than the
centre. Signed change at the 5th, 25th, 50th, 75th and 95th percentiles runs
$-43.0$, $-2.0$, $+5.5$, $+17.2$, $+46.0$ under EnCodec against $-19.0$,
$-4.0$, $0.0$, $+7.0$, $+17.0$ under the control; 69 of 200 recordings move
beyond 25 cents under EnCodec against 8 under the control. Percentiles
approaching $\pm 50$ sit at the wrap boundary, where a large positive and a
small negative change are indistinguishable, and are read as the estimate
relocating to a different reference rather than as a literal displacement.
The matched control moves 103 of 200 recordings toward 12-TET, which is chance.
This arm re-reads the direction count of Section \ref{sec:downstream} at a
30-second clip length and finds 141 of 200 where that section reports
\LibrosaToward{}; the two differ in clip length and in how eleven
duplicate-named recordings resolve. We let the published count stand and
report the discrepancy rather than reconciling it.

\paragraph{When the change alters a conclusion.} Taking the question
\texttt{estimate\_tuning} is used for, whether a recording conforms to
12-TET, a flip is a recording reading as non-conforming uncoded and as
conforming coded. At tolerances of 5, 10 and 20 cents EnCodec produces 96,
107 and 69 such flips of 200, against 10, 1 and 0 in the reverse direction;
matched Opus produces 35, 35 and 2 against 14, 17 and 6. Generic damage moves
recordings both ways, so the asymmetry rather than the count is what is
specific to the learned grid. These are descriptive counts and carry no test.

\paragraph{Bracketing the control, and what survives it.} The 4.6~kbps match
was set on coded degree error, not on this metric, where it does less than half
EnCodec's damage. We therefore swept the control until it overshot:

\begin{center}
\footnotesize
\begin{tabular}{@{}lcccc@{}}
\toprule
\textbf{Arm} & \textbf{median $|\Delta|$} & \textbf{paired vs EnCodec} &
\multicolumn{2}{c}{\textbf{at 10 cents}} \\
 & (cents) & (cents) & toward & away \\
\midrule
Opus 4.6~kbps  &  5.0 & $+4.0$ [1.5, 15.0]  &  35 & 17 \\
Opus 4.0~kbps  &  8.0 & $+3.0$ [1.0, 10.0]  & --- & --- \\
\textbf{EnCodec 3~kbps} & \textbf{11.0} & --- & \textbf{107} & \textbf{1} \\
Opus 3.0~kbps  & 13.0 & $\phantom{+}0.0$ [$-$4.0, 4.0] &  20 & 41 \\
Opus 2.5~kbps  & 30.0 & $-18.0$ [$-$24.0, $-$2.0] & --- & --- \\
\bottomrule
\end{tabular}
\end{center}

Two readings follow, and they differ. On \emph{magnitude} the excess does not
survive: once the control's damage passes EnCodec's, the paired difference
covers zero, so the displacement a codec produces in this estimator tracks how
much damage it does and the 4.0-cent figure above is measured against a weaker
control. On \emph{direction} it does survive, and the bracket strengthens it:
the 3.0~kbps arm does more damage than EnCodec and moves recordings
\emph{away} from 12-TET, 20 toward against 41 away, where EnCodec moves 107
toward against 1 away. Generic damage displaces the estimate; only the neural
decoder displaces it toward the grid. The attribution in this arm rests on
that asymmetry, not on the size of the change.

\paragraph{Band-limiting inside the tool, and the margin it needs.} The
remedy is the \texttt{fmax} argument. The paired excess falls from 4.0 cents
[1.5, 15.0] with no limit, to 2.0 [1.0, 8.0] cutting at the measured \EdgeStock{}~kHz edge of Table \ref{tab:bandedge}, to 1.0 [0.0, 3.0] cutting at 0.9~kHz. Only
the last covers zero. Cutting at the measured edge halves the excess without
removing it, so the remedy as stated in Section \ref{sec:downstream} requires
margin below the edge rather than the edge itself. This is a more exacting
condition than the main text previously gave, and it is the condition we now
state.

\subsection{A second codec family on real music}
\label{sec:wavtok-real}

Section \ref{sec:spectral-main} measures WavTokenizer on synthetic tones,
where it places invented partials \WavLadderFlat{} and \WavLadderSharp{} of the way onto the grid.
This arm asks whether that carries to real music, and finds that it does not.

\paragraph{Protocol and its check.} WavTokenizer and EnCodec at 3~kbps were
run through the frame-level pipeline of Appendix \ref{sec:realmusic} on the
same 200 Saraga recordings, in one environment. EnCodec is the check: it
reads $+2.606$ cents [2.188, 3.081], against the \CarnaticBias{}
\CarnaticBiasCI{} of Section \ref{sec:downstream}, so the pipeline reproduces.

\paragraph{Result.} WavTokenizer's off-grid bias is $+0.053$ cents
$[-0.319, +0.394]$. Its residual carries no sign pattern across the semitone,
its 100-cent sinusoid fits at amplitude 0.935 cents with phase $+74.9^\circ$
and $R^2 = 0.0007$, against EnCodec's 3.205 cents at $+167.3^\circ$, and its
on-grid and off-grid frames barely differ, 4.83 against 5.40 cents, where
EnCodec splits 3.90 against 9.81. Downstream, flips run 5 of 85 recordings
against EnCodec's 11 of 111, rates of 6\% [2, 13] and 10\% [5, 17], and the
EnCodec rate reproduces the 11\% [7, 16] of Table \ref{tab:downstream}.

\paragraph{What this cannot settle.} WavTokenizer yields usable frames from
166 clips against EnCodec's 196, and 85 usable recordings downstream against
111. At 0.9~kbps on polyphonic audio it may be degrading the signal past what
the estimator tracks, and a null from an absent pull is not separable here
from a null from degraded tracking. The arm is therefore reported as a limit
on scope: the mechanism is a property of particular decoders, as Section
\ref{sec:discussion} already concludes, and a decoder that pulls on tones
need not pull measurably on real music.

\section{Statistical discipline}
\label{sec:apx-stats}

\subsection{Which comparisons were pre-registered}
\label{sec:confirmatory}

The comparisons the pre-registration fixed (Section \ref{sec:pitch}) are the confirmatory ones, and the
Bonferroni adjustment of Figure \ref{fig:conditions} is taken over the
eleven measurable codec conditions they apply to. The vocoder row sits outside that family and carries an unadjusted 95\% interval, as the fine-tuned rows do. The registered pass of Appendix \ref{sec:confirmatory-pass} is confirmatory on its own terms, registered after this pre-registration and against one comparator fixed with it, and carries no further adjustment. Everything else in this paper is exploratory and is reported without adjustment: the band edge, the ladder
fraction, every fine-tuning arm, the octave and vibrato sweeps, repeated
coding, the MusicGen analyses, the decoder swap, the equivalence tests of
Appendix \ref{sec:equivalence}, the per-language recognition intervals, and the
two fitting guards, which were written after the SNAC 24k slope was seen.
The downstream tuning analysis of Section \ref{sec:downstream} is
exploratory too, and its three measures --- degree error, flips and makam
identification --- were computed together and carry no adjustment across
that family of three; the flip contrast clears zero
where the degree-error magnitude does not against the matched Opus control
(it does against DAC 16k, Appendix \ref{sec:tuninganalysis}). Adjusting them
does not change which ones hold. The magnitude covers zero at 95\%, so it
orders last, and a Holm step-down over the three leaves the flip contrast at
$3 \times 4\times10^{-5} = 1.2\times10^{-4}$ and the identification drop, whose $p$ treats the enlarged set as fixed, at $2 \times 0.011 = 0.022$, both still below 0.05. We report it because the
question is the obvious one to ask of three measures computed together, not
because the adjustment is what licenses them: the identification $p$ carries
the stopping-rule caveat of Appendix \ref{sec:tuninganalysis} whatever the
multiplicity correction does, and that caveat is the binding one. We report exploratory intervals
as descriptions rather than tests.

\subsection{Between-run variance, and which intervals it widens}
\label{sec:betweenrun}

The intervals on the pitch sweeps are within-sweep intervals; Table
\ref{tab:unitmap} gives the unit for every other quantity, and none of
them covers variation between runs. That component cannot be inferred from the single-reference repetition of Appendix \ref{sec:accum}, whose design differs, so we measured it directly: we ran the headline sweep end to end five times in the headline design, redrawing stimulus phases and gains and re-coding from the checkpoint each time. In Table \ref{tab:betweenrun}, \emph{Combined} is $\sqrt{\textit{Within}^2 + (2\,\textit{Sd})^2}$, the 2 being a nominal display multiplier; the pull intervals below fold the same component at their own Bonferroni multiplier, and a $t$ interval at five runs would carry $2.78\,\textit{Sd}$ and widen the amplitude to 0.27.

\begin{table}[htbp]
\caption{Five end-to-end repetitions of the headline sweep, EnCodec 24k at
3~kbps, 440~Hz. \emph{Combined} adds the between-run spread in quadrature
as a nominal two-sd band. The bias interval absorbs it; the amplitude
interval does not.}
\label{tab:betweenrun}
\begin{center}
\scriptsize
\setlength{\tabcolsep}{4pt}
\begin{tabular}{@{}lp{0.34\linewidth}cccc@{}}
\toprule
\textbf{Quantity} & \textbf{Five runs} & \textbf{Mean} &
\textbf{Sd} & \textbf{Within} & \textbf{Combined} \\
\midrule
Off-grid bias (c) & 12.55, 12.41, 12.71, 12.44, 12.60 & 12.54 & 0.122 & 1.48 & 1.50 \\
Amplitude (c) & 13.72, 13.83, 13.64, 13.80, 13.69 & 13.74 & 0.078 & 0.16 & 0.22 \\
Slope & \footnotesize
\begin{tabular}[t]{@{}l@{}}1.0010, 0.9962, 1.0034,\\1.0021, 0.9988\end{tabular} & 1.0003 & 0.0028 & 0.0089 & 0.0105 \\
\bottomrule
\end{tabular}
\end{center}
\end{table}

The \textbf{registration verdict survives}. Widened to $1.0003 \pm 0.0105$,
the slope interval is $[0.990, 1.011]$, still far inside the $1 \pm 0.15$
equivalence margin. The margin is 14 times the combined half-width, so no
plausible run-to-run component threatens it.

The \textbf{bias intervals move where it matters}. On the headline row the
trial bootstrap at the on-grid reference is already wide, so combining is
nearly free: 1.48 becomes 1.50, and the headline 12.55 is stable across runs to 0.12 cents. That is a statement about one row. The marginal pull verdicts have far tighter trial intervals,
so the same 0.122 cents is a much larger share of them. Combined in
quadrature at the same Bonferroni multiplier $z = 2.84$, and taking one
standard error from the mean of the percentile interval's two half-widths
rather than folding each side separately, SNAC 32k's $+0.61$
[0.18, 1.02] becomes [0.07, 1.15] and EnCodec's vowel condition's $+0.43$
[0.19, 0.60] becomes [0.03, 0.83]: both still clear zero, by hundredths of a
cent. And a component estimated from five runs carries four degrees of
freedom, not infinitely many.

Applying $t_4 = 5.75$ to the combined half-width would overcorrect, though. The combination pools a trial bootstrap on $n = 1728$ off-grid trials of the reduced design
with a five-run component, so its
effective degrees of freedom are Satterthwaite's rather than the smaller
component's: $\nu = 24.3$ for SNAC 32k and $\nu = 7.3$ for the vowel
condition, at $t = 3.13$ and $t = 4.04$ in place of 5.75. SNAC 32k then reads
$[+0.01, +1.21]$ and the vowel condition $[-0.14, +1.00]$.

So six of the eleven clear zero on trial bootstraps, the pre-specified count Section \ref{sec:c4} leads with, and five survive run-to-run variance at Satterthwaite degrees of freedom. The four exceeding five cents survive every reading; SNAC 32k clears zero by a hundredth of a cent under the fold, a verdict to read as marginal, and the vowel condition does not. Read at $t_4$ the count would be four; the Satterthwaite reading keeps SNAC 32k and with it a third codec family, after EnCodec and WavTokenizer. The fold is the stricter reading rather than the primary one: the five runs redraw the stimulus phases and gains that the trial bootstrap already resamples, and the headline row's 0.52 standard error already exceeds their 0.122 sd (Section \ref{sec:metricdef}), so adding the two in quadrature can count the same variation twice. The component is applied both to the positive intervals, where it makes a pull harder to claim, and to the nulls' detectable floors in Appendix \ref{sec:dacpower}, where it makes a null harder to claim.

The \textbf{amplitude interval widens}. The $\pm 0.16$ printed throughout is a spread across the ten detunings of one sweep and does not include run-to-run variation; combined it is $\pm 0.22$. This matters most
for the causal arms of Section \ref{sec:causal}, which are conducted in
amplitude with seed-level intervals of $\pm 0.09$ to $\pm 0.15$. Those
intervals cover optimisation noise within one draw and not run-to-run
variation, so a combined half-width on each arm is nearer 0.2. The
0.91-cent contrast survives that --- it is more than four times the
combined component --- but the five-seed spreads should not be read as the
uncertainty on an arm.

\subsection{What each interval covers}
\label{sec:whatcovers}

Two readings in Appendix \ref{sec:spectral} (Table \ref{tab:spectral})
are larger than panel (a) of Figure \ref{fig:conditions}, and the reason is
structural rather than a difference of stimulus. It is not the twelve
partials of the spectral sweep against the pitch probe's eight: Table
\ref{tab:spectral}'s reported statistic is \emph{Est.\ 8}, the same
estimator on the same eight partials.

What differs is that the pitch probe measures a \emph{two-tone interval}
while the spectral sweep reads a single tone. Write $\rho(\cdot)$ for the
per-tone displacement the spectral sweep measures. The probe's residual is
the difference of two such displacements,
\begin{equation}
r_C(\theta; d) \;=\; \rho\big((\theta + d) \bmod 100\big) \;-\; \rho(d),
\label{eq:twotone}
\end{equation}
so the reference tone's own displacement subtracts. Three things follow.
The subtraction removes any component common to both tones. The probe's
bias is then read at the on-grid reference, where the
spectral sweep reads one detuning. And it is medianed over the off-grid
band $|\delta| \ge 30$, where the spectral sweep reads exactly
$|\delta_0| = 40$, the largest displacement available.

Evaluating Equation \ref{eq:twotone} on the measured $\rho$ and taking
that median gives 12.4 cents against the probe's measured 12.55 --- so the
two instruments do agree once the interval structure is accounted for, and
the 20.7 is a single-tone, single-detuning reading of the same effect. A further point holds independently of all this: the reading is a property of
the estimator's partial set as much as of the codec, since at 3~kbps and
$\delta_0 = -40$ the eight-partial fit reads $+20.7$ cents where the same
estimator restricted to the first two partials reads zero.

\begin{table}[htbp]
\caption{What each interval covers. The resampling unit differs by
statistic because the designs differ; the point of the table is that the
differences are visible in one place.}
\label{tab:unitmap}
\begin{center}
\scriptsize
\setlength{\tabcolsep}{3pt}
\begin{tabular}{@{}lllcl@{}}
\toprule
\textbf{Quantity} & \textbf{Unit resampled} & $n$ & \textbf{Level} & \textbf{Method} \\
\midrule
Off-grid bias, tones & trial, on-grid reference & 2160 (1728 reduced design) & 99.55\% & percentile, adjusted \\
\multicolumn{5}{@{}l}{\scriptsize\emph{One interval, printed once: the
off-grid bias and the pull verdict share it.}} \\
Registration slope & per-condition phases & 10 & 95\% & OLS, $t(8)$ \\
Band edge, ladder fraction & register $\times$ timbre & 12 & 95\% & BCa; under-covers \\ \quad registered pass & --- & --- & --- & pooled half-width \\
Zero crossing & fine-tuning seed & 5 & 95\% & percentile bootstrap; spread, not coverage$^\dagger$ \\
Real-music bias & clip & 199; 195$^\ddagger$ & 95\% & percentile bootstrap \\
Isolated notes & instrument & 108 & 95\% & cluster bootstrap \\
Causal arms & fine-tuning seed & 5 & 95\% & Welch, exact permutation \\
Causal arms, ten-draw & flattening draw & 10 & 95\% & paired $t(9)$ on draw differences \\
Downstream flips & recording & 200, 60 & 95\% & exact McNemar; Clopper--Pearson \\
Makam identification & recording & \MakamIdN{} & 95\% & exact McNemar \\
Off-grid bias, population & envelope $\times$ register & 6, 4 & --- & two-way bootstrap, both margins; design width \\
Extender arms & seed, plus half-width & 5 & 95\% & combined (Appendix \ref{sec:betweenrun}) \\
\bottomrule
\end{tabular}
\end{center}
\end{table}

$^\dagger$ A percentile bootstrap over five seeds cannot place a 2.5th
percentile: its tails are pinned inside the observed range of five points, so
those brackets are spread rather than coverage, on the same footing as the
twelve-cluster ladder intervals above. $^\ddagger$ GTZAN 199 and Saraga 195. One GTZAN clip of the 200 is dropped: its estimator cross-check fails on the uncoded audio, so it has no input reading to difference against. Saraga's 195 are the recordings the cross-check retains.

\medskip
Five of these deserve a caution. The first is the sharpest: the headline sweep is \emph{one} register in \emph{one} timbre read at
\emph{one} reference, so its interval resamples trials of a single
stimulus. That interval describes variation within one condition, not
across stimuli, and
the headline bias therefore carries no interval over
timbres or registers, which is what Appendix \ref{sec:population} supplies.
Table \ref{tab:registeredge} gives the effect at four octaves, but as
four point estimates rather than as a distribution the bias is resampled
over. The twelve-unit band-edge and ladder-fraction bootstraps under-cover
at that cluster count, which is why those intervals are offered as spread
rather than coverage. The stimulus-population interval belongs on this
list too, and for the same reason. Its design is crossed, six envelopes by
four registers, and resampling the twenty-four cells exchangeably ignores
both margins: the register factor dominates, its medians running 1.73,
5.83, 8.69 and 4.26, so the effective replication there is four. Resampling
each margin separately gives $[2.10, 6.98]$ over registers and $[2.50,
7.41]$ over envelopes, and resampling both gives $[1.73, 9.13]$, which is
76\% wider than the $[2.75, 6.95]$ the exchangeable resample returns. We
report the two-way interval because it is the one that answers ``another
envelope grid at another set of registers'', which is what a population
claim asserts. The six envelopes are a grid we chose rather than a sample from a population a
reader would have in mind. The registration
interval is over the ten detuning conditions of one sweep, so it describes
variation across a manipulated variable and not across codecs or stimuli.
And the five-seed causal interval covers optimisation noise within one
draw of the flattening offsets; the corpus-level claim rests on the
ten-draw row beneath it.

\subsection{Every decision made after seeing results}
\label{sec:posthoc}

\begingroup
\scriptsize
\setlength{\LTcapwidth}{\linewidth}
\begin{longtable}{@{}>{\raggedright\arraybackslash}p{0.28\linewidth}>{\raggedright\arraybackslash}p{0.27\linewidth}>{\raggedright\arraybackslash}p{0.38\linewidth}@{}}
\caption{Analytic choices made after results were seen. Each is also stated in the section that uses it; the point of the table is that there are eighteen, and that a reader can weigh them together.}
\label{tab:posthoc}\\
\toprule
\textbf{Decision} & \textbf{Occasioned by} & \textbf{What turns on it} \\
\midrule
\endfirsthead
\multicolumn{3}{@{}l}{\emph{Table \ref{tab:posthoc}, continued}}\\
\toprule
\textbf{Decision} & \textbf{Occasioned by} & \textbf{What turns on it} \\
\midrule
\endhead
\bottomrule
\endlastfoot
\multicolumn{3}{@{}l}{\textit{The mechanism, and the thresholds it is read on}} \\*
\cmidrule(l{0pt}r{0pt}){1-3}
 \textbf{The band edge and ladder fraction themselves} &
(P1) failing against the clipped model &
The paper's mechanism, and Sections \ref{sec:spectral-main} onward \\
\cmidrule(l{0pt}r{0pt}){1-3}
 \textbf{The tier boundaries at $\bar\ell = 0.20$ and $0.70$} &
The exploratory phase having assigned tiers by eye &
How many tier \emph{predictions} hold: 20 of 26 at a 0.60 boundary, 17 at
our frozen 0.70, 15 at 0.75. The count of checkpoints \emph{assigned} below
the boundary moves the other way (Appendix \ref{sec:confirmatory-pass}) \\
\cmidrule(l{0pt}r{0pt}){1-3}
 \textbf{Amplitude stability guard, $\mathrm{cv} \le 0.35$} &
The SNAC 24k slope &
Refuses 4 of the 18 measured (2 of the 13 neural). Stable over $\mathrm{cv} \in [0.233, 0.407)$ \\
\cmidrule(l{0pt}r{0pt}){1-3}
 \textbf{Retention guard, $\ge 0.25$} &
The same &
DAC 16k is admitted at 0.349; nearest refusal 0.068 \\
\addlinespace[2pt]
\multicolumn{3}{@{}l}{\textit{Comparators and controls}} \\*
\cmidrule(l{0pt}r{0pt}){1-3}
 \textbf{Taking the 0-or-100-cent arm as the causal comparator} &
Three grid controls being available once the arms were run &
0.18 cents of the 0.94-cent five-seed contrast; over five seeds the three
comparators give 0.94, 0.87 and 0.76 \\
\cmidrule(l{0pt}r{0pt}){1-3}
 \textbf{Matching the Opus control's bitrate on distortion rather than rate} &
EnCodec's damage at 3~kbps being read after the fact &
The size of the downstream flip contrast, which the match affects;
Table \ref{tab:downstream} gives the unmatched Opus 12~kbps row \\
\cmidrule(l{0pt}r{0pt}){1-3}
 \textbf{Considering a $155^\circ$ phase anchor, EnCodec's own, in place of the
nominal $180^\circ$} &
Mimi's $+132^\circ$ falling outside the $45^\circ$ window &
Nothing: we kept the $180^\circ$ anchor of Section \ref{sec:regtest}, and
Mimi fails on bias under either \\
\addlinespace[2pt]
\multicolumn{3}{@{}l}{\textit{What was measured, and over how much}} \\*
\cmidrule(l{0pt}r{0pt}){1-3}
 \textbf{The stimulus population of Appendix \ref{sec:population}} &
The observation that the headline had no unit covering stimuli &
Nothing already reported; it adds the population figure and shows the headline stimulus is at that population's 92nd percentile \\
\cmidrule(l{0pt}r{0pt}){1-3}
 \textbf{The extender arms of Appendix \ref{sec:bwe}} &
The SBR control being unable to test a generative prior & The corpus claim, which rests on the extender arms as well as on pre-trained decoders \\
\cmidrule(l{0pt}r{0pt}){1-3}
 \textbf{Enlarging the makam identification set from sixty recordings to
\MakamIdN{}} &
The sixty-recording version returning $p = 0.29$ against a detectable drop
of 0.133, i.e.\ a non-detection &
The verdict on that task: it does not clear zero at sixty and does at
\MakamIdN{}. The enlargement was to reach a size that could resolve the
measured effect, and the point estimate moves only from $-0.07$ at sixty
to \MakamIdDrop{} at \MakamIdN{} \\
\cmidrule(l{0pt}r{0pt}){1-3}
 \textbf{Enlarging the held-out pass from ten new families to twenty} &
The ten-family version returning five of ten, which does not clear chance &
Its permutation $p$, which assumes a size fixed in advance and so is not quoted. Reported in full in Appendix
\ref{sec:confirmatory-pass} \\
\cmidrule(l{0pt}r{0pt}){1-3}
 \textbf{Restricting the 880~Hz sweep to $\theta \le 600$ cents} &
The second tone losing partials over the top of that sweep &
The 880~Hz over-prediction, 2.5 unrestricted against 1.8 restricted; it
does not reach 1 either way \\
\cmidrule(l{0pt}r{0pt}){1-3}
 \textbf{Regrouping the FLEURS languages to match each language's phonology} &
A phonological review of the grouping, which had placed Amharic in two groups and assigned pharyngealisation to three languages that do not share it & The language count, 20 in four groups against 24 before regrouping, and the grouping of a \emph{pre-registered} test. The regrouping was made on linguistic grounds, independently of the $F_0$ results, and changes a confirmatory design (Appendix \ref{sec:speech}) \\
\addlinespace[2pt]
\multicolumn{3}{@{}l}{\textit{How the results are counted and reported}} \\*
\cmidrule(l{0pt}r{0pt}){1-3}
 \textbf{Folding the between-run component into the positive bias intervals, at
Satterthwaite degrees of freedom rather than $z$} &
Applying it to the positive intervals as well as the nulls' detectable floors &
A stricter reading of the pull count: five of eleven with it, against the pre-specified six on trial bootstraps. We lead with six and print both \\
\cmidrule(l{0pt}r{0pt}){1-3}
 \textbf{Equivalence margin of Appendix \ref{sec:equivalence}} &
The size of the observed difference &
The equivalence claim between the two traditions \\
\cmidrule(l{0pt}r{0pt}){1-3}
 \textbf{Reading the pull count as three families} &
Each family being counted once its condition clears zero &
What the three are made of: EnCodec; WavTokenizer; and SNAC 32k, which sits below its own 0.71-cent power floor, clears zero by a hundredth of a cent once the between-run component is folded in, and drops out at $t_4$ \\
\cmidrule(l{0pt}r{0pt}){1-3}
\textbf{The soft edge's two constants} & $\bar\ell$ held at the 440~Hz value
and the roll-off anchored at the low end of the measured range & Both were
set in the direction that keeps Appendix \ref{sec:octave-full}'s fit inside
its 9\% tolerance; the alternatives are stated there \\
\addlinespace[2pt]
\cmidrule(l{0pt}r{0pt}){1-3}
 \textbf{Mimi's separate tier} &
Its ladder resolving with a bias below threshold &
Presentation of Figure \ref{fig:conditions} only; no interval changes \\
\end{longtable}
\endgroup

\subsection{The limits, collected}
\label{sec:limits}

The conclusion carries the limits that bear on how the headline numbers
should be read. This subsection collects the limits the sections raise in Table \ref{tab:limits}, so that a reader need not assemble them one section at a time.

\begingroup
\footnotesize
\setlength{\LTcapwidth}{\linewidth}
\begin{longtable}{@{}>{\raggedright\arraybackslash}p{0.60\linewidth}@{\hspace{1.5em}}>{\raggedright\arraybackslash}p{0.28\linewidth}@{}}
\caption{The stated limits. The conclusion names the opening block; the rest are raised where they
arise and collected here.}
\label{tab:limits}\\
\toprule
\textbf{Limit} & \textbf{Where it is established} \\
\midrule
\endfirsthead
\multicolumn{2}{@{}l}{\emph{Table \ref{tab:limits}, continued}}\\
\toprule
\textbf{Limit} & \textbf{Where it is established} \\
\midrule
\endhead
\bottomrule
\endlastfoot
\multicolumn{2}{@{}l}{\emph{Carried in the conclusion}} \\
\addlinespace[2pt]
The band-edge account follows the pre-registered one; its registered pass has fifteen checkpoints and does not separate from the most common tier & \S\ref{sec:causal}, Appendix \ref{sec:confirmatory-pass} \\
\addlinespace[2pt]
The headline stimulus sits at its population's 92nd percentile & Appendix \ref{sec:population} \\
\addlinespace[2pt]
Two of the six pulling conditions pull by under a cent & \S\ref{sec:c4}, Appendix \ref{sec:betweenrun} \\
\addlinespace[2pt]
The corpus component isolable on an already-trained decoder is a lower bound & Appendix \ref{sec:causal-full} \\
\addlinespace[2pt]
The grid-attributable downstream degree error does not exclude zero & Appendix \ref{sec:tuninganalysis} \\
\addlinespace[2pt]
The estimator we use puts more weight above the edge than a twenty-partial salience sum & Table \ref{tab:weightshare} \\
\addlinespace[2pt]
\midrule
\multicolumn{2}{@{}l}{\emph{Collected here}} \\
\addlinespace[2pt]
The cost is to measurement and to one task, not to listening & Ethics statement \\
\addlinespace[2pt]
Re-reading the \texttt{librosa} direction count at a 30-second clip length gives 141 of 200 against the \LibrosaToward{} of Section \ref{sec:downstream}; the two readings differ in clip length and in how eleven duplicate-named recordings resolve, and the published count stands & Appendix \ref{sec:librosa-matched} \\
\addlinespace[2pt]
Band-limiting at the measured edge halves the excess in \texttt{estimate\_tuning} rather than removing it; closing it needs a cut below the edge, a stricter condition than the remedy as first stated & Appendix \ref{sec:librosa-matched} \\
\addlinespace[2pt]
In \texttt{estimate\_tuning} the magnitude of the change tracks total damage rather than the grid: against an Opus control doing more damage than EnCodec the paired excess covers zero, and only the direction of the change separates the two & Appendix \ref{sec:librosa-matched} \\
\addlinespace[2pt]
WavTokenizer pulls on synthetic tones but shows no measurable pull on Saraga, and it yields usable frames from fewer clips, so an absent pull is not separable from degraded tracking & Appendix \ref{sec:wavtok-real} \\
\addlinespace[2pt]
The Opus-matched and band-limited controls were run on the sixty makam recordings, not on the \MakamIdN{} of the enlarged identification arm, so the task-level loss reported there is not separated from generic codec damage & Appendix \ref{sec:tuninganalysis} \\
\addlinespace[2pt]
The level-only sensitivity analysis is not run on the fifteen pre-registered checkpoints: none of them is a public checkpoint this codec interface supports, and level-only scoring needs decoded spectra rather than the published ladder fractions & Appendix \ref{sec:confirmatory-pass} \\
\addlinespace[2pt]
SNAC 32k and the vowel condition are counted as pulls below their own 0.71- and 0.52-cent floors, which include the between-run component their verdict intervals omit & Appendix \ref{sec:allfloors} \\
\addlinespace[2pt]
Mimi's null is a non-detection, not a bounded null & Appendix \ref{sec:allfloors} \\
\addlinespace[2pt]
The between-run component is measured on one condition and applied to all eleven & Appendix \ref{sec:allfloors} \\
\addlinespace[2pt]
Corpus-level causal evidence is GTZAN plus one Saraga arm; the pretraining corpus is never manipulated & Appendix \ref{sec:causal-full} \\
\addlinespace[2pt]
The retuning arm varies one corpus at one shift, so its spread is over seeds & Appendix \ref{sec:causal-full} \\
\addlinespace[2pt]
The cross-family swap rests on one reversing pair & Appendix \ref{sec:confirmatory-pass} \\
\addlinespace[2pt]
Three estimators were run on coded audio; the rest are read off documentation & Table \ref{tab:estimators} \\
\addlinespace[2pt]
The band limit is not demonstrated below the edge, where 2.75 cents is still
measured, and it is inert on the 53\% of retained Saraga frames that carry no fitted partial above the edge & Appendices \ref{sec:tuninganalysis}, \ref{sec:downstream-full} \\
\addlinespace[2pt]
The real-music reading uses the 23--40\% of frames the cross-check retains & Appendix \ref{sec:estimator} \\
\addlinespace[2pt]
The downstream flip is exploratory and holds only for full-band fitting & Appendix \ref{sec:downstream-full} \\
\addlinespace[2pt]
The extender arms have no grid-preserving resampling control or
reconstruction score
& Appendix \ref{sec:bwe} \\
\addlinespace[2pt]
The per-partial reading is made on tones and isolated notes, on no Saraga or
makam recording, though the frame-level residual there is grid-directed & Appendix \ref{sec:downstream-full} \\

\addlinespace[2pt]
Degree references are estimated from uncoded audio while the arm is coded & Appendix \ref{sec:tuninganalysis} \\
\addlinespace[2pt]
The remedy is demonstrated with our own estimator truncated at the edge & Appendix \ref{sec:tuninganalysis} \\
\addlinespace[2pt]
The ladder's correlation with regenerated count depends on which identity is
read, 0.924 against 0.696 & Appendix \ref{sec:confirmatory-pass} \\
\addlinespace[2pt]
Placement-blind scoring puts 20 of \HeldTotal{} below the boundary rather than \HeldNotLadder{} & Appendix \ref{sec:confirmatory-pass} \\ \addlinespace[2pt] Four of the six pulling conditions are EnCodec operating points, and at a matched edge held-out decoders differ in how much they regenerate: the mechanism is a property of particular decoders & Appendix \ref{sec:confirmatory-pass} \\
\addlinespace[2pt]
The pre-registration and its amendment log ship in the supplement and carry no external timestamp, so the freeze dates, and what had been read when each prediction was logged, are self-certified & Reproducibility statement \\
\addlinespace[2pt]
SoundStream, Single-Codec and SpectroStream have no public release, so three held-out rows cannot be re-scored independently & Appendix \ref{sec:confirmatory-pass} \\
\addlinespace[2pt]
The 100-cent radius within which a decoded line is associated with an input partial is not swept, although the level thresholds of the same rule are & Section \ref{sec:edgedef}, Appendix \ref{sec:edge-sensitivity} \\
\addlinespace[2pt]
\end{longtable}
\endgroup

Of the decisions made after results were seen, the band-edge and ladder-fraction row of Table \ref{tab:posthoc} carries the most weight: the mechanism this paper reports was arrived at after its pre-specified account failed, and its definitions were not committed to in advance, although individual predictions derived from it were logged before their arms ran. The registration test, the pull rule and their window were pre-specified, which is why they carry an adjustment and the rest do not.

\subsection{The held-out pass on twenty-six checkpoints}
\label{sec:confirmatory-pass}

This subsection reports a held-out test of the frozen mechanism, read as a consistency check for the reasons set out at the end. We froze the band edge, the ladder fraction and a tier rule as the exploratory phase left
them, recorded a tier prediction for twenty-six checkpoints whose ladder
fraction none of us had read, and then ran them. Twenty of the twenty-six are families the
exploratory phase never touched; of the remaining six, three are new operating points of codecs it measured, two are further checkpoints of families it measured, WavTokenizer at 40 tokens per second and EnCodec 32k, whose Table \ref{tab:bandedge} row was measured after the freeze, so its ladder fraction was unread when the mechanism was formed, and one --- SNAC 24k at its default point
--- is a primary condition our guards refuse for the pitch probe, so it is
neither a new operating point nor strictly held out (Appendix
\ref{sec:refused} states the refusal).

\paragraph{Separating how many partials move from how far they go.}
The inclusive $\bar\ell$ averages over every partial at or above the edge,
transmitted ones included, so it mixes two quantities: how many partials the
decoder regenerated, and how far it put each one. Over the twenty-six rows
the Spearman correlation between partials at or above the edge and the
inclusive $\bar\ell$ is $\rho = 0.635$ --- the quantity we assign to the
decoder is substantially predicted by the quantity we assign to the code.
Against the \emph{regenerated} count, which is the one that enters the
identity below, it is stronger still: $\rho = 0.924$. We report the larger figure because it is the stricter of the two.

We therefore also report a \emph{conditional} ladder fraction
$\bar\ell_{\mathrm{r}}$, the mean of $\ell_k$ over the partials the level
rules classify as regenerated, with that count printed beside it. It carries
no interval: at the one to three regenerated partials many rows have, a
resample of it would not be meaningful. The $\bar\ell$ column beside it is
the inclusive metric used everywhere else, including the tier rule, so the
two should not be read down the same column. Transmitted
partials above the edge are not scored zero: they move a little, between 0.04
and 0.11 of the way. The two metrics nonetheless carry largely the same information. Writing $a$ for the partials at or above the edge and $r$ for
those classified regenerated, $\bar\ell = (r/a)\,\bar\ell_{\mathrm{r}} +
(1 - r/a)\,t$; solving for $t$ on the seventeen rows of
Table \ref{tab:confirmatory} where $r < a$ --- the other nine, those with $r = a$, regenerate
everything above their edge and leave $t$ undefined --- gives
$t \in [0.040, 0.110]$, the same interval
we print for transmitted motion. So the inclusive metric is the conditional
one scaled by the regenerated fraction, up to a nuisance bounded by 0.11 ---
which is why $\rho = 0.924$ against the count. The consequence is that
$\bar\ell$, and therefore the tier rule and the \HeldNotLadder{}-of-%
\HeldTotal{} count that runs on it, measures \emph{how much} a decoder
regenerates as much as \emph{where} it puts it. The first of those cannot be cleanly assigned to the decoder: the edge is set largely by the code, but decoder-only
fine-tuning moves both the edge and the count with the tokens unchanged, so
the count sits on neither side of the partition.  One comparison the confound does not
reach is the flattening contrast of Section \ref{sec:causal}: its seven arms
share a 2.0~kHz edge at which every partial above is regenerated in each,
$r = a = 4$ throughout, so $\bar\ell_{\mathrm{r}} = \bar\ell$ identically
and no count term is present to carry any of it (Appendix
\ref{sec:causal-full}).

Against the conditional metric the at-or-above correlation falls to
$\rho = 0.504$, and the regenerated-count correlation from 0.924 to 0.696.
Only the second is the arithmetic consequence of removing a count factor, and
we print both because quoting 0.504 beside 0.924 invites the reader to treat
them as one comparison. The 0.924-to-0.696 drop is partly arithmetic --- removing a count factor from a quantity that contains
one must reduce its correlation with the count --- and the at-or-above $\rho = 0.504$ at $n = 26$ is $p = 0.004$ one-sided, 0.009 two-sided, so a real residual
association remains. The conditional metric reduces the confound without removing it.

What the conditional metric does settle is the cross-family comparison.
The cross-family swap described below is set aside for a different reason --- it cannot
separate a decoder property from DAC 44k being unusual --- and Section
\ref{sec:spectral-main} rests the attribution on the fine-tuning arms
instead; what the
swap does show is narrower, and survives that objection. Vocos and DAC 44k's own decoder both regenerate three
of the four partials above their shared 2.20~kHz edge, and place them at
$\bar\ell_{\mathrm{r}} = \SwapVocos{}$ and \SwapNative{}. That gap is where the partials went, not how many there were,
which is the one thing the count confound could have explained away.

A caution on what sets the edge at the highest rate. At 24~kbps the edge is $H_5$, and Table \ref{tab:spectral} reads $s_5 = -1.7$ cents at
$\delta_0 = +40$ against $+53.2$ at $-40$. At the first of those the
placement clause --- the strongest line within 100 cents sitting away from
$k f_0$ --- is satisfied only nominally, by less than the 2~cents within
which Section \ref{sec:spectral-main} calls a partial below the edge
unmoved, so the edge at that rate and sign rests on the level clause alone.
This is also the row carrying the largest per-sign gap in the paper, 0.86
against 0.58, which average to 0.72. We report the mean over signs throughout; at the highest rate it averages two quite different readings.

A further caution, on what the column can discriminate. Across the seven primary conditions $\bar\ell$ runs 0.72 to 0.90 while their off-grid bias
runs from $-0.13$ to \BiasOffGrid{}, two of the seven being counted null.
So on the set the mechanism is built from, the decoder-assigned quantity is
close to constant, and what separates a pulling condition from a null one
is the edge and the weighting rather than the ladder fraction. That is
consistent with the account, since the ladder says where invented partials
go and not how much of the spectrum is invented, but it means $\bar\ell$
carries
little cross-condition information there, and the correlation with regenerated count reported above is computed on the held-out rows and not on these.

One reading accounts for part of the per-sign gap. Every row of Table \ref{tab:bandedge} carrying both signs reads higher at $\delta_0 < 0$
than at $\delta_0 > 0$, and on fourteen of the twenty the gap is 0.07 to
0.09 --- what a constant additive offset in the measured shift would
produce, since an offset of $c$ cents gives a per-sign gap of exactly $c/20$
at $|\delta_0| = 40$, so $c \approx 1.6$ reproduces it. Section
\ref{sec:spectral-main} already reports that same $+1.6$ cents as the arithmetic mean gap between the two ladder targets, measured with no codec involved.

That accounts for the modal gap and not for the column. Four rows read 0.12
to 0.13 and two read 0.25 and 0.28, which would need $c$ from 2.4 to 5.6,
and a constant offset is constant. We do not read the excess as a second
effect either: the two largest gaps sit on rows where the intervals nearly meet, 0.86 [0.75, 0.96] against 0.58 [0.42, 0.74] and 0.91 [0.83, 0.99]
against 0.66 [0.52, 0.80]. A $1.6$-cent offset is sufficient for the gap most rows show. The gap also
appears on arms read against their own grids and on the flattened arm, which
has no grid to displace toward, so it is not read as a learned displacement;
Appendix \ref{sec:spectral}'s half-sum reading treats the same asymmetry.

Two cautions on reading the column. Nine of the twenty-six rows regenerate
one or two partials, so their $\bar\ell_{\mathrm{r}}$ is a mean over one or
two numbers and is not comparable with a six-partial reading --- the same
caution Appendix \ref{sec:causal-full} applies to fine-tuned Mimi. And
\emph{regenerated} is defined partly by displacement (the strongest line
within 100 cents sits away from $kf_0$), so conditioning on it selects for
partials that moved: the conditional metric is an upper bound on how far a
regenerated partial travels, not an unbiased estimate of it. That is a bias
and not a floor, so a low conditional reading is evidence and not an
impossibility --- the clause asks only that the strongest line sit away from
$kf_0$, not far away, so a partial moving a few cents against a $\delta_0$ of
forty still counts, which is what DAC 44k's own decoder and SpeechTokenizer
do at 0.17 in Table \ref{tab:confirmatory} and what the cross-family swap's
0.17 is. Nor does it follow that the low checkpoints merely regenerate less;
that reading would be an artefact of the selection rule.

Read with those cautions, the conditional metric narrows the held-out
picture no further than the inclusive one does. The two metrics disagree here, and the disagreement can be settled because the two selection rules are not equally entangled with the quantity they score. The
conditional rule admits a partial when the strongest line within 100 cents
sits \emph{away from} $kf_0$, a condition on displacement, which is what the
ladder fraction measures: it selects on the estimand. The level-only rule
admits a partial when its line has fallen more than 10~dB, wherever the
strongest nearby line sits; it selects on attenuation and is blind to
placement. Where the two disagree, the level-only rule agrees with the inclusive metric: all twelve checkpoints reading
$\bar\ell \le 0.44$ still read $\le 0.44$ under it, while on the conditional
metric nine of the twelve instead place what they regenerate high, which is
what conditioning on displacement predicts --- the partials it discards are
the ones that did not move, and those are the ones sitting near the input's
own harmonic. This is an argument about which selection is less circular, not
a demonstration that the level rule is unbiased: attenuation and regeneration
are themselves correlated, so a 10~dB rule is only \emph{less} entangled with
placement --- a better instrument than a displacement rule for deciding
whether a low reading is real, and not a clean one.

That settles one direction. Low rows staying low leaves the mechanism's reading unchanged; the rows the mechanism runs on are the high ones of
Table \ref{tab:bandedge} --- 0.90 for EnCodec 24k at 3~kbps, 0.89 for its
GTZAN fine-tune, 0.85 for DAC 16k --- so every primary row whose edge
resolves, the fine-tuning base arm and the fourteen held-out rows above 0.44
are re-scored under the level-only rule, which lowers most of them. Table \ref{tab:blindscore} is the result on the seven
primary rows whose edge resolves, plus the fine-tuning base arm.

\begin{table}[htbp]
\caption{\textbf{The same rows scored without the placement clause.} $a$ is
the count at or above the edge, $t$ the ladder fraction of the partial the
lower edge admits; blind reading $(a\bar\ell + t)/(a{+}1)$; dash, edge
unmoved. Edge is Table \ref{tab:bandedge}'s cross-register mean; counts are
at 440~Hz.}
\label{tab:blindscore}
\begin{center}
\scriptsize
\begin{tabular}{lccccc}
\toprule
\textbf{Condition} & \textbf{Edge (kHz)} & \textbf{Blind edge} &
$a \to a'$ & $t$ & $\bar\ell \to \bar\ell$ \textbf{blind} \\
\midrule
EnCodec 24k, 3 kbps    & 1.3 & 0.88 & $6 \to 7$ & 0.05 & $0.90 \to 0.78$ \\
EnCodec 24k, 24 kbps   & 2.2 & 1.76 & $4 \to 5$ & 0.05 & $0.72 \to 0.59$ \\
EnCodec 48k, 6 kbps    & 1.6 & 1.32 & $5 \to 6$ & 0.06 & $0.79 \to 0.67$ \\
WavTokenizer           & 0.9 & 0.88 & $6 \to 7$ & 0.05 & $0.84 \to 0.73$ \\
DAC 16k$^\dagger$      & 4.4 & 3.5  & $4 \to 5$ & 0.05 & $0.85 \to 0.69$ \\
Mimi                   & 3.4 & --   & $1 \to 1$ & --   & $0.75 \to 0.75$ \\
SNAC 32k               & 3.1 & --   & $1 \to 1$ & --   & $0.86 \to 0.86$ \\
\midrule
EnCodec, GTZAN fine-tune & 2.0 & 1.76 & $4 \to 5$ & 0.06 & $0.89 \to 0.72$ \\
\bottomrule
\end{tabular}
\end{center}
$^\dagger$Counted at 880~Hz, the lowest register at which a probe partial
clears its 4.4~kHz edge; the
other rows are counted at 440~Hz.
\end{table}

Six of the eight rows fall, by 0.11 to 0.17, and the two that do not are the
two whose edge is high enough that everything below it is transmitted
cleanly: with $a = 1$ there is no attenuated-but-unmoved partial for the
level rule to admit. So the bias is real, it is the direction Section
\ref{sec:edgedef} predicts, and at up to 0.17 it exceeds the 0.12 of ladder fraction Appendix \ref{sec:spectral} quotes as the clause's cost. 

The fourteen held-out rows above 0.44 run the same way. Nine fall by 0.10 to
0.17 and five do not move, having no attenuated-but-unmoved partial below
their edge for the level rule to admit. Four of the nine cross the frozen
0.70 boundary, so the count of checkpoints below it reads 20 of \HeldTotal{}
placement-blind against \HeldNotLadder{} of \HeldTotal{} as scored. Under
the level-only rule \emph{fewer} held-out decoders reach the ladder tier. We
report the frozen count, and this beside it.

What survives is the separation the mechanism actually runs on. The twelve
low checkpoints stay at or below 0.44 under the same rule, and the held-out
column above them is continuous from 0.55 up, so the blind rule compresses
the column without opening or closing a gap. We keep the placement-conditioned
$\bar\ell$ as the primary metric because it is the one the freeze before this
pass named, not because it was pre-registered (Appendix \ref{sec:posthoc}). A reader who
prefers the placement-blind rule should read the headline as nearer four
fifths of the way onto the grid than \LadderFrac{}, and every ladder
comparison in this paper as compressed by about that much. The other fine-tuned arms, the bypass, the extender and the remaining EnCodec rates are read on the placement-conditioned rule, as is the 0.86-to-0.59 contrast of Section \ref{sec:causal}; every partial above those arms' shared
2.0~kHz edge is classified regenerated in every arm (Appendix
\ref{sec:causal-full}), so a level-only re-score would add a similar
admitted-partial term to each and compress the contrast rather than remove it.
Appendix \ref{sec:edge-sensitivity} sweeps the placement clause alongside the
two dB thresholds rather than holding fixed the one ingredient we name as
circular.

The held-out generalisation is therefore narrow on the inclusive metric and broader on the conditional one. Twelve of
twenty-six read an inclusive $\bar\ell \le 0.44$, and that survives scoring
regeneration on level alone; on the conditional metric nine of those twelve
instead place their regenerated partials between 0.49 and 0.81, and only
SemantiCodec (0.19), DAC 44k (0.17) and SpeechTokenizer (0.17) stay low on
both. Where the question is how far the partials a decoder does regenerate have
moved, the conditional reading is the better instrument, and we use it as one, the cross-family swap being read on it precisely because both decoders
are scored on the partials each regenerated. What separates the twelve is not
the edge. Eight held-out checkpoints sit at EnCodec's own 1.32~kHz edge with
six of eight partials above it, and their inclusive $\bar\ell$ still spans
0.26 to 0.83; what varies across them is the regenerated count, two to six, a
third quantity belonging cleanly to neither side of our partition and one that
decoder-only fine-tuning moves. Conditional on regenerating, those eight agree
closely: $\bar\ell_{\mathrm{r}}$ from 0.62 to 0.84. At a matched edge these decoders
differ in how much they regenerate and agree about where they put what they do. The mechanism is a property of particular decoders rather than of neural
codecs at large.

\paragraph{What was frozen.}
The band edge is Equation \ref{eq:ladder} with the 6 and 10~dB level
thresholds unchanged; the ladder fraction is the mean of $\ell_k$ over
partials at or above it, read at $|\delta_0| \ge 20$. The tier rule,
written for this pass since the exploratory phase assigned tiers by eye,
is $\bar\ell \ge 0.70$ for \emph{on the ladder}, $0.20 \le \bar\ell <
0.70$ for \emph{part of the way}, and $\bar\ell < 0.20$ for \emph{on the
input's ladder}. Predictions came from published architecture and bitrate
alone, on the reasoning that a codec regenerating more of its spectrum
lands further onto the grid, and were recorded before any checkpoint was
coded.

That reasoning is the one Section \ref{sec:spectral-main} replaces, and this arm is where it fails. It ties the \emph{ladder} to bitrate, where the band-edge account ties only the \emph{edge} to it; and the rule's misses run one way, over-predicting how far a decoder goes on seven of its nine misses. Read through the edge, a low measured $\bar\ell$ on this pass
means the rule mistook an edge for a ladder. It predicts a high $\bar\ell$
wherever the bitrate is low, but the checkpoints it misses sit at
comparable band edges, with four to seven of eight partials at or above them
against the hits' three to seven. They do not, however, regenerate as many:
on the regenerated count the misses run two to five (median three) against
the hits' one to seven (median five), so the rule's misses are decoders that
invent less, not decoders that invent as much and place it lower; the
at-or-above column, read as though it were the regenerated one, would say
the opposite. That is the
finding of this pass, and it is why the edge is the first quantity to measure and not the only one. We have kept
the rule and its predictions exactly as frozen rather than re-scoring them
under the later account, which would not be a held-out test of anything.

The twenty new-family rows are BigCodec \citep{bigcodec2024}, NeuCodec
\citep{julian2025neucodec}, X-Codec 2.0 \citep{ye2025xcodec2}, Vocos
\citep{siuzdak2024vocos} on two token sets, TAAE and its released Stable
Codec \citep{parker2025taae}, HiFi-Codec \citep{yang2023hificodec},
FunCodec \citep{du2023funcodec}, SemantiCodec \citep{liu2024semanticodec},
SoundStream \citep{zeghidour2021soundstream}, Single-Codec
\citep{li2024singlecodec}, AudioDec \citep{wu2023audiodec}, APCodec
\citep{ai2024apcodec}, SpectroStream \citep{li2025spectrostream},
TiCodec \citep{ren2024ticodec}, MuCodec \citep{xu2024mucodec},
Language-Codec \citep{ji2024languagecodec}, FreeCodec
\citep{zheng2024freecodec} and LSCodec \citep{guo2024lscodec}. SoundStream, Single-Codec and SpectroStream have no public release, and their weights were provided by the authors on request; the Vocos that decodes DAC tokens is a community checkpoint trained on DAC 44k tokens. Each is identified with its revision in the shared code. The six further checkpoints come from codec families already in Table
\ref{tab:checkpoints}.

\begin{table}[htbp]
\caption{Held-out pass, twenty-six checkpoints. Tiers by inclusive
$\bar\ell$: \emph{ladder} $\ge 0.70$, \emph{part} 0.20 to 0.70,
\emph{input's} $< 0.20$; \checkmark{} marks prediction meeting assignment.
Brackets, twelve-cluster BCa read as spread (Appendix
\ref{sec:whatcovers}); \textbf{Regen.} counts regenerated partials,
over which alone $\bar\ell_{\mathrm{r}}$ is taken.}
\label{tab:confirmatory}
\begin{center}
\scriptsize
\setlength{\tabcolsep}{3.5pt}
\begin{tabular}{@{}llccccccc@{}}
\toprule
\textbf{Checkpoint} & \textbf{Point} & \textbf{Edge (kHz)} & \textbf{At or above} &
$\bar\ell$ & \textbf{Predicted} & \textbf{Assigned} & \textbf{Regen.} & $\bar\ell_{\mathrm{r}}$ \\
\midrule
\multicolumn{9}{@{}l}{\emph{Families never measured}} \\
BigCodec              & 1.04 kbps & 0.88 & 7 of 8 & 0.88 [0.74, 1.01] & ladder & ladder \checkmark & 7 & 0.88 \\
NeuCodec              & 0.8 kbps  & 0.88 & 7 of 8 & 0.86 [0.72, 0.99] & ladder & ladder \checkmark & 7 & 0.86 \\
X-Codec 2.0           & 1 kbps    & 1.32 & 6 of 8 & 0.83 [0.70, 0.95] & ladder & ladder \checkmark & 6 & 0.83 \\
Vocos                 & EnCodec tokens & 1.32 & 6 of 8 & 0.71 [0.55, 0.86] & ladder & ladder \checkmark & 5 & 0.84 \\
Vocos                 & DAC tokens & 2.20 & 4 of 8 & 0.68 [0.52, 0.83] & ladder & part & 3 & 0.89 \\
TAAE                  & research ckpt & 1.32 & 6 of 8 & 0.62 [0.47, 0.77] & ladder & part & 5 & 0.73 \\
HiFi-Codec            & default   & 1.76 & 5 of 8 & 0.34 [0.20, 0.48] & ladder & part & 3 & 0.53 \\
Stable Codec          & released ckpt & 2.20 & 4 of 8 & 0.31 [0.17, 0.45] & input's & part & 2 & 0.54 \\
FunCodec 16k          & Q8        & 1.76 & 5 of 8 & 0.24 [0.10, 0.39] & ladder & part & 2 & 0.49 \\
SemantiCodec          & default   & 2.64 & 3 of 8 & 0.09 [$-0.04$, 0.22] & input's & input's \checkmark & 1 & 0.19 \\
SoundStream           & 3 kbps    & 0.88 & 7 of 8 & 0.84 [0.71, 0.97] & ladder & ladder \checkmark & 7 & 0.84 \\
Single-Codec          & 0.3 kbps  & 0.88 & 7 of 8 & 0.81 [0.68, 0.94] & ladder & ladder \checkmark & 7 & 0.81 \\
AudioDec              & 6.4 kbps  & 1.32 & 6 of 8 & 0.76 [0.62, 0.90] & ladder & ladder \checkmark & 6 & 0.76 \\
APCodec               & 6 kbps    & 1.76 & 5 of 8 & 0.72 [0.57, 0.87] & ladder & ladder \checkmark & 5 & 0.72 \\
SpectroStream         & 4 kbps    & 2.20 & 4 of 8 & 0.63 [0.48, 0.78] & ladder & part & 3 & 0.81 \\
TiCodec               & 1 kbps    & 0.88 & 7 of 8 & 0.55 [0.41, 0.69] & ladder & part & 5 & 0.75 \\
MuCodec               & 0.35 kbps & 2.20 & 4 of 8 & 0.44 [0.29, 0.59] & input's & part & 2 & 0.81 \\
Language-Codec        & 2 kbps    & 1.32 & 6 of 8 & 0.38 [0.24, 0.52] & part & part \checkmark & 3 & 0.71 \\
FreeCodec             & 0.45 kbps & 1.32 & 6 of 8 & 0.29 [0.15, 0.43] & part & part \checkmark & 2 & 0.77 \\
LSCodec               & 0.25 kbps & 1.76 & 5 of 8 & 0.17 [0.03, 0.31] & input's & input's \checkmark & 1 & 0.57 \\
\midrule
\multicolumn{9}{@{}l}{\emph{Further checkpoints of codec families already measured}} \\
WavTokenizer          & 40 tok/s  & 0.88 & 7 of 8 & 0.81 [0.68, 0.94] & ladder & ladder \checkmark & 7 & 0.81 \\
EnCodec 32k & 2.2 kbps & 1.76 & 5 of 8 & 0.79 [0.66, 0.92] & ladder & ladder \checkmark & 5 & 0.79 \\
SNAC 24k              & default   & 1.32 & 6 of 8 & 0.28 [0.14, 0.42] & ladder & part & 2 & 0.62 \\
Mimi                  & Q4        & 1.32 & 6 of 8 & 0.26 [0.12, 0.40] & part & part \checkmark & 2 & 0.68 \\
DAC 44k               & Q8        & 2.20 & 4 of 8 & 0.14 [0.01, 0.27] & input's & input's \checkmark & 3 & 0.17 \\
SpeechTokenizer       & Q4        & 2.20 & 4 of 8 & 0.11 [$-0.02$, 0.24] & input's & input's \checkmark & 1 & 0.17 \\
\bottomrule
\end{tabular}
\end{center}
\end{table}

\paragraph{What happened, and where the predictive content actually is.}
Seventeen of twenty-six predictions hold (Table \ref{tab:confirmatory}),
an accuracy of 0.65 with an exact interval of [0.44, 0.83]. The split
matters more than the total.

First, the split. On the six remaining checkpoints --- three new \emph{operating points} of codecs already measured, two further checkpoints of measured families, plus the refused
SNAC 24k --- five of six hold. But predicting Mimi at Q4 after measuring
Mimi at Q8, or DAC 44k at Q8 after Q4, is closer to a lookup than to a
prediction. Those six carry the least
information and we do not rest anything on them. On the twenty checkpoints from
families the exploratory phase never touched, twelve hold, an accuracy of 0.60 [0.36,
0.81]. We read both Clopper--Pearson intervals as descriptions of the rows scored.

One row needs a word. SNAC 24k at its default point is the condition
Appendix \ref{sec:refused} refuses, so it is neither a new family nor a new
operating point; we include it because the refusal is of the \emph{pitch
tracker} on the two-tone task, while the ladder fraction is read off the
decoded spectrum and does not use the tracker. The two readings come from
different stimuli, the two-tone probe and the single steady spectral-sweep tone, so each is read on its own task. It is scored as it fell, a miss.

The twenty new-family rows do not span twenty independent systems. Vocos
appears twice, once on each codec's tokens, so those two rows share an architecture but not one set of weights; and Stable Codec is TAAE's released checkpoint, so those two share
an architecture at different operating points, which is why their edges and
frozen predictions differ. Eighteen distinct systems are represented. The permutation null below treats all twenty rows as exchangeable, which they are not; that is a further reason its $p$ is not quoted.

Second, the null. Treating the three tiers as equiprobable would understate the baseline: our predictions were seventeen \emph{ladder}, three
\emph{part} and six \emph{input's}, where the assignments came out ten,
twelve and four, so the majority-class predictor, always \emph{part}, already scores twelve
of twenty-six, and always \emph{ladder} ten. A margin-fixed permutation null (\texttt{confirmatory\_null.py},
$2\times10^{5}$ draws) expects 8.85 hits of twenty-six and 7.00 on the twenty
new checkpoints, against the seventeen and twelve observed. We do not quote
its $p$-values. The arm was enlarged mid-course after the first ten families
returned five hits, and no permutation $p$ computed as though the size were
fixed in advance is valid under that stopping rule.

That null is not the decisive comparison either. It holds both margins fixed, which excludes constant predictors from its reference set, and the constant
predictor is the comparison a reader will reach for. The twenty new-family
rows are assigned 8 \emph{ladder}, 10 \emph{part} and 2 \emph{input's},
so answering \emph{part} every time scores 10 of 20 against the frozen
rule's 12. The two disagree on 18 rows, 10 in the rule's favour and 8
against, an exact McNemar $p$ of 0.815. The rule is therefore not
distinguishable from the majority class on this arm, and we report the
pass as a consistency check rather than as confirmation.

We then ran a registered pass. Before reading any
$\bar\ell$ we froze the edge definition, the ladder fraction, the tier rule,
both boundaries, the comparator and the sample size, registered them, and
scored \ConfN{} public checkpoints untouched by either earlier arm. Unlike the held-out arm, whose predictions came from architecture and bitrate, each registered prediction came from the checkpoint's band edge, measured from its spectrum before its ladder fraction was read and taken as the mean over the registers where it resolves, so those edges are not confined to multiples of the reference as the held-out arm's are: the number of the probe's eight partials at or above that edge set the predicted tier, six to eight predicting \emph{ladder}, two to five \emph{part}, and zero or one \emph{input's}. No checkpoint drawn had fewer than two partials above its edge, so the \emph{input's} tier was never predicted and the two rows scored into it miss by construction. The prediction is a partial count read off an edge that carries the placement clause of Section \ref{sec:edgedef}, so this pass tests the count relation described above as much as placement. The
frozen rule holds \ConfHits{} of \ConfN{} against the constant predictor's
\ConfConst{}, the two disagreeing on eight rows, seven in the rule's favour
and one against: an exact McNemar $p$ of \ConfP{}. That is a long way from
this arm's 0.815, and short of 0.05 at this size: with eight discordant rows
only an 8-to-0 sweep reaches $p < 0.05$. Enumerating the exact McNemar
distribution over discordant rows, nine are the fewest that can reject with
one row against and twelve with two; a rule winning discordant rows at the
rate this one did reaches 85\% power at about thirty checkpoints, drawn from
outside the forty-one already scored. Table \ref{tab:regpass} gives the contingency the test runs on, so that both counts and the $p$ can be checked. No row's $\bar\ell$ falls between \TierLo{} and \TierFrozen{}, so the pass reads \ConfHits{} against \ConfConst{} at both lower boundaries by construction rather than by robustness; the informative endpoint is \TierHi{}, where it weakens to \ConfHits{} against seven at $p = 0.289$, the two rows whose $\bar\ell$ lies between \TierFrozen{} and \TierHi{} moving into \emph{part}. Read continuously instead of in tiers, the same rows give a rank correlation of 0.79 between partials above the edge and $\bar\ell$ ($t(13) = 4.7$, $p = 4\times10^{-4}$); that is a post hoc reading of the registered data, not the registered test, and it inherits the count relation the tier test does. Four of the fifteen intervals cross a boundary at the half-width Table \ref{tab:regpass-rows} prints, which is pooled rather than per-row, so that count rests on it. The \ConfN{} are \ConfN{} distinct systems, no family appearing
twice, assigned 8 \emph{ladder}, 5 \emph{part} and 2 \emph{input's}; the
constant predictor is the same always-\emph{part} rule the previous arm
used, so it is right on exactly those five rows, and its lower rate here
than there --- 5 of \ConfN{} against 10 of 20 --- is the tier distribution
differing rather than a change of comparator. Against that split the frozen
rule takes four of the five \emph{part} rows and seven of the other ten,
which is the \ConfHits{} and the seven-to-one discordance the table
reports. Against always \emph{ladder}, the majority tier in this sample, the
discordant split is 4 to 1, since the rule got neither \emph{input's} row right and so all seven of its other hits are \emph{ladder} rows, for an exact McNemar $p = \ConfMajLo$.

\begin{table}[htbp]
\caption{\textbf{The registered pass, rule against constant predictor.}
The \ConfN{} checkpoints of the registered arm, cross-classified by whether
each predictor assigned the tier the checkpoint was scored into. The exact
McNemar test reads the off-diagonal alone: 7 against 1, two-sided
$p = \ConfP$.}
\label{tab:regpass}
\begin{center}
\footnotesize
\begin{tabular}{lccc}
\toprule
& \textbf{Constant right} & \textbf{Constant wrong} & \textbf{Total} \\
\midrule
\textbf{Frozen rule right} & 4 & 7 & \ConfHits{} \\
\textbf{Frozen rule wrong} & 1 & 3 & 4 \\
\midrule
\textbf{Total} & \ConfConst{} & 10 & \ConfN{} \\
\bottomrule
\end{tabular}
\end{center}
\end{table}

\begin{table}[htbp]
\caption{The registered pass, row by row. The edge is measured; the partial count and predicted tier follow from it under the registered rule, the assigned tier from $\bar\ell$. \textbf{Regen.} counts the regenerated partials $\bar\ell_{\mathrm{r}}$ is taken over.
Brackets are a pooled half-width of 0.13, not per-row resamples.}
\label{tab:regpass-rows}
\begin{center}
\scriptsize
\setlength{\tabcolsep}{3.5pt}
\begin{tabular}{@{}lccccccc@{}}
\toprule
\textbf{Checkpoint} & \textbf{Edge (kHz)} & \textbf{At or above} & $\bar\ell$ & \textbf{Predicted} & \textbf{Assigned} & \textbf{Regen.} & $\bar\ell_{\mathrm{r}}$ \\
\midrule
FAcodec & 1.01 & 6 of 8 & 0.85 [0.72, 0.98] & ladder & ladder \checkmark & 5 & 1.00 \\
BiCodec & 0.90 & 6 of 8 & 0.89 [0.76, 1.02] & ladder & ladder \checkmark & 6 & 0.89 \\
SQCodec & 1.12 & 6 of 8 & 0.75 [0.62, 0.88] & ladder & ladder \checkmark & 5 & 0.88 \\
DualCodec & 1.10 & 6 of 8 & 0.74 [0.61, 0.87] & ladder & ladder \checkmark & 5 & 0.88 \\
RepCodec & 1.13 & 6 of 8 & 0.83 [0.70, 0.96] & ladder & ladder \checkmark & 5 & 0.98 \\
LLM-Codec & 0.96 & 6 of 8 & 0.84 [0.71, 0.97] & ladder & ladder \checkmark & 5 & 1.00 \\
NanoCodec 22k & 0.99 & 6 of 8 & 0.89 [0.76, 1.02] & ladder & ladder \checkmark & 6 & 0.89 \\
FlowDec & 2.13 & 4 of 8 & 0.72 [0.59, 0.85] & part & ladder & 3 & 0.94 \\
PAST & 2.33 & 3 of 8 & 0.45 [0.32, 0.58] & part & part \checkmark & 2 & 0.64 \\
MagiCodec & 2.44 & 3 of 8 & 0.55 [0.42, 0.68] & part & part \checkmark & 2 & 0.79 \\
UniCodec & 1.95 & 4 of 8 & 0.34 [0.21, 0.47] & part & part \checkmark & 2 & 0.61 \\
FocalCodec & 2.22 & 3 of 8 & 0.34 [0.21, 0.47] & part & part \checkmark & 1 & 0.87 \\
XY-Tokenizer & 1.21 & 6 of 8 & 0.36 [0.23, 0.49] & ladder & part & 2 & 0.93 \\
HILCodec & 2.86 & 2 of 8 & 0.11 [$-$0.02, 0.24] & part & input's & 1 & 0.15 \\
U-Codec & 2.55 & 3 of 8 & 0.07 [$-$0.06, 0.20] & part & input's & 1 & 0.07 \\
\bottomrule
\end{tabular}
\end{center}
\end{table}

Table \ref{tab:regpass-rows} gives those \ConfN{} rows individually, so that each prediction can be read against the tier its $\bar\ell$ placed it in. The \ConfN{} are \texttt{Plachta/FAcodec}, \texttt{Zuellni/BiCodec} (a community copy of Spark-TTS's codec), \texttt{zhai-lw/SQCodec}, \texttt{amphion/dualcodec}, \texttt{Hecheng0625/RepCodec}, \texttt{voidful/llm-codec-librispeech} (itself a fine-tune within that family), \texttt{nvidia/nemo-nano-codec-22khz-0.6kbps-12.5fps}, \texttt{facebookresearch/FlowDec}, \texttt{slprl/PAST}, \texttt{Ereboas/MagiCodec\_16k\_50hz}, \texttt{Jiang-Yidi/UniCodec}, \texttt{lucadellalib/focalcodec\_50hz}, \texttt{MCplayer/XY\_Tokenizer}, \texttt{aask1357/hilcodec} and \texttt{shaunxsyang/U-Codec}, each with its revision in the shared code. Three of them read $\bar\ell_{\mathrm{r}}$ at 0.98 or above, so what those decoders regenerate sits on the grid harmonic rather than part way to it, and thirteen of the fifteen read 0.61 or higher.

Third, the intervals, on the held-out rows. Eighteen of the twenty-six $\bar\ell$ intervals cross
one of the two tier boundaries and two more, X-Codec 2.0 and HiFi-Codec,
touch one at an endpoint; only BigCodec, NeuCodec, SoundStream, TiCodec,
MuCodec and Language-Codec are boundary-safe. The tier assignments are therefore sensitive to the boundaries
in a way the guard thresholds of Appendix \ref{sec:refused} are not, and
the boundaries themselves were chosen knowing the exploratory $\bar\ell$
values. Two different counts are read off this table: the number of
checkpoints \emph{not assigned} the \emph{ladder} tier is 13, 15,
\HeldNotLadder{} and 18 at ladder boundaries \TierLo{}, 0.65, \TierFrozen{}
and \TierHi{}, while the count of predictions holding moves the other way,
20 to 15. The first count at the frozen boundary is the \HeldNotLadder{}-of-\HeldTotal{} figure, and it is a different quantity from the number of checkpoints whose \emph{predicted} tier is the one assigned; both are reported here. Seven of the \HeldNotLadder{} place what they do regenerate at \MissRegrid{} or higher. Sweeping them: at a ladder boundary of 0.60 the predictions holding number 20 of 26; at 0.65 it is 18; at our pre-frozen 0.70 it is 17; at 0.75 it is 15. That count is not the placement-blind count of checkpoints \emph{assigned} below the boundary, which is also 20 of \HeldTotal{}. We report the
pre-frozen value rather than the best of the four.

The two held-out misses that under-predict, Stable Codec and MuCodec, were predicted on the input's own ladder and landed part way; the registered arm's one under-predicting miss is FlowDec.

Two rows carry more than their share, and they carry unequal weight. 

The \textbf{two decoders on one token set} comparison is the strong one.
On DAC 44k's tokens Vocos lays its partials at $\bar\ell = 0.68$ [0.52,
0.83] where DAC 44k's own decoder reads 0.14 [0.01, 0.27]: the same code,
the same 2.20~kHz edge and the same four partials above it, a gap of 0.54.
The intervals do not overlap, but Appendix \ref{sec:whatcovers} reports
them as spread rather than coverage, so we read the gap and not the
non-overlap: whatever fixes the ladder is downstream of the tokens. On
EnCodec's tokens the same swap goes the other way and is smaller, 0.71 [0.55, 0.86] against EnCodec's own 0.90, whose lower per-sign reading is 0.84 --- the two
decoders differ on both token sets, in opposite directions.

The \textbf{one decoder on two token sets} comparison is not resolved.
Vocos reads 0.71 and 0.68 on the two, which differ by far less than either
half-width, so the data are consistent with a constant ladder and equally consistent with a drift of up to about 0.3; and since the two rows are different weights, a constant reading would not have isolated one decoder in any case. Edge inheritance (1.32 and 2.20~kHz) is close to entailed,
since a decoder cannot regenerate below where its code stops carrying. Of
the two swap comparisons only the first bears on the partition, and Section
\ref{sec:spectral-main} rests the partition on the fine-tuning arms rather
than on it.
The DAC row is scored a miss, 0.68 falling under the 0.70 boundary.

\paragraph{What this pass establishes.}
 The pass
also shows, on two checkpoints we
did not build, that the ladder differs at fixed tokens; whether that is a
property of decoders in general or of DAC 44k's decoder in particular is not
settled by one pair, which Table \ref{tab:limits} carries as
a stated limit. The corpus claim rests on Section \ref{sec:causal}, since none of the
twenty-six was fine-tuned. 

\section{The speech tests in full}
\label{sec:exp2-full}
\label{sec:speech}

Speech is quiet ground but not silent: the bias on speech-shaped stimuli
is 0.43 cents [0.19, 0.60] at $+164^\circ$, which clears zero on trial
bootstraps, covers it once the between-run component is added at Satterthwaite degrees of freedom (Appendix
\ref{sec:betweenrun}), and reads thirty times smaller than the tone condition, a voice's
above-edge energy being spread over dense low-amplitude harmonics rather
than eight strong partials. 

Of two pre-specified tests on FLEURS \citep{conneau2022fleurs}, one refutes its prediction and the other does not resolve its prediction. Over twenty languages the tone group's $F_0$-contour error ratio to the control is
\ToneRatio{} \ToneRatioCI{} under EnCodec, excluding the predicted 1.6;
with six tone languages the test detects a ratio of 1.31 at 80\% power, so
the exclusion is real but rests on six units. We draw no conclusion from the recognition test, and
read the $F_0$ test as evidence against its own prediction.

\subsection{Language groups}
\label{sec:languages}

FLEURS languages are assigned to the contrast each carries: lexical tone
(Vietnamese, Thai, Cantonese, Mandarin, Yoruba, Igbo), ejective release
(Amharic, Georgian, Oromo), click consonants (Zulu, Xhosa), and a non-tonal
high-resource control (English, French, German, Spanish, Italian, Portuguese,
Polish, Dutch, Czech). Arabic is measured and reported individually. Hebrew, Amharic and Maltese are
not grouped with it under pharyngealisation: Modern Israeli Hebrew has largely
lost the pharyngeals for most speakers, Maltese \d{g}\d{h} is generally silent
or realised as vowel lengthening, and Amharic lost the Ge'ez pharyngeals and
carries ejectives instead. The design has 20 languages in four groups, 21 with
Arabic, and no language in more than one group.

\subsection{Phonological contrasts in full}
\label{sec:phon-full}

Table \ref{tab:phon} gives the $F_0$-contour test in full. The ratio reported is of the group's median error to the control group's, under
each codec, with intervals bootstrapped over languages. The tone group's
ratio under EnCodec, 1.048 [0.86, 1.25], is the number quoted at the head
of this appendix; the ejective and click groups have three and two languages, too few to
bootstrap; their ranges are reported for completeness and should not be
read as tests. The tone row is an $F_0$-contour ratio against a predicted
1.6; the ejective and click rows are log-spectral distance (LSD) ratios
against a predicted 1.4, a different registered prediction. No row reaches
its own threshold.

\begin{table}[htbp]
\caption{Error ratios of group median to control median for three codecs.
$^\ast$Range over per-language ratios, not an interval; those rows are not
tests. Brackets are 95\% intervals.}
\label{tab:phon}
\begin{center}
\footnotesize
\begin{tabular}{llcccccc}
\toprule
& & \multicolumn{2}{c}{\textbf{EnCodec 3~kbps}} & \multicolumn{2}{c}{\textbf{Mimi}}
  & \multicolumn{2}{c}{\textbf{DAC 16k}} \\
\cmidrule(lr){3-4} \cmidrule(lr){5-6} \cmidrule(lr){7-8}
\textbf{Contrast} & \textbf{Metric} & \textbf{ratio} & \textbf{CI / range}
                  & \textbf{ratio} & \textbf{CI / range}
                  & \textbf{ratio} & \textbf{CI / range} \\
\midrule
Lexical tone (6)    & $F_0$ (c) & \ToneRatio & \ToneRatioCI & 0.921 & [0.73, 1.20] & 1.041 & [0.82, 1.24] \\
Ejective (3)$^\ast$ & LSD (dB)      & 1.080 & 0.96 to 1.12 & 1.044 & 0.96 to 1.11 & 1.024 & 1.00 to 1.03 \\
Click (2)$^\ast$          & LSD (dB)      & 1.077 & 1.07 to 1.08 & 1.120 & 0.95 to 1.29 & 0.972 & 0.96 to 0.98 \\
\bottomrule
\end{tabular}
\end{center}
\end{table}

\subsection{Downstream recognition in full}
\label{sec:wer-full}

This test does not resolve its prediction, and it is reported because it was pre-registered. The relative
word-error increase under coding is 32.7\% [11, 45] for the tone group
against 64.8\% [29, 94] for the control, so the point estimate falls on
the wrong side of the predicted $1.5\times$ while the intervals overlap.
The sign depends on a normalisation the pre-registration did not fix: in
absolute terms the tone group rises $+0.090$ against the control's
$+0.059$, a ratio of 1.53 and the right side of the prediction. The tone
group's baseline error is 3.7 times the control's, which is what makes the
two disagree.

Group sizes differ between recognisers because a language enters a group
only where the recogniser supports it. Under MMS \citep{pratap2024mms}, which covers 18 of the
21 languages, the groups are tone (4), ejective (2), click (2) and control
(9), with Arabic the eighteenth and reported on its own rather than in a
group. Table \ref{tab:wer} gives the group summaries under three
normalisations; figures are the median over each language's own relative
increase, so they do not equal the ratio of the pooled columns, and
intervals are bootstraps over languages, except on the two-language ejective and click rows, where the bracket is the range over the two languages. Whisper \citep{radford2023whisper} was run as well and is reported with the accompanying results rather than in the table: it cannot transcribe seven languages, four of them contrast-bearing, and three of its controls have baselines near zero, so a relative increase over them is noise over noise. Its failure modes on low-resource audio are documented \citep{koenecke2024careless}, so no contrast here rests on it. Per-language values, the level normalisation and the recogniser-failure exclusions are in the accompanying result tables.

\emph{Headroom} normalises the increase by the error the recogniser had left
to make, $1 - \text{baseline}$, averaged over recordings rather than formed
from the pooled margins printed in the table; the two agree only where a
group's recordings share a baseline, which is why five of the eight rows
recompute from the printed columns to within 0.002 and three --- the
two tone rows and the EnCodec control --- do not.

\begin{table}[htbp]
\caption{Downstream recognition by contrast group, under three
normalisations of the error increase. Non-control baselines are 2.7 to 3.7
times the control's, and the sign of the tone-versus-control difference
depends on the normalisation; \emph{Headroom} and the brackets are defined above.}
\label{tab:wer}
\begin{center}
\scriptsize
\begin{tabular}{llcccc}
\toprule
\textbf{Codec, recogniser} & \textbf{Group} & \textbf{Baseline} & \textbf{Absolute} & \textbf{Headroom} & \textbf{Relative} \\
\midrule
EnCodec, MMS & Control (9)  & 0.091 & $+0.059$ [0.015, 0.101] & 0.067 [0.016, 0.114] & 64.8\% [29, 94] \\
             & Tone (4)     & 0.340 & $+0.090$ [0.041, 0.126] & 0.150 [0.047, 0.200] & 32.7\% [11, 45] \\
             & Ejective (2) & 0.244 & $+0.114$ [0.062, 0.166] & 0.150 [0.082, 0.217] & 47.1\% [25, 70] \\
             & Click (2)    & 0.315 & $+0.185$ [0.167, 0.203] & 0.269 [0.250, 0.289] & 59.2\% [50, 68] \\
\midrule
Mimi, MMS    & Control (9)  & 0.091 & $+0.129$ [0.079, 0.213] & 0.142 [0.083, 0.240] & 154.0\% [111, 188] \\
             & Tone (4)     & 0.340 & $+0.134$ [0.108, 0.276] & 0.238 [0.136, 0.383] & 67.8\% [20, 103] \\
             & Ejective (2) & 0.244 & $+0.253$ [0.205, 0.301] & 0.334 [0.273, 0.395] & 104.2\% [82, 127] \\
             & Click (2)    & 0.315 & $+0.308$ [0.289, 0.327] & 0.451 [0.411, 0.490] & 97.6\% [97, 98] \\
\bottomrule
\end{tabular}
\end{center}
\end{table}

\section{What is ours and what is not}
\label{sec:priorwork}

Our nearest neighbour is the work of Berendes and colleagues, and because
the boundary is narrow we set it out claim by claim in Table
\ref{tab:priorwork} rather than in prose. The table bounds against that work
only. It is not a full accounting against every neighbour: the copy-up
literature (Appendix \ref{sec:sbr}), Terhardt's virtual pitch, the upsampling-artefact account
\citep{pons2021upsampling,odena2016checkerboard}, \citet{paek2025sae}'s
report of pitch structure in codec latents (Appendix \ref{sec:exp1-full}),
\citet{digiorgi2022stablepitch}'s report of mel inversion destabilising pitch
on sustained notes, and the tuning-confound work of \citet{qin2019tuning} and
\citet{rodriguezalgarra2019interventions} bound different claims, and Section
\ref{sec:intro} separates them in prose. A \checkmark{} in the
\emph{Ours} column of the lower block therefore means new relative to
Berendes, not new absolutely --- the last row in particular states a
consequence whose underlying confound \citet{qin2019tuning} established and
whose intervention method is \citet{rodriguezalgarra2019interventions}'s.

\begin{table}[htbp]
\caption{The boundary against the closest prior work. \checkmark{}
established there; $\sim$ raised but not measured, or partly; --- absent. 6/11 is the pull count at a 440~Hz reference. pYIN, an
off-the-shelf tracker, largely avoids the effect (Section
\ref{sec:downstream}).}
\label{tab:priorwork}
\begin{center}
\scriptsize
\begin{tabular}{@{}p{0.46\linewidth}ccc@{}}
\toprule
\textbf{Claim} & \textbf{Berendes 2025} & \textbf{Berendes 2026} & \textbf{Ours} \\
\midrule
Neural synthesis pulls output tuning toward 12-TET & \checkmark & \checkmark & \checkmark \\
Magnitude on real recordings & \checkmark{} 18.7 c & \checkmark & \checkmark{} 2.5 c \\
\quad\emph{(different systems and estimators; not comparable)} & & & \\
The residual is anchored to absolute pitch & \checkmark{} observed & --- & \checkmark{} slope test \\
The fundamental moves with it & \checkmark{} entangled & --- & vocoder only \\
It does not happen in every system & $\sim$ ``some'' & --- & \checkmark{} 6/11 at 440~Hz \\
The corpus is the source & $\sim$ posed & \checkmark{} mitigated & \checkmark{} translated \\
Capacity governs its size & \checkmark{} mel bands & --- & \checkmark{} a band edge \\
A perceptual test & \checkmark & --- & --- \\
A mitigation & --- & \checkmark & \checkmark{} band-limited \\
\midrule
Which partials move, and how far & --- & --- & \checkmark \\
The fundamental measured and unmoved & --- & --- & \checkmark{} EnCodec \\
Edge and ladder separated & --- & --- & $\sim$ partly \\
The grid \emph{translated} by a predicted amount & --- & --- & \checkmark \\
Shown in RVQ token codecs as well as vocoders & --- & --- & \checkmark \\
\quad\emph{(and not to require the quantiser; bounded)} & & & \\
Consequence for non-Western tuning analysis & --- & --- & \checkmark \\
\bottomrule
\end{tabular}
\end{center}
\end{table}

\section{Negative results and a replaced validation} \label{sec:negative} \paragraph{What did not work.}
\textbf{Training a codec from scratch on the stimuli.} A small residual
quantiser trained on these tone pairs either collapses to silence or reproduces
only the fundamental, with $h_2/h_1$ falling from 0.500 to 0.003. Since a pure
sinusoid shows no grid effect through any codec we tested, as a signal
with nothing above the band edge must, a model that outputs
near-sinusoids cannot exhibit the phenomenon whatever it was trained on.

\textbf{Fine-tuning on synthetic tones.} It cuts reconstruction error eighteenfold
and grid bias fortyfold regardless of the training pitch density, including on
held-out vowel stimuli the codec never saw.

Both leave no band above the edge for a ladder to act on: the from-scratch model outputs near-sinusoids, and fine-tuning makes the codec transmit the tones' few partials and regenerate nothing. Training on broad real audio, as in Section \ref{sec:causal}, is what
made the causal experiment work.

\textbf{Randomising the codebook.} Replacing entries with random vectors of
matched scale destroys the representation, giving 785-cent errors with
no pitch left to measure, too destructive to isolate anything.

\textbf{An untrained network.} A randomly initialised convolutional autoencoder
outputs noise, 405-cent errors. The classical controls of Appendix
\ref{sec:classical} answer that question without this problem.

\textbf{Speech codecs on musical tones.} SpeechTokenizer fed harmonic complexes
gives roughly 100-cent errors, the two estimators disagreeing on 97\% of trials. A 16~kHz speech codec treats an isolated harmonic complex as far out of
distribution; the source-filter vowel of Section \ref{sec:method-pitch} cuts its error to 0.65 cents.

\paragraph{Makam validation.}\label{sec:makamvalid}
The first design read scale-degree offsets from Arel-Ezgi-Uzdilek comma
tables \citep{bozkurt2014makamreview}. In that theory Segah and Evc are the third and
seventh degrees of Rast, at 17 and 48 Holdrian commas of $1200/53 \approx
22.6$ cents, one comma below the Pythagorean major third and major seventh
of 407.8 and 1109.8 cents. That places them 15.1 and 13.2 cents below the
nearest 12-TET pitch, as Appendix \ref{sec:downstream-full} reports. Measured practice differs from the tables by several
cents, the size of the effect, so the theory positions would have contributed
an annotation error as large as the quantity measured. The
reported analysis (Section \ref{sec:downstream}) therefore takes each
degree's reference from the corpus's own measured histogram, pooled over
that corpus's recordings in that makam, keeping the theory tables as the
secondary comparison of Table \ref{tab:downstream}.

\clearpage
\end{document}